\documentclass[aps,prb,twocolumn,superscriptaddress,floatfix,nofootinbib,noeprint]{revtex4-2}
\usepackage{amsmath,amssymb,bm,graphicx,xcolor,hyperref}
\hypersetup{colorlinks,linkcolor=blue!60!black,citecolor=blue!60!black,urlcolor=blue!60!black}
\newcommand{\Tc}{T_c}
\newcommand{\Tco}{T_{c0}}
\newcommand{\Ts}{T_*}
\newcommand{\Rq}{R_Q}
\newcommand{\RN}{R_{\rm N}}
\newcommand{\sN}{\sigma_{\rm N}}
\newcommand{\sS}{\sigma_{\rm S}}
\newcommand{\Em}{E_{\rm m}}
\newcommand{\xim}{\xi_{\rm m}}
\newcommand{\vN}{v_{\rm N}}
\newcommand{\vS}{v_{\rm S}}

\newcommand{\xiN}{\xi_{\rm N}}
\newcommand{\xiz}{\xi_0}
\newcommand{\ETh}{E_{\rm Th}}
\newcommand{\tz}{t}
\newcommand{\kk}{\bm{k}}
\newcommand{\qq}{\bm{q}}
\newcommand{\wT}{w_{\rm TMD}}

\begin{document}

\title{How can a clean multilayer quantum system become an anomalous metal?}

\author{Dmitry Zverevich}
\affiliation{Department of Physics, Florida State University, Tallahassee, Florida 32306, USA}
\affiliation{National High Magnetic Field Laboratory, Tallahassee, Florida 32310, USA}
\author{Cyprian Lewandowski}
\affiliation{Department of Physics, Florida State University, Tallahassee, Florida 32306, USA}
\affiliation{National High Magnetic Field Laboratory, Tallahassee, Florida 32310, USA}

\date{\today}

\begin{abstract}
An anomalous metal undergoes a sharp superconducting transition but retains finite resistance. In thin films, the residual resistance is usually attributed to disorder-generated superconducting islands coupled through a dissipative metal. Yet, it also appears in clean eight-layer rhombohedral graphene, where two neighboring gate-tuned pockets have similar transition temperatures but sharply different resistive, critical-field, and critical-current scales. In this work, we put forward the idea that a clean two-dimensional metal near a first-order boundary between two electronic phases can generate its own ``granularity,'' a mixture of the two phases in which one pairs and the other remains a gapless bath. We apply this idea to rhombohedral graphene by mapping the system onto an effective granular-superconductor model and find that it qualitatively accounts for the separation of pairing and phase coherence, the resistance plateau, and the distinct magnetic-field and current responses observed experimentally. As a result, the same mapping then produces an estimate of the temperature below which experiments on rhombohedral graphene can determine whether the anomalous metal is in a finite-temperature regime or a zero-temperature state.
\end{abstract}

\maketitle

\section{Introduction}

The apparent saturation of resistance below $\Tc$ during a superconducting transition is the familiar signature of an ``anomalous metal'', observed for decades in superconducting thin films \cite{Jaeger89,Haviland1989Onset,Yazdani95,Ephron96,Mason99,Qin2006} and reviewed in Refs.~\cite{KKS2019,KapitulnikMasonKivelson2001,Sacepe2020}. The saturation is ubiquitously found in films whose normal-state sheet conductance is far \emph{above} $e^2/h$ \cite{KKS2019}. Moreover, the effect does not appear to depend on the morphology of the disorder present in the system: the same saturation is seen in deliberately granular films \cite{White86,Jaeger89,Merchant01}, in lithographic arrays of superconducting dots on a normal metal \cite{Rimberg97,Eley12,Han14,Bottcher18,Chen18,Yang2019bosonic}, and in films and crystalline flakes that are homogeneous by every available measure \cite{Mason01,Saito15,Tsen16,Breznay17}.

As discussed in Ref.~\cite{KKS2019}, a controlled theory exists only for granular systems, where superconducting islands are coupled by Josephson tunneling and their relative phases dissipate into the ohmic environment of a normal metal \cite{CaldeiraLeggett1981,Schmid1983,Chakravarty1982,ChakravartyIKL1986,Fisher1986,FeigelmanLarkin1998,SpivakZyuzinHruska2001,SOK2008}, but it is a long-standing puzzle whether the granular picture carries over to homogeneous films \cite{DasDoniach99,PhillipsDalidovich03}, where in some cases the saturation disappears once external radiation is filtered out \cite{Tamir2019}. The main challenge is that, while the mechanism proposed in Ref.~\cite{KKS2019} explains the nominal saturation of resistivity, it relies on the presence of extrinsically formed superconducting islands and a dissipative bath that remains unpaired.

\begin{figure}[t]
\centering
\includegraphics[width=\columnwidth]{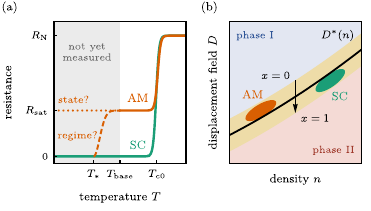}
\caption{(a) Sketch of the resistance versus temperature in the two types of pockets of Ref.~\cite{Okounkova2026}. Both drop at the pairing temperature $\Tco$. The superconductor (SC) reaches zero, and the anomalous metal (AM) settles on a plateau $R_{\rm sat}$ down to the base temperature $T_{\rm base}$. The shaded range has not been measured. The dotted and dashed lines show a plateau that persists to zero temperature and one that ends at a phase-ordering temperature $\Ts$. (b) Schematic phase diagram versus density $n$ and displacement field $D$. Two electronic phases, in the octalayer the unpolarized metal (phase I) and the half metal (phase II), meet along a first-order line $D^*(n)$, drawn with the coexistence strip of Sec.~\ref{sec:microemulsion}. The area fraction $x$ of the paired phase, here phase II, grows from zero to one across the strip (arrow). The AM pocket lies on the side of phase I and the SC pocket on the side of phase II.}
\label{fig:intro}
\end{figure}

The recently reported coexistence of anomalous metal and superconducting behavior in rhombohedral graphene \cite{Okounkova2026} brought attention to a new system that further contributes to the puzzle. Two pockets, one of vanishing and the other one of finite saturating resistance, are observed in a very clean system: rhombohedral graphene is a single crystal with a mean free path of the order of micrometers. These pockets share comparable values of $\Tc$, defined by the onset of the resistive drop. In one, the resistance vanishes, while in the other it drops below $\Tc\approx100$~mK and then saturates at a fraction $R_{\rm sat}\approx(0.1$--$0.4)\RN$ of the normal state resistance $\RN$, remaining nearly constant over a factor of five in temperature [Fig.~\ref{fig:intro}(a)].

The two experimentally seen pockets, nevertheless, respond very differently to magnetic fields and current \cite{Okounkova2026}. An in-plane field enlarges both until, above about $100$~mT, they merge into one region with an abrupt internal boundary. There, a perpendicular field of a few mT removes the zero-resistance state and leaves a plateau that survives to fields two orders of magnitude larger. Near the boundary, two distinct critical currents appear, and on cooling the resistance first settles on a plateau and then drops to zero at a lower temperature.

\begin{figure*}[t]
\centering
\begin{minipage}[t]{0.28\textwidth}
\raggedright{\small\textbf{(a)}}\\[-1pt]
\centering\includegraphics[width=\linewidth]{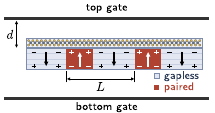}
\end{minipage}\hfill
\begin{minipage}[t]{0.42\textwidth}
\raggedright{\small\textbf{(b)}}\\[-1pt]
\centering\includegraphics[width=\linewidth]{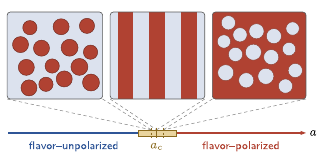}
\end{minipage}\hfill
\begin{minipage}[t]{0.26\textwidth}
\raggedright{\small\textbf{(c)}}\\[-1pt]
\centering\includegraphics[width=\linewidth]{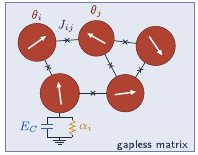}
\end{minipage}
\caption{(a) Cross section of the texture between the gates, a distance $d$ from the layers. Every domain, of size $L$, has the same density. The two phases have different vertical charge profiles, and the vertical dipole, shown relative to its average, reverses from one domain to the next. (b) Schematic evolution along an effective tuning parameter $a$, in rhombohedral graphene any combination of density and displacement field that crosses the first-order line of Fig.~\ref{fig:intro}(b). Far from the first-order point $a_c$ the system is uniformly in phase I, e.g., flavor-unpolarized (left), or in phase II, e.g., flavor-polarized (right). In a window around $a_c$ (shaded) the two phases form a microemulsion. Insets: top views in three parts of the window (paired phase in red). (c) The network of Eq.~\eqref{eq:rotors}. Paired droplets with phases $\theta_i$ in the gapless matrix are coupled by Josephson links $J_{ij}$. The capacitance, which sets the charging energy $E_C$, and the ohmic shunt of strength $\alpha_i$ to the matrix are drawn for one droplet.}
\label{fig:texture}
\end{figure*}

Vanishing and saturating resistance are commonly observed together in multilayer rhombohedral graphene devices \cite{Zhou2021RTG,Zhou2022_BBG,Zhang2023Ising,Holleis2025,Li2024,Choi2025,Patterson2025,Yang2025,Zhang2025,Kumar2026dual,Morisette2025SC,Seo2025_UncSC,Deng2025_Xiaomeng,Xie2025_Xiaobo,Nguyen2025_Hierarchy}, with the recurring observation that superconductivity appears in small pockets of the plane of density $n$ and displacement field $D$ at or near boundaries between flavor-polarized (or more generally symmetry-broken) phases [Fig.~\ref{fig:intro}(b)]. In 13-layer stacks, every superconducting pocket lies on the unpolarized side of a first-order spin transition identified independently by capacitance and nanoSQUID measurements \cite{Guo2025R13}. In heptalayers, an in-plane magnetic field turns an otherwise resistive ridge between unpolarized and polarized phases into a superconducting ``river'' \cite{Kumar2025triplet}. In the octalayer, the zero-resistance pocket lies next to a spin-polarized half metal and the saturating pocket next to the unpolarized metal \cite{Okounkova2026}.

Motivated by the outlined experimental phenomenology and existing theoretical understanding of anomalous metals \cite{KKS2019}, we propose a scenario in which rhombohedral graphene can be understood within the framework of superconducting islands coupled to a gapless environment, with the central conjecture that both the granularity and the dissipative bath are generated self-consistently by the electronic system itself. Crucially, the scenario relies only on a multilayer two-dimensional metal near a first-order electronic phase boundary. We therefore formulate it, as much as possible, without reference to a particular material, and we use rhombohedral graphene, where the relevant scales are known, to check which of the limits we invoke are met experimentally. We stress that our aim is to put the idea forward with clear conditions under which it works, rather than to argue for it as a universal mechanism behind the experiments.

The proposed description requires four ingredients. First, we require a first-order boundary between two electronic phases in a gated multilayer two-dimensional system. Gate screening penalizes coexistence between phases that differ in density, but it allows the phases to differ in their vertical layer polarization. The dipolar interaction between the resulting domains frustrates macroscopic phase separation and replaces it with a microemulsion of finite period $L^{*}$ [Fig.~\ref{fig:texture}(a,b)], which provides an intrinsic scale for the granularity. Alternatively, weak long-range disorder \cite{ImryWortis1979,AizenmanWehr1989} is a second route to such a mixture, with domains emerging on a larger scale (SM Sec.~S7). In octalayer rhombohedral graphene, we take the two phases to be the unpolarized metal and the half metal, phases I and II of Fig.~\ref{fig:intro}(b), which hold the same total density, but differ in the vertical charge distribution [Fig.~\ref{fig:texture}(a)]. Second, one phase must pair at a temperature $\Tco$ at which the other is still normal, which turns the mixture into an array of superconducting droplets embedded in a gapless metal. In the octalayer graphene, we take the half metal as the paired phase so that the anomalous metal consists of half-metal droplets in the unpolarized metal [left inset of Fig.~\ref{fig:texture}(b)]. Third, the gapless metal, the matrix in the language of Ref.~\cite{KKS2019}, must remain gapless in the presence of the droplets, which requires that the two states of the matrix that would form a pair of zero momentum differ in energy. In rhombohedral graphene on WSe$_2$ the spin--orbit coupling induced on the adjacent surface provides such a mismatch as the pairing is believed to be of equal-spin triplet nature \cite{Zhou2021RTG,Zhou2022_BBG,Seo2025_UncSC,Yang2025_MagSC,Kumar2025triplet,Guo2025R13,Xie2025_Xiaobo,Deng2026_MagSC,Okounkova2026,Krotzsch2026}. A nematic or momentum-polarized phase \cite{Jung2015,Dong2023flocking} could provide it as well (Sec.~\ref{sec:bath}). Fourth, the superconducting coherence length must be short enough for the pair field to resolve the microemulsion granular texture, a condition that the octalayer, with a coherence length of the anomalous metal pocket of at least $30$~nm, meets only marginally. In the superconducting pocket the roles of the two phases are reversed: the paired phase forms the connected matrix [right inset of Fig.~\ref{fig:texture}(b)], and the pocket can be understood as a bulk two-dimensional superconductor in which the droplets of the normal phase act as ``impurities''. We want to emphasize that we put forth here one particular form of the four ingredients, such as the first-order transition between the unpolarized metal and the half metal and the role of WSe$_2$ in preventing the bath from pairing. These choices are not a requirement, and other microscopic mechanisms could be equally likely provided that they meet the four conditions.

The low-energy phase dynamics is then of a network of dissipative quantum rotors [Fig.~\ref{fig:texture}(c)] with coefficients fixed by the host electronic system, in which pairing sets in on the droplets at $\Tco$, phase coherence across the network is established only at a lower temperature $\Ts$, and the anomalous metal is what lies in between. The experiment leaves open whether the anomalous metal would reach zero resistance at lower temperature, and it notes that such an outcome requires an energy scale far below the pairing scale \cite{Okounkova2026}. The network ordering temperature $\Ts$ is such a scale. For droplets with transparent walls we estimate that it lies within one to two orders of magnitude below $\Tco$. We therefore propose that measurements at lower temperatures, or along the lower resistive step in the merged pocket, can establish whether the anomalous metal is a finite-temperature regime that ends in a superconductor or a true zero-temperature state [Fig.~\ref{fig:intro}(a)].

In what follows, section~\ref{sec:microemulsion} explains how a clean system can generate its own granularity, and Sec.~\ref{sec:network}, the most technical one, maps it onto the rotor network. Readers interested in measurable consequences can go directly to Secs.~\ref{sec:signatures} and \ref{sec:R8G}, the latter on eight-layer rhombohedral graphene (R8G) specifically. Derivations are given in the Supplemental Material (SM) \cite{SM}.

\section{Self-generated granularity near a first-order boundary}
\label{sec:microemulsion}

The central ingredient of our proposal is that the grains are not structural. They are domains of one of two metallic phases that meet at a first-order boundary, such as the unpolarized metal and the half metal (phases I and II of Fig.~\ref{fig:intro}(b)). Thermodynamic probes find first-order flavor boundaries in bilayers and trilayers \cite{Zhou2021_2,Holleis2025,Patterson2025,Arp2024} and in a 13-layer stack \cite{Guo2025R13}. For six to eight layers the evidence is so far limited to sharp resistive ridges and abrupt changes of the quantum-oscillation frequencies \cite{Kumar2026dual,Kumar2025triplet,Deng2026_MagSC,Okounkova2026}. The first-order character of the boundary in the octalayer is, for now, technically still an assumption of our scenario, which compressibility measurements can test.

A first-order transition leads to macroscopic phase separation in a bulk system, but a gated two-dimensional electron system does not allow it \cite{Lorenzana2001,SpivakKivelson2004,Jamei2005,Ortix2006,SpivakKivelson2006}. If the two phases differed in density, every domain would carry a net charge, and for a density difference of $10^{12}~{\rm cm}^{-2}$ and a gate distance $d\approx30$~nm, the charging cost exceeds the energy gained by orders of magnitude (SM Sec.~S7). The coexisting phases must therefore have nearly the same density, but can differ in vertical charge distribution.

The low-energy states of rhombohedral graphene live on the two outer surfaces of the stack, a distance $\tz=(N-1)d_0$ apart ($\tz\approx2.3$~nm for $N=8$ layers with spacing $d_0$). Two phases with the same density can place their charge differently on the two surfaces [Fig.~\ref{fig:texture}(a)]. If their surface densities differ by $\delta n_L$, neighboring domains differ by a vertical dipole density $\delta p_z=e\,\delta n_L\tz$. In the octalayer, in the regime relevant for the anomalous metal, both phases hold carriers on both surfaces and can distribute them differently. Qualitatively, the half metal fills two flavors instead of four, each to twice the density, which changes the division of the charge between the surfaces and with it the dipole moment. In bilayers the flavor-ordered phases are indeed measured to be more layer polarized than the symmetric state \cite{delaBarrera2022}. Since a finite $D$ polarizes both phases, $\delta n_L$ is the difference of their layer polarizations at the same density and field (SM Sec.~S7).

The size of the domains is set by a competition between the tension $\sigma$ of the wall between the two phases, which favors a few large domains, and the dipolar interaction between the domains, which favors many small ones. The dipolar interaction lowers the effective wall tension logarithmically with the domain size $L$, $\sigma_{\rm eff}(L)=\sigma-E_{\rm dip}\ln(L/\tz)$ with $E_{\rm dip}=e^2\delta n_L^2\tz^2/4\pi\epsilon\epsilon_0$ \cite{SpivakKivelson2004,Jamei2005,NgVanderbilt1995}. Minimizing the wall energy per area, $\sigma_{\rm eff}(L)/L$, selects a finite size (SM Sec.~S7),
\begin{equation}
L^*\simeq \tz\,\exp\!\left(1+\frac{\sigma}{E_{\rm dip}}\right).
\label{eq:Lstar}
\end{equation}

The gates are a crucial element of the mechanism, as they both simultaneously enable the microemulsion and limit it: they enforce equal density, and they screen the dipolar interaction beyond the gate distance, which cuts off the logarithm. A microemulsion therefore exists only for $\tz\lesssim L^*\lesssim d$. For a larger wall tension the domains coarsen, and the boundary becomes an ordinary first-order line with pinned walls.

The microemulsion occupies a strip around the line $D^*(n)$ on which the two phases are degenerate [Fig.~\ref{fig:intro}(b)]. Away from $D^*$ the unfavored phase costs $\delta p_z|D-D^*|$ per area, and the mixture survives while the dipolar gain, of order $E_{\rm dip}/L^*$, exceeds the cost. The width of the strip is $\Delta D\sim E_{\rm dip}/L^*\delta p_z$, which grows in proportion to $\delta n_L$ and reaches the order of mV/nm for $\delta n_L\sim10^{12}$~cm$^{-2}$ (SM Sec.~S7). Across the strip, the area fraction $x$ of the paired phase grows from zero to one, and the morphology changes as in Fig.~\ref{fig:texture}(b): paired droplets in a gapless matrix, stripes near $x=1/2$, then gapless droplets in a paired matrix \cite{GarelDoniach1982,SeulAndelman1995,NgVanderbilt1995}. The connectivity of the paired phase is thus tuned continuously within one device, which forms the basis of the signatures discussed in Sec.~\ref{sec:signatures}.

\section{From the microemulsion texture to a network of dissipative rotors}
\label{sec:network}

We now map the microemulsion onto the dissipative quantum-rotor model of granular superconductors \cite{KKS2019,FeigelmanLarkin1998,SOK2008,Beloborodov2007} and trace its coefficients back to the host electron system.

\subsection{The droplet phases as dissipative rotors}
\label{sec:rotoraction}

On the side of the strip on which the paired phase forms droplets $M_i$ of size $L\sim L^*$, separated by strips of matrix of width $w\sim L$, the droplets act as separate superconducting grains if the condensate resolves the texture, which is decided by the coherence length $\xiz=\vS/\pi\Delta_0$ of the paired phase, with $\vS$ its Fermi velocity and $\Delta_0$ its gap. For $\xiz\gg L$ the pair field averages over the texture (SM Sec.~S1) and the system is a uniform superconductor. For $\xiz\lesssim L$ each droplet has its own order parameter, $\Delta_0e^{i\theta_i(\tau)}$ on $M_i$, and well below the local pairing temperature $\Tco$ the phases are the only dynamical variables. Integrating out the electrons gives \cite{AES1982,SchonZaikin1990,KKS2019}
\begin{align}
S=\sum_i\!\int\! d\tau\,\frac{\dot\theta_i^2}{2E_C}
&+\sum_i\frac{\alpha_i}{4\pi}\sum_{\Omega}|\Omega|\,|\widetilde\theta_i(\Omega)|^2\nonumber\\
&-\sum_{ij}\!\int\! d\tau\,J_{ij}\cos(\theta_i-\theta_j).
\label{eq:rotors}
\end{align}
The three terms of Eq.~\eqref{eq:rotors} [Fig.~\ref{fig:texture}(c)] are the charging of a droplet, the damping of its phase, and the Josephson coupling to its neighbors. The charging energy $E_C=E_Q+E_g$, the cost of adding a Cooper pair to a droplet, has a quantum part $E_Q=4/\mathcal NL^2$, set by the density of states $\mathcal N$, and a geometric part $E_g=4e^2/C_{\rm geom}$ (SM Sec.~S1). For droplets of tens of nanometers $E_C\gg\Delta_0$, so an isolated droplet has a well-defined number of pairs and, by number--phase conjugacy, a strongly fluctuating phase. The second term is ohmic damping of strength $\alpha_i=g_i/g_Q$, with $g_i$ the conductance between droplet and matrix and $g_Q=4e^2/h$. We write it to quadratic order in the phase, which leaves out slips of the phase by $2\pi$, and return to them in Sec.~\ref{sec:twoT}.

We pause to summarize briefly the physics of the Schmid transition and place it in the context of our analysis. A Josephson junction shunted by a resistance $R$ changes its ground state at $R=\Rq=h/4e^2$ \cite{Schmid1983,bulgadaev1984,Chakravarty1982,Fisher1986}. For $R>\Rq$ quantum fluctuations delocalize the phase, and the junction is resistive for any Josephson energy. For $R<\Rq$ the shunt pins the phase. For the phase difference of two droplets, each shunted to the matrix, the pinned side is $\alpha_i>2$. Dissipation near this point has been invoked for the saturation in films, whose sheet resistance is of order $\Rq$ \cite{Mason99,KapitulnikMasonKivelson2001}. A droplet in a clean metal is in the opposite limit. Each channel across its wall adds about one half to $\alpha_i$, which gives $\alpha_i\approx6$--$12$ for a transparent droplet of $30$~nm (SM Sec.~S9). Its phase is strongly damped, and whether the network orders depends on the Josephson coupling $J_{ij}$ between the droplets rather than on the physics of the Schmid transition. The superconductor--metal transition of Ref.~\cite{KKS2019} is likewise not a Schmid transition, as it is set by the competition between the Josephson coupling and quantum slips of the phase of a grain, and not by a resistance that crosses $\Rq$ (Sec.~\ref{sec:twoT}).

\subsection{What can damp the phase and prevent pairing?}
\label{sec:bathorigin}

A neutral fluctuation $\phi$ of the spin, valley, or layer polarization cannot damp the phase of a superconductor, since its lowest-order coupling to the pair field $\Delta=|\Delta|e^{i\theta}$ that conserves charge is $g\phi|\Delta|^2$, which involves the amplitude and not the phase. The phase can be removed from the pair field by the gauge transformation $\psi\to e^{i\theta/2}\psi$ of the electrons, after which it appears only as $\partial_\tau\theta$ multiplying the charge density and as $\nabla\theta$ multiplying the current (SM Sec.~S2). A bath therefore damps the phase only through its own charge and current, and charge conservation fixes the result,
\begin{equation}
{\rm Im}\,\Sigma^R_\theta(\qq,\Omega)\propto q^2\,\Omega\,{\rm Re}\,\sN(\qq,\Omega),
\label{eq:ImSigma}
\end{equation}
where $\Sigma_\theta$ is the self-energy of the phase and $\sN$ the conductivity of the normal component. A uniform phase, $\qq=0$, cannot be damped, so damping needs a texture with $q\sim1/L$, and the damping is ohmic, that is, linear in $\Omega$, only if the bath conducts at low frequency.

Collective modes do not conduct at low frequency and cannot provide ohmic damping (SM Sec.~S2). Gapped modes, such as Ising magnons, valley modes stiffened by Hund's coupling, and gated plasmons, absorb nothing below their gap. Neutral Goldstone modes couple to the current only through further gradients of their own field, which gives super-ohmic damping without dc dissipation \cite{CaldeiraLeggett1983,ChakravartyKZH1987}. The one loophole in this analysis is a soft mode at a continuous transition that is overdamped only by a Fermi surface \cite{Millis1993} and is absent at a first-order boundary. The bath is therefore a gapless electronic continuum, namely the Fermi surface of the phase that stays metallic [Fig.~\ref{fig:texture}(a)].

\subsection{Why does the bath stay normal?}
\label{sec:bath}

The matrix can act as the bath only if it stays gapless next to the droplets, which Ref.~\cite{KKS2019} assumes and which, we argue, can be an intrinsic property of a multilayer system. We quantify the different ways of preventing pairing by one number, the energy mismatch $\Em$ between the two single-particle states that would form a Cooper pair in the matrix. Ising spin--orbit coupling for equal-spin pairs, an exchange splitting for opposite-spin pairs \cite{Clogston1962Pauli,Chandrasekhar1962Pauli}, and a valley mismatch are examples that can give rise to such energy mismatch. A momentum-polarized phase in which the pockets occupied in the two valleys are not related by $\kk\to-\kk$ \cite{Jung2015,Dong2023flocking} is another. A mismatch cuts off the Cooper logarithm much as temperature does, so the matrix has no zero-momentum instability of its own for $\Em\gg\Delta_0$ (SM Secs.~S3 and S8). It may still pair at a finite momentum \cite{FuldeFerrell1964,LarkinOvchinnikov1964}, but only at a lower temperature, above which it is the normal bath.

The greater danger to the bath is the proximity effect of the droplets \cite{deGennes1964}. Let $\ETh=\vN/w$ be the Thouless energy of a ballistic strip, with $\vN$ the Fermi velocity of the matrix. For $w\sim\xiz$ and carriers in the matrix much faster than the paired band, $\vN\gg\vS$, the strips are short: $\ETh\gg\Delta_0$, or $w\ll\xiN=\vN/\pi\Delta_0$. Without a mismatch they would be fully proximitized, so that the droplets would lock their phases at $\Tco$ and the matrix would be gapped, which leaves neither a bath nor an anomalous metal. The energy mismatch prevents such a gap formation as pair partners at the same energy differ in momentum by $\Em/\vN$, so the pair amplitude acquires a phase $s/\xim$ along a path of length $s$, with $\xim=\vN/\Em$ \cite{FuldeFerrell1964,LarkinOvchinnikov1964,Buzdin2005}, and for $\xim\ll w$ pairs dephase before they cross. For the bath to remain metallic, the regime of interest is
\begin{equation}
\Delta_0\ll\ETh\ll\Em,
\qquad\text{or}\qquad
\xim\ll w\ll\xiN .
\label{eq:hierarchy}
\end{equation}
It is important to stress that nothing guarantees such a hierarchy in general, but R8G on WSe$_2$ appears to exhibit it (Table~\ref{tab:R8G}).

The same energy mismatch weakens the Josephson coupling and can even make its sign alternate. Along a single trajectory between two droplets the energy mismatch only shifts the phase of the Andreev loop that carries the supercurrent \cite{Andreev1964,KulikOmelyanchuk1977,Beenakker1991}. Trajectories of different length then interfere, and the coupling between neighbors is reduced from its short-junction value $J_{\rm nn}(0)\simeq c_{\mathcal T}N_{\rm ch}\Delta_0$, for $N_{\rm ch}$ channels with transparency factor $c_{\mathcal T}$, by a factor $f(w/\xim)$ that oscillates and, for round droplets, decays as $\xim/w=\ETh/\Em$ (SM Sec.~S4). The sign of the coupling alternates on the scale $\pi\xim$, as in ballistic junctions through a ferromagnet \cite{BuzdinBulaevskiiPanyukov1982,Ryazanov2001,Buzdin2005}, so a network with a broad distribution of strip widths can be frustrated. In this work we only focus on the unfrustrated case, whose ordering temperature is an upper bound for the frustrated network ordering temperature (SM Sec.~S4). The uniform Josephson coupling is
\begin{equation}
\widetilde J(0)\simeq\mathcal A\,\Delta_0\frac{\ETh}{\Em},
\qquad
\mathcal A=\frac{z}{2}\,c_{\mathcal T}N_{\rm ch}C\,|\sin\bar y|,
\label{eq:Jzero}
\end{equation}
with $z$ the number of neighbors, $\bar y=\Em/\ETh$, and $C$ a geometric constant of order one. The prefactor $\mathcal A$ is not small in general.

Finally, dephasing suppresses the coherent coupling between droplets but not their damping. A time-dependent phase is a voltage, $\hbar\dot\theta_i=2eV_i$, which drives charge across the droplet boundary by Andreev conversion. For $\Em\gg\ETh$ the converted electron and hole dephase before they reach the next droplet and relax into the continuum of the matrix. The local dissipative conductance, and with it $\alpha_i$, thus stays intact, and the energy-mismatched Fermi surface of the matrix is the ohmic bath of Eq.~\eqref{eq:rotors} (SM Sec.~S2), obtained without disorder and without an external metallic layer.

\subsection{What happens when phases lock?}
\label{sec:twoT}

In a homogeneous BCS superconductor one temperature corresponds to two phenomena: pairs form and lock their phases at the same $\Tc$, whereas in the network the two temperatures separate. Pairing develops on the droplets at $\Tco$, and global coherence sets in when
\begin{equation}
1=\widetilde J(0)\,\chi_\theta(\Ts),
\quad
\chi_\theta(T)=\!\int_0^{1/T}\!\!d\tau\,\big\langle e^{i\theta(\tau)}e^{-i\theta(0)}\big\rangle,
\label{eq:ordering}
\end{equation}
where $\chi_\theta$ is the susceptibility of a single damped rotor (SM Sec.~S5). The susceptibility measures how long an isolated droplet remembers its phase, and the network orders when the Josephson field of its neighbors, acting over the memory time, can align it.

\begin{figure*}[t]
\centering
\includegraphics[width=\textwidth]{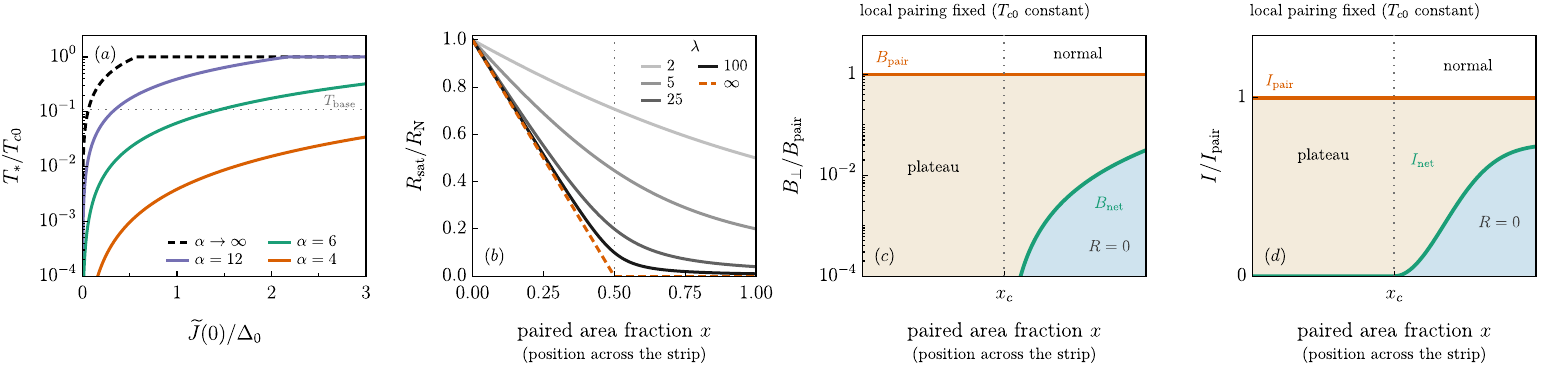}
\caption{(a) Phase-ordering temperature $\Ts$ in units of the pairing temperature $\Tco$, Eq.~\eqref{eq:Tstar}, versus the coupling $\widetilde J(0)/\Delta_0$ for several values of the damping $\alpha$ at $\Delta_0/E_C=10^{-3}$. The dashed line is the limit $\alpha\to\infty$, and the dotted line marks the nominal base temperature of Ref.~\cite{Okounkova2026}, $T_{\rm base}=0.11\,\Tco$. The curves are flat where $\Ts$ reaches $\Tco$. (b) Plateau resistance of a two-component medium, Eq.~\eqref{eq:brugg}, versus the area fraction $x$ of the paired phase for several conductivity ratios $\lambda$. The fraction $x$ is the position across the coexistence strip and not the carrier density. (c) Schematic perpendicular-field scales versus $x$ at a fixed pairing temperature $\Tco$: the field $B_{\rm pair}$ at which pairing is lost and the field $B_{\rm net}$ at which the network loses coherence, which vanishes at the connectivity threshold $x_c$. (d) Schematic current scales versus $x$, with the same convention.}
\label{fig:signatures}
\end{figure*}

The time behavior of susceptibility is governed by the bath. Without damping, the charging energy erases the phase exponentially in time. Ohmic damping turns the decay into a power law, $\tau^{-2/\alpha}$, and for $\alpha>2$ the susceptibility diverges as $T\to0$. At the mean-field level a strongly damped network therefore always orders, at
\begin{equation}
\frac{\Ts}{\Tco}\simeq1.76\left[A_\alpha\frac{\widetilde J(0)}{\Delta_0}\right]^{\frac{\alpha}{\alpha-2}}
\left(\frac{\Delta_0}{E_C}\right)^{\frac{2}{\alpha-2}},
\label{eq:Tstar}
\end{equation}
with the BCS relation $\Delta_0=1.76\,\Tco$ and $A_\alpha$ a number of order one [SM Sec.~S5 and Fig.~\ref{fig:signatures}(a)]. For $\alpha\to\infty$ Eq.~\eqref{eq:Tstar} gives the classical result $\Ts\to\widetilde J(0)$.

We highlight again that the droplets are far on the pinned side of the Schmid transition (Sec.~\ref{sec:rotoraction}), where strong damping protects coherence rather than destroying it, and $\Ts$ grows with $\alpha$. The ordering temperature is low for two reasons that act together: dephasing in the matrix weakens the coupling, $\ETh/\Em\ll1$, and at finite $\alpha$ the charging energy lowers it further through $\Delta_0/E_C\ll1$. The anomalous metal thus reflects separated scales rather than a critical damping, which is why $R_{\rm sat}$ need not be universal.

We pause to discuss how Eq.~\eqref{eq:Tstar} differs from the ordering temperature in the theories of superconducting grains in a metal \cite{FeigelmanLarkin1998,FeigelmanLarkinSkvortsov2001Proximity,SOK2008,KKS2019}. There the network orders at a temperature comparable to the Josephson coupling \cite{KKS2019}, as Eq.~\eqref{eq:Tstar} gives for $\alpha\to\infty$, unless quantum slips of the phase by $2\pi$ destroy the order altogether. The slips limit the phase memory of a grain to a time that grows exponentially with its damping, and if the coupling is weaker than the inverse of this time the ground state is a metal. For the droplets considered here, which are small and have a charging energy far above $\Delta_0$, such slips would typically be too frequent for the coupling of Eq.~\eqref{eq:Jzero} to order the network at any temperature (SM Sec.~S5). Our $\Ts$ is higher, and finite, because the walls between two metallic phases can be transparent. Open channels are expected to suppress the slips, as they suppress the Coulomb blockade \cite{Matveev1995,Nazarov1999}, so that a droplet remembers its phase long enough for the network to order. For transparent walls the anomalous metal is therefore a regime, $\Ts<T<\Tco$, above a superconducting ground state, while for reflecting walls or strongly frustrated couplings it becomes a zero-temperature state.

\section{Experimental signatures}
\label{sec:signatures}

The mapping onto the rotor network has three natural consequences for transport: a resistance plateau that the gates can tune, two perpendicular-magnetic-field scales, and two current scales (Fig.~\ref{fig:signatures}). These consequences follow from two key physical properties of our description of the anomalous metal and can be understood without Sec.~\ref{sec:network}. Pairing sets in locally at $\Tco$, and the phases of different paired regions lock only at a lower temperature $\Ts$. In between, the sample is a mixture of paired regions and normal matrix, whose paired area fraction $x$ is set by where the gates place the system inside the coexistence strip of Sec.~\ref{sec:microemulsion}. We want to clarify that the fraction $x$ is not the carrier density. Rather, in the case of rhombohedral graphene, it measures the effective position in the $D$ versus $n$ plane across the strip, i.e., the distance $D(n)-D^*(n)$ from the first-order line in units of the width of the strip [Fig.~\ref{fig:intro}(b)], which makes $x$ a function of both gates. Moreover, the gates can also change $\Tco$ itself, and an SC or AM pocket can thus be quenched in the $D$ versus $n$ plane without going through the transition we are proposing, simply by suppressing the pairing in the droplets. In that context, Fig.~\ref{fig:signatures}(b)--(d) and the accompanying discussion are carried out at fixed $\Tco$.

\subsection{Resistance plateau}
\label{sec:Rsat}

For $\Ts<T<\Tco$ the paired regions carry no supercurrent across the sample, and the resistance settles on a plateau set by their area fraction. Their phases slide under bias, and they act as inclusions of high conductivity $\sS$ in a matrix of conductivity $\sN=1/\RN$. We estimate the resistance of the mixture in the two-dimensional effective-medium approximation \cite{Bruggeman1935,Landauer1952,Kirkpatrick1973}. With $\lambda=\sS/\sN$,
\begin{equation}
\frac{R_{\rm sat}}{\RN}=\frac{2}{(2x-1)(\lambda-1)+\sqrt{(2x-1)^2(\lambda-1)^2+4\lambda}},
\label{eq:brugg}
\end{equation}
which reduces to $1-2x$ for $\lambda\gg1$ and $x<1/2$ [Fig.~\ref{fig:signatures}(b)]. The ratio is $\lambda\simeq\alpha\RN/2\pi\Rq$ for a round region that exchanges charge with the matrix through a boundary conductance $\alpha g_Q$, with $\RN$ the sheet resistance (SM Sec.~S6). In films, where $\RN\sim\Rq$, any strongly damped grain has $\lambda\gg1$. In a good metal with mean free path $\ell$ the same expression gives $\lambda\simeq(4/\pi)\,a/\ell$ for a region of radius $a$ with transparent walls. A paired region whose phase is not locked to its surroundings thus lowers the resistance only if it is larger than the mean free path (Sec.~\ref{sec:R8G}).

The plateau is flat, since below $\Tco$ the pairing amplitude is saturated, and it is not universal, since it depends on $x$, on $\lambda$, and on the morphology. It is also tunable: the gates change $x$ across the strip, so $R_{\rm sat}$ evolves continuously from $\RN$ toward zero, as along the superconducting river of the heptalayer \cite{Kumar2025triplet}, unless disorder pins the paired regions (Sec.~\ref{sec:R8G}). The connectivity that lowers $R_{\rm sat}$ also adds Josephson links, so $\widetilde J(0)$ and $\Ts$ rise with $x$ until $\Ts$ enters the measurement window.

We note that while a flat and non-universal plateau is also generic in granular films and arrays \cite{KKS2019}, there it is a structural texture that fixes the paired fraction. In the microemulsion scenario we are proposing, the gates move $x$ reversibly in one device, along a line in the $(n,D)$ plane set by the flavor boundary, and an in-plane field, which acts on the spin polarization of the two phases, shifts their balance and with it $x$ (SM Sec.~S10), whereas it would not change a structural texture.

\subsection{Two perpendicular-magnetic-field scales}
\label{sec:Bc}

A direct consequence of our model is that the perpendicular magnetic field destroys phase coherence and pairing at different scales [Fig.~\ref{fig:signatures}(c)]. The lower scale is set by the properties of the superconducting droplet network. The field imprints phases on the Josephson couplings and frustrates the loops of the texture \cite{vanderZant1996,FazioVanDerZant2001}. Coherence is then lost once a typical loop of area $A_{\rm loop}$ encloses about one flux quantum, $B_{\rm net}\sim\Phi_0/A_{\rm loop}$, with $\Phi_0=h/2e$. The higher magnetic field scale is set by a single paired region/droplet: it is the upper critical field of the paired phase, $B_{\rm pair}\simeq\Phi_0/(2\pi\xiz^2)$, and is larger still for a region smaller than $\xiz$ (SM Sec.~S6). Since a loop encloses many coherence areas, $B_{\rm net}\ll B_{\rm pair}$. Zero resistance is lost at $B_{\rm net}$, while pairing persists up to $B_{\rm pair}$ and in between, the sample sits on the resistance plateau. Similar values of $\Tco$ therefore need not imply similar critical fields.

Two field scales are a natural consequence of a Josephson array \cite{FazioVanDerZant2001}, but what distinguishes the self-generated texture is that the loop area is not fixed by fabrication. Near the connectivity threshold $x_c$, the largest loops are set by the correlation length of the network, which in two-dimensional percolation diverges as $|x-x_c|^{-4/3}$ \cite{StaufferAharony1994}. The lower field should therefore collapse continuously on approaching the boundary of the zero-resistance region (SM Sec.~S6). It is worth noting, however, that the upper field stays fixed only as long as $\Tco$ does: since $B_{\rm pair}\propto\Tco^2$, it falls wherever the gates weaken the pairing itself.

\subsection{Two current scales}
\label{sec:Ic}

Likewise, a current destroys phase coherence and pairing at different scales [Fig.~\ref{fig:signatures}(d)]. A paired region loses its condensate once the Doppler shift $p_Fv_s$ of the quasiparticle energies, with $v_s$ the superfluid velocity, reaches $\Delta_0$ \cite{Bardeen1962}. For a region of width $L$, this criterion gives $I_{\rm pair}\sim ek_F\Delta_0L/(2\pi\hbar)$. The network gives way earlier, once the current exceeds the combined critical current of the Josephson links across its weakest cut, $I_{\rm net}\sim(2e/\hbar)\sum_{\rm cut}|J_{ij}|$ (SM Sec.~S6). At $I_{\rm net}$, the phases begin to slip and a voltage develops while every region remains paired with the condensate ultimately being only destroyed at $I_{\rm pair}$. As the gates reduce $x$, $I_{\rm net}$ decreases with the number and strength of the links and vanishes where zero resistance is lost, whereas $I_{\rm pair}$ varies only through $\Tco$ (which itself depends on $n$ and $D$). In the anomalous metal, only the outer feature survives, with a finite resistance at currents below it.

We note that such two nonlinear features in magnetic field or current dependence of resistivity could also in principle arise from vortex depinning, heating, or multiband superconductivity. The discriminating prediction is therefore their gate dependence, set jointly by $n$ and $D$ through the position within the strip. The inner field and current scales track the zero-resistance region and collapse at its boundary, whereas the outer ones continue to follow $\Tco$ across it.

\section{Application to eight-layer rhombohedral graphene}
\label{sec:R8G}

We now ask whether R8G on WSe$_2$ \cite{Okounkova2026} provides the four ingredients explained in earlier sections.

\subsection{Minimal model}

The low-energy states of rhombohedral graphene predominantly reside on the two outer surfaces of the stack \cite{Guinea2006,Min2008,KoshinoMcCann2009,Zhang2010ABC}. Eliminating the dimerized orbitals leaves, for each valley $\xi$ and spin $s$, a two-band Hamiltonian in the surface orbitals, $H^{(\xi,s)}=\bar\varepsilon_{\xi s}\sigma^0+\bm d_{\xi s}\cdot\bm\sigma$, with $d_z$ the potential difference between the surfaces (SM Sec.~S8). The bands are strongly layer polarized, and the displacement field turns the band bottom into a Mexican hat (SM Fig.~S2). In thick stacks the applied field becomes screened and quantitative layer potentials require a self-consistent calculation \cite{Kolar2023,Kumar2026dual,Krotzsch2026}, which we do not attempt. Similarly we avoid self-consistent symmetry breaking analysis and instead we add a spin splitting $h$, which stands for the interaction-driven flavor polarization \cite{Zhou2021_2,Chatterjee2022intervalley} and interpolates between the unpolarized metal and the half metal. Finally we include an Ising spin--orbit coupling $\lambda_I\tau^zs^z$ induced by WSe$_2$ \cite{Zhang2023Ising,Holleis2025,Patterson2025,Yang2025}. The spin--orbit coupling acts on the adjacent surface only, so a band inherits it in proportion to its electronic wavefunction weight $\wT$ there.

Two kinds of Fermi surfaces emerge (SM Sec.~S8), in line with the dual-surface picture of thick stacks \cite{Kumar2026dual,Krotzsch2026}. A slow band, localized on the surface remote from WSe$_2$, has negligible spin--orbit coupling, a large density of states, and a small velocity. Pairing occurs in this band \cite{Okounkova2026,Kumar2026dual}, and its small velocity keeps $\xiz$ short. A fast band, by contrast, has about half of its weight on the side adjacent to WSe$_2$. Its equal-spin partners in opposite valleys are therefore split by $\Em=2\lambda_I\wT\simeq1$--$2$~meV for $\lambda_I=1$--$2$~meV, comparable to the values measured in thinner stacks on WSe$_2$ \cite{Zhang2023Ising,Holleis2025,Patterson2025}. As the response to an in-plane field points to equal-spin pairing \cite{Okounkova2026,Kumar2025triplet,Guo2025R13}, the fast band cannot pair at zero momentum and instead serves as the bath as we explained previously. This assignment of flavors and symmetry-breaking is the simplest one for the octalayer, though not the only possible one (Sec.~\ref{sec:bath}). For the pairing itself, we assume a weak-coupling instability driven by an unspecified attraction and take $\Tco$ from experiment.

\begin{table*}[t]
\caption{Conditions of the mapping and whether R8G satisfies them (inputs from Ref.~\cite{Okounkova2026} and SM Table~S2). For the satisfied conditions the last column gives the ratio of the scales.}
\label{tab:R8G}
\begin{ruledtabular}
\begin{tabular}{llll}
Condition & Role & Scales in R8G & Status \\
\hline
$\Delta_0\ll\ETh\ll\Em$ & matrix strips are short and not proximitized & $15~\mu$eV, $0.3$~meV, $1$--$2$~meV & satisfied, $20$ and $3$--$7$ \\
$\Delta_0\ll E_C$ & phase of an isolated droplet fluctuates & $15~\mu$eV, $E_C\geq0.9$~meV & satisfied, $\geq60$ \\
$\alpha>2$ & damped network orders at low temperature & $\alpha\approx6$--$12$ for one droplet & satisfied, $3$--$6$ \\
$\xiz\lesssim L$ & droplets are separate grains & $\geq33$~nm, $\approx30$~nm & marginal, only at the largest $\Tco$ \\
$\Ts<T_{\rm base}$ & plateau persists to base temperature & $1$--$100$~mK, below $20$~mK & satisfied if $\alpha\lesssim8$ \\
$\lambda\simeq(4/\pi)a/\ell\gg1$ & plateau lies well below $\RN$ & $\ell\approx6~\mu$m & not met, needs $a\gg6~\mu$m \\
$\tz\lesssim L^*\lesssim d$ & microemulsion forms & $\tz=2.3$~nm, $d\approx30$~nm & open, needs $\delta n_L\gtrsim10^{11}$~cm$^{-2}$ \\
\end{tabular}
\end{ruledtabular}
\end{table*}

\subsection{Scales and comparison with experiment}

In Table~\ref{tab:R8G} we list the conditions for the mapping of R8G to our model and whether R8G satisfies them. Overall we find that R8G meets the conditions on the bath and on the damping (first three rows), with a weak point being the experimental coherence length $\xiz\approx33$~nm, comparable to the size of the texture, so the grains are resolved only marginally, and only at the $n$ and $D$ values where the pairing is strongest. Toward the far edge of the experimentally seen pocket the pair-breaking field falls to a few millitesla \cite{Okounkova2026} and $\xiz$ grows to several hundred nanometers, such that only larger (micron-size) units can act as grains there. Finally, whether R8G meets the microemulsion window is not known. The window requires the surface densities of the two phases to differ by about $10^{11}$~cm$^{-2}$ or more, which has not been measured and exceeds a simple estimate (SM Sec.~S7).

The ordering temperature is expected within one to two orders of magnitude below $\Tco$. A droplet of $30$~nm with transparent walls has $\alpha\approx6$--$12$ and a few channels facing each neighbor, for which Eq.~\eqref{eq:Jzero} gives $\mathcal A\approx2.5$--$7.5$ and a coupling $\widetilde J(0)$ of the order of $\Delta_0$. Such a coupling is not weak, and for $\alpha\to\infty$ the network would order just below $\Tco$. With the charging energy of SM Table~S2, Eq.~\eqref{eq:Tstar} gives $\Ts$ between about $1$~mK and a sizable fraction of $\Tco$, depending mostly on $\alpha$ [Fig.~\ref{fig:signatures}(a) and SM Sec.~S9]. The plateau of the anomalous-metal pocket, flat down to below $20$~mK, then requires the lower end of the range, $\alpha\lesssim8$ for $\widetilde J(0)\approx\Delta_0$, less transparent walls, or frustrated couplings. Conversely, for transparent walls $\Ts$ cannot be far below the base temperature $T_{\rm base}$ of the experiment.

Another weak element of the experimental comparison is that the saturating resistance is not (yet) captured quantitatively. The measured $R_{\rm sat}/\RN\approx0.1$--$0.4$ corresponds to $x\approx0.3$--$0.45$ for $\lambda\gg1$ (as a reminder, $\lambda=\sS/\sN$ measures how much better a paired region conducts than the matrix), but the normal state, with a sheet conductance approaching $1000\,e^2/h$ and a mean free path of about $6~\mu$m \cite{Okounkova2026}, is such a good metal that a single droplet of $30$~nm has $\lambda<10^{-2}$ and does not lower the resistance noticeably below $\RN$. A value $\lambda\gtrsim1$ therefore requires phase-locked units of several microns, comparable to the mean free path and to the device, and the measured height would require $\lambda\approx6$--$100$ below the connectivity threshold, that is, units of tens to hundreds of microns, much larger than the device (SM Sec.~S9). To circumvent this, units of micron size can be clusters of droplets locked by their strongest links, which reach this size close to the connectivity threshold, or domains produced by long-range disorder, as defects far less dense than the carriers, for example in the hBN, shift the local position in the strip over distances of their spacing and the paired phase collects where the shift favors it (SM Sec.~S7). Units of this size have $\alpha\sim10^3$, and two of them a micron apart should not lock their phases far above $20$~mK, where the thermal length of the matrix reaches their separation, in line with a plateau that stays flat down to the base temperature (SM Sec.~S9). With such explanation, the plateau should depend on the pair of voltage probes once the probe spacing approaches the size of these units, while the pocket boundaries, which are set by the band structure, should not. This line of reasoning and physical mechanism is at least partly supported by the less homogeneous second device of Ref.~\cite{Okounkova2026}, which indeed shows such a dependence. The plateau is also flat across the isolated pocket \cite{Okounkova2026}, whereas Eq.~\eqref{eq:brugg} makes $R_{\rm sat}$ vary continuously with $x$, which again points to paired regions that the gates do not reshape, such as domains pinned by disorder (SM Sec.~S10). Its abrupt step to zero at the superconductor \cite{Okounkova2026} is expected where $\Ts$ crosses $T_{\rm base}$.

Fields and currents distinguish the network behavior from a single paired region. In the region where an in-plane field has merged the two pockets, pairing features at one gate setting survive to $0.3$~T while zero resistance is lost at $4$~mT \cite{Okounkova2026}. The lower field need not be the upper critical field of a second condensate with a $300$~nm coherence length. In the network picture it is the network scale, and $\Phi_0/B_{\rm net}$ corresponds to loops about $0.7~\mu$m across, the scale of the micron-size units discussed above. The two critical currents at one gate setting, about $14$ and $20$~nA in Fig.~3(c) of Ref.~\cite{Okounkova2026}, correspond to $I_{\rm net}$ and $I_{\rm pair}$ (although heating may lower both values, SM Sec.~S9). The inner current falls to zero toward the anomalous metal regime, while the outer one persists [Fig.~\ref{fig:signatures}(d)], and the two-step behavior sets in where a peak of the normal-state resistance marks the flavor boundary \cite{Okounkova2026}. Along a gate sweep both field scales fall \cite{Okounkova2026}. The inner one vanishes with zero resistance, as $B_{\rm net}$ should, and the outer one follows the onset temperature toward the far edge of the anomalous metal, a weakening of the pairing itself that Fig.~\ref{fig:signatures}(c), drawn at fixed $\Tco$, does not include.

\section{Discussion}
\label{sec:discussion}

We first address whether the anomalous metal observed in the experiment is a finite-temperature regime or a zero-temperature state. For transparent walls, our theory predicts the former: the anomalous metal is bounded from below by an ordering temperature $\Ts$ that depends steeply on the damping of the bath and on the coupling between the droplets. With the parameters of Table~\ref{tab:R8G}, Eq.~\eqref{eq:Tstar} places $\Ts$, as an order-of-magnitude estimate, between $1$ and $100$~mK, and the flat plateau of the anomalous-metal pocket restricts it to the lower part of this range (Sec.~\ref{sec:R8G}). We propose that  cooling toward $1$~mK would therefore help experimentally decide if the anomalous metal behavior in this system is a regime (i.e. finite temperature range physics) or a state (i.e. persists to $T\to 0$). Importantly, the existing data already contain part of the answer: in the middle of the merged region, the resistance first settles on a plateau and then drops to zero at a lower temperature~\cite{Okounkova2026}, which in our language means that the pairing temperature $\Tco$ and the ordering temperature $\Ts$ both lie within the measurement window. The open question is how $\Ts$ evolves as the gates are tuned toward the anomalous metal. If $\Ts$ stays finite and only falls below the base temperature, as Eq.~\eqref{eq:Tstar} gives for any nonzero coupling between the droplets, the anomalous metal is a regime. If instead $\Ts$ vanishes at a critical gate voltage, beyond which phase slips or the sign-alternating couplings of Sec.~\ref{sec:bath} prevent ordering at any temperature, the anomalous metal beyond it is a state, separated from the superconductor by a quantum transition (Sec.~\ref{sec:twoT}).

Our picture also suggests why nominally similar devices, as well as stacks with different numbers of layers, behave differently. The pairing temperature depends on the paired band and the nature of the pairing glue alone, whereas the ordering temperature depends, in addition, on the domain size, the gate distance, the dielectric environment, the mismatch, and the transparency of the walls. Modest differences between devices can therefore leave $\Tco$ unchanged while moving $\Ts$ across the measurement window. Across the rhombohedral family, resistance saturation is occasional in bilayers and trilayers, where it is confined to the pockets with the lowest $\Tc$~\cite{Zhou2021RTG,Holleis2025,Li2024,Yang2025}, but becomes the rule for six or more layers~\cite{Deng2025_Xiaomeng,Deng2026_MagSC,Xie2025_Xiaobo,Kumar2026dual,Kumar2025triplet,Zheng2026Heptalayer,Guo2025R13,Liu2026Valley}. A possible reason is that only thick stacks host carriers with significantly different vertical charge profiles, which allows the two phases to differ substantially in their vertical polarization and a paired band to coexist with an energy mismatched one that remains a bath.

Several further measurements could test the proposal, the most direct being a search for the texture itself. Local probes of diamagnetism, compressibility, and microwave impedance~\cite{Zhang2026diamag,Vasyukov2013,BarberMaShen2022} can search for a nonuniform superconducting response inside the strip, as well as for diamagnetism that persists once zero resistance is lost. Devices with different gate distances would test the electrostatic origin of the texture, whose characteristic size must remain below $d$. Conversely, our proposal would be challenged by (i) an anomalous metal that remains uniform under probes of sufficient resolution, (ii) resistance saturation far from any first-order boundary in a clean device without a moir\'e pattern, or (iii) evidence that every Fermi surface of the matrix is gapped (SM Sec.~S10, which also lists the theoretical steps that remain open).

In this work, we have proposed a generic mechanism by which an anomalous metal can arise in a clean two-dimensional multilayer system near a first-order transition line. Close to the transition, dipolar interactions between electrons residing on opposite surfaces of the multilayer drive the formation of a microemulsion of the two competing phases, rendering the system effectively granular. When only one of the phases develops superconducting pairing and the other remains gapless (for example because its Cooper channel is energetically suppressed), a wide anomalous metal behavior window is possible. In rhombohedral graphene, we argued that layer polarization is the internal degree of freedom that allows the two phases to coexist at equal density and analogous degrees of freedom could play the same role in other gated multilayers and in moir\'e systems, where granular superconducting behavior has also been reported~\cite{Xia2025MagicContinuum,Mahapatra2025Griffiths}. We want to highlight that irrespective of whether this mechanism is at work in octalayer graphene, our proposed mechanism is a proof of principle that anomalous-metal phenomenology does not require structural disorder: both the superconducting grains and the gapless bath in which they are embedded can be generated by the electrons themselves.

\begin{acknowledgments}
We are especially grateful to M.~Yankowitz and J.~Folk for discussions that inspired many of the ideas in this work and for their detailed comments on the manuscript. We also thank M.~Banerjee, A.~Young, Z.~Lu and K.~Kol\'a\v{r} for useful discussions and work on related projects. D.~Z. acknowledges financial support from the National High Magnetic Field Laboratory through a Dirac Fellowship. The National High Magnetic Field Laboratory is supported by the National Science Foundation through NSF/DMR-2128556 and the State of Florida. C.~L. was supported by NSF CAREER Grant No.~DMR-2543710. We acknowledge the use of Claude models Opus 5.5 and Fable 5.2 (Anthropic) for help with the analysis and the writing. The authors checked the validity of all the results and claims presented.
\end{acknowledgments}

\bibliography{references}

\end{document}


\title{Supplemental Material: How can a clean multilayer quantum system become an anomalous metal?}
\author{Dmitry Zverevich}
\author{Cyprian Lewandowski}
\affiliation{Department of Physics, Florida State University, Tallahassee, Florida 32306, USA}
\affiliation{National High Magnetic Field Laboratory, Tallahassee, Florida 32310, USA}
\maketitle

\tableofcontents

\section*{Conventions and notation}
We set $\hbar=k_B=1$ unless restored explicitly, with energies in meV and lengths in nm. Matsubara Green's functions are $G(\kk,i\omega_n)=(i\omega_n-H)^{-1}$, with fermionic frequencies $\omega_n=\pi T(2n+1)$ and bosonic frequencies $\Omega_l=2\pi Tl$. Retarded functions follow from $i\Omega\to\Omega+i0^+$. The Fourier convention is $\psi(\bm r)=\sum_{\kk}e^{i\kk\cdot\bm r}\psi_{\kk}$. For Hamiltonian matrices the basis ordering is valley\,$\otimes$\,spin\,$\otimes$\,surface, with the surface basis $(A_1,B_N)$ and Pauli matrices $\tau^a$, $s^a$, $\sigma^a$ in the three spaces. Valley and spin indices are $\xi=\pm1$ ($K/K'$) and $s=\pm1$, and $\pi_\xi=\xi k_x+ik_y$. Layer $N$ is the top layer, adjacent to the WSe$_2$. The displacement field is $D=(C_tV_t-C_bV_b)/2\epsilon_0$, as in Ref.~\cite{Okounkova2026}. Bloch projectors $P_n(\kk)=\ket{u_n(\kk)}\bra{u_n(\kk)}$ are gauge invariant, so the geometric quantities of Sec.~\ref{sec:model} do not depend on the gauge of the Bloch states. Tight-binding parameters are $\gamma_0=3.16$, $\gamma_1=0.39$, $\gamma_2=-0.020$, $\gamma_3=0.315$, $\gamma_4=0.044$~eV, with lattice constant $a=0.246$~nm and $v_i=\sqrt3a\gamma_i/2$, so that $v\equiv v_0=0.673$, $v_3=0.067$, and $v_4=0.0094$~eV\,nm \cite{KoshinoMcCann2009,McCannKoshino2013}.

The symbols follow the main text. Quantities of the paired band carry the subscript S or 0 ($\vS$, $\xiz=\vS/\pi\Delta_0$), and those of the normal matrix the subscript N ($\vN$, $\kN$, $\xiN=\vN/\pi\Delta_0$, $\sN$). The energy mismatch between the two members of a Cooper pair in the matrix is $\Em$, the corresponding dephasing length is $\xim=\vN/\Em$, and the Thouless energy of a strip of width $w$ is $\ETh=\vN/w$. The distance between the two surface orbitals of the $N$-layer stack is $\tz=(N-1)d_0$ with $d_0=0.335$~nm, and $d$ is the distance to the gates.

\section{Phase action of a textured superconductor}
\label{sec:action}

\subsection{Resolving the texture}

We assume that, in the microemulsion phase, pairing occurs only in the domains $M_i$, which are embedded in a gapless normal matrix. Whether the superconducting condensate resolves this texture follows from the linearized gap equation
\begin{equation}
\Delta(\bm r) = V(\bm r)\int d^2r'\, \chi(\bm r-\bm r')\Delta(\bm r'),
\label{eq:linearized_gap}
\end{equation}
where $\chi(\bm r)$ is the real-space Cooper kernel generated by the microscopic pairing mechanism, whose origin we leave unspecified. Its range is set by the superconducting coherence length $\xiz$, such that
\begin{equation}
\chi(\qq) = \chi(0)-Kq^2+\ldots, \qquad \frac{K}{\chi(0)}\sim\xiz^2.
\end{equation}
Here $K$ is the gradient coefficient of the Cooper kernel. In real space, the kernel acts as a low-pass filter: it suppresses spatial variations of the order parameter on scales shorter than $\xiz$. To see this, we separate the pairing interaction into its spatial average and a modulation, $V(\bm r)=\bar V+\delta V(\bm r)$, where $\delta V$ contains Fourier components at momenta $|\qq|\gtrsim2\pi/L$. For $\xiz\gg L$, the leading eigenvector of Eq.~\eqref{eq:linearized_gap} is approximately uniform, with eigenvalue $\bar V\chi(0)$. The first correction is of second order in $\delta V$ and of relative size $(L/\xiz)^2$. The domain texture is then averaged over by the pair field, and superconducting coherence extends across the sample. For $\xiz\lesssim L$, the kernel resolves the individual domains. Each paired domain supports its own order parameter and phase, and the condensate separates into a network of superconducting droplets embedded in the normal matrix. The crossover between the two regimes occurs at $\xiz\sim L$.

The same argument applies when the matrix is the paired component and the droplets are not. As long as the paired region is connected, the system is a bulk two-dimensional superconductor, and the gapless droplets only reduce its phase stiffness. In the experiment of Ref.~\cite{Okounkova2026} an in-plane field places the two pockets next to each other. Signatures of local pairing then survive in both of them to a perpendicular field of order $0.3$~T, which corresponds through the Ginzburg--Landau estimate to a length of about $30$~nm, while the zero-resistance state is suppressed already at a few millitesla. The two pockets therefore differ in the connectivity of the paired region and not in the local pairing. In the superconducting pocket the paired phase forms the connected matrix around gapless islands. In the anomalous-metal pocket it forms isolated droplets in a gapless matrix, and phase coherence must be carried by the Josephson coupling between them. The anomalous metal thus needs, beyond $\xiz\lesssim L$, paired droplets that are isolated from one another.

\subsection{How small a droplet can be}
\label{sec:dropletsize}

Two further conditions limit the size of a droplet from below. First, it must contain many pair states within the gap, $\mathcal N\Delta_0L^2\gg1$, which is the criterion for superconductivity in a small grain. Second, it must not lose its pairs to the matrix faster than they form. For transparent walls the escape rate is of order $\vS/L$, which is below $\Delta_0$ only for $L$ larger than $\xiz$ by a numerical factor. This is the inverse proximity effect \cite{deGennes1964}. Both conditions read $L\gg\xiz$ up to numerical factors. For a single flavor, $\mathcal N\Delta_0\xiz^2=k_F\xiz/2\pi^2$, and the anomalous-metal pocket has $k_F\xiz\approx9$ \cite{Okounkova2026}, so that a region of area $\xiz^2$ contains less than one pair state per flavor. For $L\approx\xiz$ the two conditions are therefore met only marginally. The estimates of Sec.~\ref{sec:numbers}, which use $L\approx30$~nm, should be read as applying to droplets of at least a few coherence lengths, or to clusters of droplets.

\subsection{Action structure}

\begin{figure}[h]
\centering
\includegraphics[width=0.40\textwidth]{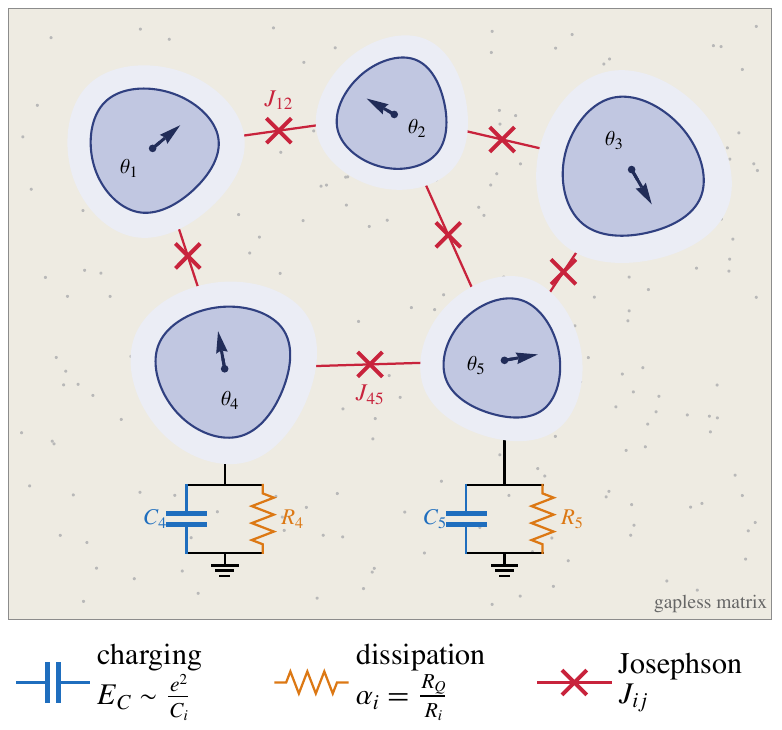}
\caption{Illustration of Eq.~\eqref{eq:rotors}. Superconducting droplets with phases $\theta_i$ are embedded in a gapless matrix and coupled by Josephson links $J_{ij}$. Each droplet has a capacitance $C_i$, which sets the charging energy $E_C$, and an ohmic shunt $R_i$ to the matrix, which damps its phase with strength $\alpha_i=\Rq/R_i$, $\Rq=h/4e^2$. The shunt and the capacitance are drawn for droplets 4 and 5 only.}
\label{fig:circuit}
\end{figure}

At temperatures well below the local pairing scale $\Tco$, amplitude fluctuations on each domain are frozen, and the superconducting phases become the relevant dynamical variables,
\begin{equation}
\Delta(\boldsymbol r,\tau)=
\begin{cases}
\Delta_0 e^{i\theta_i(\tau)}, & \boldsymbol r\in M_i,\\[2pt]
0, & \text{elsewhere}.
\end{cases}
\end{equation}
Integrating out the fermionic degrees of freedom then gives the effective action for the domain phases \cite{AES1982,KKS2019},
\begin{equation}
S\!\left[\{\theta_i\}\right] = \sum_i\int d\tau\, \frac{\dot{\theta}_i^2(\tau)}{2E_C} + \sum_i\frac{\alpha_i}{4\pi} \sum_{\Omega} |\Omega|\, |\widetilde{\theta}_i(\Omega)|^2 - \sum_{ij}\int d\tau\, J_{ij} \cos\!\left[\theta_i(\tau)-\theta_j(\tau)\right].
\label{eq:rotors}
\end{equation}
The ratio $\xiz/L$ determines whether this granular description is appropriate, but it is not itself the tuning parameter of the rotor action. Within the granular regime, the competition among charging energy, dissipation, and Josephson coupling determines whether the network develops global phase coherence. The three terms are drawn as a circuit in Fig.~\ref{fig:circuit}.

\emph{Charging energy.} The first term describes the energy cost of transferring a Cooper pair onto a domain,
\begin{equation}
E_C=E_Q+E_g, \quad E_Q=\frac{4}{\mathcal N L^2}, \quad E_g=\frac{4e^2}{C_{\rm geom}}.
\label{eq:EC}
\end{equation}
Here $E_Q$ is the contribution of the inverse quantum capacitance, $C_Q=e^2\mathcal N L^2$, and is fixed by the density of states $\mathcal N$. The geometric contribution depends on the electrodes that surround the domain, whose capacitances add in parallel. The two gates contribute $C_g\simeq2\epsilon\epsilon_0L^2/d$. The metallic matrix lies in the same plane and screens the domain charge over the Thomas--Fermi length $\lambda_{\rm TF}=2\epsilon\epsilon_0/(e^2\mathcal N)\ll L$. Approximating domain and matrix as coplanar conductors separated by an effective gap $\lambda_{\rm TF}$ gives $C_{\rm cp}\simeq 2\epsilon\epsilon_0L\ln(4L/\lambda_{\rm TF})$. The ratio $C_{\rm cp}/C_g\simeq (d/L)\ln(4L/\lambda_{\rm TF})$ shows that, for domains no larger than the gate distance, the matrix and not the gates provides the dominant geometric capacitance. The ratio of the geometric and quantum contributions,
\begin{equation}
\frac{E_g}{E_Q} = \frac{e^2\mathcal N L^2}{C_{\rm geom}},
\end{equation}
then scales as $L/\lambda_{\rm TF}$ up to a logarithmic factor and is large, so that $E_C\simeq E_g$. For the parameters of rhombohedral graphene the geometric contribution also exceeds the gap $\Delta_0=1.76\,\Tco$ by a large factor (Sec.~\ref{sec:numbers}). The hierarchy $E_C\gg\Delta_0$ has a simple meaning. An isolated domain favors a state with a well-defined number of Cooper pairs and, by number--phase conjugacy, a strongly fluctuating phase. A single domain cannot establish phase coherence on its own. Coherence must be supplied by the remaining two terms of Eq.~\eqref{eq:rotors}, which both suppress the phase fluctuations generated by the charging energy.

\emph{Ohmic dissipation.} The second term describes charge exchange between a superconducting domain and the metallic matrix. The corresponding kernel is ohmic, $\alpha(\tau)\propto1/\tau^2$ in imaginary time. Equivalently, the domain--matrix conductance $g_i$ remains finite and approximately independent of frequency below the superconducting gap. A gapped or purely bosonic environment would produce a kernel that decays faster and would not provide ohmic damping (Sec.~\ref{sec:sigma}). The dimensionless damping strength is the domain--matrix conductance in units of the conductance quantum of Cooper pairs,
\begin{equation}
\alpha_i=\frac{g_i}{g_Q}, \quad g_Q=\frac{4e^2}{h}.
\end{equation}
Equation~\eqref{eq:rotors} keeps this term to quadratic order in the phase. Its periodic form and the role of phase slips are discussed in Sec.~\ref{sec:QSMT}.

\emph{Josephson coupling between neighboring domains.} Neighboring domains are separated by strips of metallic matrix of width $w\sim L$. The Thouless energy of such a strip is the inverse of the time an electron needs to cross it, $\ETh\sim\vN/w$ in the ballistic limit and $\ETh\sim D_{\rm N}/w^2$ in the diffusive limit, with $D_{\rm N}$ the diffusion constant of the matrix. When $\ETh\gtrsim\Delta_0$, an electron crosses the normal region before it loses phase coherence on the time scale set by the gap, and the strip behaves as a short superconductor--normal--superconductor junction \cite{KulikOmelyanchuk1977,Likharev1979,Beenakker1991,Golubov2004}. The phase-dependent energy is carried by Andreev bound states, one set for each transmitting transverse channel, with a characteristic energy proportional to $\Delta_0$,
\begin{equation}
J_{\rm nn}(0) \simeq c_{\mathcal T}N_{\rm ch}\Delta_0, \quad N_{\rm ch} \simeq g_f\frac{k_FL}{\pi}.
\label{eq:Jnn}
\end{equation}
Here $N_{\rm ch}$ estimates the number of transverse channels along a facing domain wall of length $L$, and $g_f$ is the number of paired flavors. The coefficient $c_{\mathcal T}$ depends on the distribution of channel transparencies. For a transparent short junction $c_{\mathcal T}=4/3\pi$ in the normalization of Sec.~\ref{sec:Jdetuned}. The linear dependence on $\Delta_0$ follows from the Andreev spectrum of a short junction and not from a direct overlap of the order-parameter wavefunctions. For round droplets the channel count is replaced by the measure of straight lines that join the two droplets, Eq.~\eqref{eq:M0}, which is smaller than the estimate for flat walls. The effect of the mismatch $\Em$ on this coupling is derived in Sec.~\ref{sec:Jdetuned}.

\emph{Josephson coupling between distant domains.} More distant domains are coupled by coherent pair propagation through the gapless matrix. The leading contribution for $r>L$ contains one anomalous conversion at each domain--matrix interface and is of second order in $\Delta_0$,
\begin{equation}
J_{ij} = \Delta_0^2L^4\chi_C(r_{ij}),\qquad
J(r) =  \frac{\mathcal N \Delta_0^2L^4}{\vN r}\frac{T}{\sinh\left(2\pi T r/\vN\right)}\cos\left(\frac{r}{\xim}\right),\qquad \xim=\frac{\vN}{\Em},
\label{eq:Jfar}
\end{equation}
where $\chi_C(r)$ is the real-space Cooper propagator of a pair that moves through the matrix (Sec.~\ref{sec:chiC}), and one factor of $L^2$ arises from each domain. For $\Em=0$ the spatial phases of the two propagators cancel and leave a positive coupling that does not oscillate. For $\Em\neq0$ a residual phase $r/\xim$ remains, and the coupling changes sign on the scale $\pi\xim$. In a diffusive matrix the corresponding scale is $\sqrt{D_{\rm N}/\Em}$, over which the coupling both oscillates and decays. For $\Em=0$ and $T=0$, Eqs.~\eqref{eq:Jnn} and \eqref{eq:Jfar} give $J_{ij}/J_{\rm nn}\sim(L/r_{ij})^2\ll 1$ for $L\sim\xiz$, so the tail falls off algebraically from the nearest-neighbor value. At finite temperature it is further cut off as $e^{-r_{ij}/L_T}$ for $r_{ij}\gtrsim L_T=\vN/2\pi T$. In the regime $\xim\ll w$ of interest the tail oscillates many times between two droplets and its contributions largely cancel. We therefore keep only nearest-neighbor bonds.

\section{Phase self-energy from a general bath}
\label{sec:sigma}

Here we derive the phase self-energy produced by a bath, to second order in the coupling,
\begin{equation}
\Sigma^{R}_\theta(\qq,\Omega) = A_\rho^2\Omega^2\Pi_{\rho,\rho}(\qq,\Omega) + A_{\boldsymbol j}^2q_iq_j \Pi_{\boldsymbol j,\boldsymbol j}^{ij}(\qq,\Omega),
\label{eq:kernel}
\end{equation}
where $\Pi_{\rho,\rho}$ and $\Pi_{\boldsymbol j,\boldsymbol j}^{ij}$ are the retarded density and current response functions of the bath and $A_\rho$, $A_{\boldsymbol j}$ the corresponding vertices, and the Ward identity that leads to Eq.~(3) of the main text. Its real part renormalizes the compressibility and the phase stiffness. Its imaginary part is the rate at which the energy stored in a time-dependent phase texture is transferred irreversibly to the bath. 

Below $\Tc$ the phase-only action at $A_\mu=0$ is
\begin{equation}
S_\theta=\frac12\int d\tau\,d^2r\left[\kappa(\partial_\tau\theta)^2+\rho_s(\nabla\theta)^2\right]
=\frac12\sum_{q}G_\theta^{-1}(q)\,|\theta_q|^2,
\end{equation}
with $q\equiv(\qq,i\Omega)$ and $G_\theta^{-1}(q)=\kappa\Omega^2+\rho_sq^2$, where $\kappa$ is
the compressibility and $\rho_s$ the phase stiffness.

Gauge invariance under $\theta\to\theta+2\chi$,
$A_\mu\to A_\mu+\partial_\mu\chi$ lets $\theta$ enter only through the covariant combinations
$\partial_\tau\theta-2A_0$ and $\nabla\theta-2\bm A$. At $A_\mu=0$ the condensate charge and
current are therefore
\begin{equation}
\rho_c=i\kappa\,\partial_\tau\theta,\qquad
\bm j_c=\rho_s\,\nabla\theta ,
\end{equation}
with the factor $i$ of a density in imaginary time (Sec.~\ref{sec:gaugetoy}), and the most general bilinear coupling to a bath is
\begin{equation}
S_{\rm int}=\int d\tau\,d^2r\left[A_\rho\,\rho_c\,\rho_b
+A_{\bm j}\,\bm j_c\cdot\bm j_b\right],
\label{eq:Sint}
\end{equation}
with $\rho_b$ and $\bm j_b$ the bath charge and current and $A_\rho$, $A_{\bm j}$ the
vertices. This is the only place the physics enters: a bath reaches the phase through its own
charge and current.

With
$\theta(\tau,\bm r)=\sum_q e^{-i\Omega\tau+i\qq\cdot\bm r}\theta_q$ the derivatives become
multiplications, $\partial_\tau\theta\to-i\Omega\theta_q$ and
$\nabla\theta\to i\qq\,\theta_q$, so Eq.~\eqref{eq:Sint} takes the form
$S_{\rm int}=\sum_q\theta_q\,\mathcal O(-q)$ with the composite bath operator
\begin{equation}
\mathcal O(-q)=A_\rho\kappa\,\Omega\,\rho_b(-q)
+iA_{\bm j}\rho_s\,q_i\,j_b^{\,i}(-q).
\label{eq:Ocomposite}
\end{equation}
The explicit factors of $\Omega$ and $q_i$ appear already at the vertex; they are the
derivatives in $\rho_c$ and $\bm j_c$, and they are what will make the whole kernel $O(q^2)$.

Expanding in cumulants,
\begin{equation}
e^{-S_{\rm eff}[\theta]}=e^{-S_\theta}\left\langle e^{-\sum_q\theta_q\mathcal O(-q)}
\right\rangle_{\rm bath},
\end{equation}
\begin{equation}
S_{\rm eff}=S_\theta+\sum_q\theta_q\langle\mathcal O(-q)\rangle
-\frac12\sum_{q,q'}\theta_q\theta_{q'}\big\langle\mathcal O(-q)\mathcal O(-q')\big\rangle_c
+\dots
\end{equation}
The first cumulant vanishes, since $\langle\rho_b\rangle$ and $\langle\bm j_b\rangle$ are zero
at $q\neq0$ in an unperturbed bath and the $q=0$ piece is a constant absorbed into the
chemical potential. Translation invariance forces $q'=-q$ in the second, leaving
\begin{equation}
S_{\rm eff}=\frac12\sum_q\Big[G_\theta^{-1}(q)+\Sigma_\theta(q)\Big]|\theta_q|^2,
\qquad
\Sigma_\theta(q)=-\big\langle\mathcal O(q)\mathcal O(-q)\big\rangle_c ,
\end{equation}
which defines the self-energy as the correction to the inverse phase propagator. Substituting
Eq.~\eqref{eq:Ocomposite} and using the standard sign convention for the response functions,
$\Pi_{\rho,\rho}=-\langle\rho_b\rho_b\rangle_c$ and
$\Pi^{ij}_{\bm j,\bm j}=-\langle j_b^{\,i}j_b^{\,j}\rangle_c$, gives, after the continuation $i\Omega\to\Omega+i0^+$ that turns $\Omega^2$ into $-\Omega^2$, Eq.~\eqref{eq:kernel} with $A^2_\rho\to A_\rho^2\kappa^2$ and
$A^2_{\bm j}\to A_{\bm j}^2\rho_s^2$. The mixed term carries $\Omega q_i$ and vanishes for an
isotropic bath at $\qq\to0$; in any case it is constrained by the same Ward identity used
below and does not change the conclusion.

Continuing
$i\Omega\to\Omega+i0^+$, the retarded phase propagator is
\begin{equation}
G_\theta^R(\qq,\Omega)=\frac{1}{-\kappa\Omega^2+\rho_sq^2+\Sigma^R_\theta}.
\end{equation}
The real part of $\Sigma^R_\theta$ shifts $\kappa$ and $\rho_s$, that is, it renormalizes the
compressibility and the stiffness. Writing $\mathrm{Im}\,\Sigma^R_\theta=-\eta\Omega$ at small
frequency, the denominator becomes $-\kappa\Omega^2-i\eta\Omega+\rho_sq^2$, which is the
Fourier transform of
\begin{equation}
\kappa\ddot\theta+\eta\dot\theta+\rho_sq^2\theta=0 .
\end{equation}
A self-energy linear in $\Omega$ is therefore a friction force $\eta\dot\theta$ acting on the
phase, with energy delivered irreversibly to the bath at rate
$\propto\eta\langle\dot\theta^2\rangle$. This is ohmic Caldeira--Leggett damping
\cite{CaldeiraLeggett1981}. Any faster vanishing, $\mathrm{Im}\,\Sigma^R_\theta\propto\Omega^s$
with $s>1$, describes a mode that becomes underdamped as $\Omega\to0$ and carries no dc
dissipation.

The Ward identity follows from the conservation of the bath charge,
$\partial_t\rho_b+\nabla\cdot\bm j_b=0$. For retarded correlators the equation of motion gives
$\Omega\chi_{AB}=\langle[A,B]\rangle+i\chi_{\dot AB}$ when the left argument is
differentiated, and the same with $-i\chi_{A\dot B}$ for the right one. Taking $A=B=\rho_b$,
the equal-time commutator $\langle[\rho_b(\qq),\rho_b(-\qq)]\rangle$ vanishes and continuity
gives $\Omega\chi_{\rho\rho}=q_i\chi_{j^i\rho}$. Repeating on the second argument,
$\Omega\chi_{j^i\rho}=\langle[j_b^{\,i}(\qq),\rho_b(-\qq)]\rangle+q_j\chi_{j^ij^j}$, where the
commutator is the diamagnetic tensor
$q_i\langle[j_b^{\,i},\rho_b]\rangle=q_iq_jD^{ij}$ with
$D^{ij}=\langle\partial^2H/\partial k_i\partial k_j\rangle$. Combining,
\begin{equation}
\Omega^2\,\Pi_{\rho,\rho}(\qq,\Omega)=q_iq_j\Big[\Pi^{ij}_{\bm j,\bm j}(\qq,\Omega)+D^{ij}\Big].
\label{eq:ward_app}
\end{equation}
The diamagnetic term is real and frequency independent, so it drops out of every imaginary
part and we suppress it in the main text. Equivalently, Eq.~\eqref{eq:ward_app} is the
$\nu=i$ component of $\tilde q_\mu\Pi_{\mu\nu}=0$, $\tilde q_\mu=(-\Omega,\qq)$, which follows
from the invariance of $\ln Z[A]$ under $A_\mu\to A_\mu+\partial_\mu\chi$.

Two consequences are used in the main text, where they are summarized as $\mathrm{Im}\,\Sigma^R_\theta\propto q^2\Omega\,\mathrm{Re}\,\sN$. Since $\Pi^{ij}_{\bm j,\bm j}$ is regular as
$\qq\to0$, Eq.~\eqref{eq:ward_app} forces $\Pi_{\rho,\rho}\propto q^2$, so both terms in
Eq.~\eqref{eq:kernel} are $O(q^2)$ and the uniform phase mode is undamped by any bath. The second consequence concerns the limit $\Omega\to0$ at fixed $\qq$. Both terms of Eq.~\eqref{eq:kernel} contain only the current along $\qq$, and a steady current along $\qq$ would pile up charge. For a bath that keeps its own charge the damping therefore vanishes faster than $\Omega$ even if the bath is a Fermi surface, for which ${\rm Im}\,\Pi_{\rho,\rho}\propto\Omega$ and hence ${\rm Im}\,\Sigma^R_\theta\propto\Omega^3$. In the network the charge does not pile up, since the droplets exchange it with the matrix by Andreev conversion at their walls.

The exchange of charge makes the damping ohmic. Let $g$ be the conductance of the walls per unit area, $V_{\qq}=\hbar\dot\theta_{\qq}/2e$ the voltage of the condensate, and $V^{\rm b}_{\qq}$ the potential of the bath. At low frequency the charge that enters the bath through the walls leaves as a current, $g(V_{\qq}-V^{\rm b}_{\qq})=\sN q^2V^{\rm b}_{\qq}$, and the condensate loses per unit area the current
\begin{equation}
g\big(V_{\qq}-V^{\rm b}_{\qq}\big)=\frac{g\,\sN q^2}{g+\sN q^2}\,V_{\qq}.
\label{eq:exchange}
\end{equation}
This current is linear in $\dot\theta_{\qq}$ and in phase with it, as for an ohmic shunt. For $g\gg\sN q^2$ the walls drop out and ${\rm Im}\,\Sigma^R_\theta\propto q^2\Omega\,\sN$, which is the form quoted in the main text. For $g\ll\sN q^2$ the bath is an equipotential and the damping is local, ${\rm Im}\,\Sigma^R_\theta\propto\Omega\,g$, which is the second term of Eq.~\eqref{eq:rotors}. In both limits the damping is finite only if the bath conducts as $\Omega\to0$, which gapped and bosonic baths do not. The conductance $g$ belongs to single walls and does not require coherence between two droplets, so that the mismatch, which suppresses the coupling of Sec.~\ref{sec:Jdetuned}, leaves the damping in place.

Equation~\eqref{eq:ward_app} holds for the exact correlators and is violated
by approximations that do not conserve charge, such as a self-energy-dressed bubble without
the matching vertex correction. The vertices $A_\rho$ and $A_{\bm j}$ are finite constants
that we do not compute; no finite vertex can compensate a bath response that vanishes as a
power of $\Omega$.

\subsection{Constraints on the coupling terms}
\label{sec:gaugetoy}

The structure of Eq.~\eqref{eq:Sint} follows from a standard gauge transformation, which we recall for one parabolic band with a pair field $\Delta=|\Delta|e^{i\theta}$,
\begin{equation}
S=\int d\tau\,d^2r\,\Big[\sum_{s}\bar\psi_s\Big(\partial_\tau-\frac{\nabla^2}{2m}-\mu\Big)\psi_s
-\Delta\,\bar\psi_\uparrow\bar\psi_\downarrow-\Delta^*\psi_\downarrow\psi_\uparrow\Big].
\end{equation}
The transformation $\psi_s\to e^{i\theta/2}\psi_s$, $\bar\psi_s\to e^{-i\theta/2}\bar\psi_s$ makes the pair field real, $\Delta\to|\Delta|$, and generates
\begin{equation}
\delta S=\int d\tau\,d^2r\,\Big[\frac{i}{2}\,\partial_\tau\theta\,\rho+\frac12\,\nabla\theta\cdot\bm j+\frac{(\nabla\theta)^2}{8m}\,\rho\Big],
\qquad
\rho=\sum_s\bar\psi_s\psi_s,\quad
\bm j=\frac{1}{2mi}\sum_s\big[\bar\psi_s\nabla\psi_s-(\nabla\bar\psi_s)\psi_s\big].
\end{equation}
A constant $\theta$ drops out. The phase enters only through its derivatives, which multiply the density and the current of the electrons, and the last term is the diamagnetic contribution. Integrating out the paired electrons turns the first two terms into the compressibility and stiffness terms of $S_\theta$. Electrons that do not belong to the condensate, such as those of the matrix, are reached by the same derivatives through the interactions and the tunneling that connect them to the paired electrons, which is the content of Eq.~\eqref{eq:Sint}. A neutral field $\phi$, such as a spin, valley, or layer-polarization fluctuation, has no such term. Its lowest-order coupling to the pair field that respects charge conservation is $g\phi|\Delta|^2$. This coupling does not contain $\theta$ and connects $\phi$ to the amplitude only.

\subsection{Which baths are ohmic}
\label{sec:whichbaths}

At finite $q$ the Kubo formula gives ${\rm Im}\,\Sigma^R_\theta(\qq,\Omega)\propto q^2\,{\rm Im}\,\Pi_{\bm j,\bm j}(\qq,\Omega)=q^2\,\Omega\,{\rm Re}\,\sN(\qq,\Omega)$, with $\sN$ the conductivity of the bath at the wavevector of the texture. Here $\sN$ is the response of the current to the local field when charge is exchanged at the walls, as in Eq.~\eqref{eq:exchange}, and not that of a bath that keeps its own charge. A phase texture of scale $L$ therefore has an ohmic Caldeira--Leggett kernel $\propto|\Omega|$ \cite{CaldeiraLeggett1981} if and only if $\sN(q\sim1/L,\Omega\to0)$ is finite. This is the metallic bath of Ref.~\cite{KKS2019}, the Bardeen--Stephen friction of a moving vortex \cite{BardeenStephen1965}, and the dissipation of the droplet phase in Refs.~\cite{FeigelmanLarkin1998,SOK2008}, in one statement. The candidate baths fall into four classes.

\emph{(a) Fermi surface.} In the diffusive regime $q\ell\lesssim1$, ${\rm Re}\,\sN(\Omega\to0)$ is the Drude conductivity. In the clean regime $q\ell\gg1$, the size of the texture takes the place of the mean free path, and $\sN\sim e^2\mathcal N\vN/q$ is of the order of the Sharvin conductance of a region of size $1/q$. Both are finite as $\Omega\to0$, and the damping is ohmic in both regimes.

\emph{(b) Gapped mode} of frequency $\omega_g$ at the relevant $q$, such as a magnon with Ising anisotropy, a valley mode stiffened by intervalley Hund's coupling, or a gated plasmon evaluated at $q\sim1/L$. At zero temperature ${\rm Im}\,\Pi_{\bm j,\bm j}(\Omega<\omega_g)=0$, and at finite temperature the absorption is activated, $\propto e^{-\omega_g/T}$. This is the meaning of ``low frequency'' in the main text: temperatures and frequencies below $\omega_g$.

\emph{(c) Gapless neutral mode} with dispersion $\omega_k=ck^z$. A neutral field carries no charge current at linear order. Its contribution to $\bm j_b$ is a bilinear with derivatives, $j\sim\phi\,\partial^m\phi$ with $m\ge1$. For a phonon-like mode $m=1$, and for a ferromagnetic magnon the charge current is the spin-motive-force current with one time and one space derivative, effectively $m\ge2$ for $z=2$. The two-mode continuum then gives, in $d=2$,
\begin{equation}
{\rm Im}\,\Pi_{\bm j,\bm j}(0,\Omega)\propto\int k^{d-1}dk\,k^{2m}\,\delta_{\rm D}(\Omega-2ck^z)\propto\Omega^{(d+2m)/z-1},\qquad
{\rm Re}\,\sN(\Omega)=\frac{{\rm Im}\,\Pi_{\bm j,\bm j}}{\Omega}\propto\Omega^{(d+2m)/z-2},
\end{equation}
with $\delta_{\rm D}$ the Dirac delta function. For $z=1$, $m=1$ this is $\sN\propto\Omega^2$, and for $z=2$, $m=2$ it is $\sN\propto\Omega$. The marginal combination $z=2$, $m=1$ would require a charge current linear in the gradient of a neutral field, which gauge invariance forbids. In every case $\sN(\Omega\to0)\to0$, and the kernel is super-ohmic, ${\rm Im}\,\Sigma^R_\theta\propto|\Omega|^s$ with $s>1$.

\emph{(d) Overdamped flavor fluctuations} near a continuous Stoner or valley transition, $D^{-1}(k,\nu)=r_\phi+ck^2+|\nu|/v_Fk$ \cite{Millis1993,Abanov2003}. Away from the critical point, $r_\phi>0$, the two-mode current response gives $\sN\propto\Omega^2$. At the critical point, with $k\sim\nu^{1/3}$ scaling, the same response gives $\sN\propto\Omega^{2(m-1)/3}$ for a current with $m$ gradients. The conductivity vanishes as $\Omega\to0$ for $m\ge2$ and stays finite only for $m=1$, in which case the mode itself would be an ohmic bath. Such a mode owes its damping to the Fermi surface on which it lives, and it does not exist at a first-order boundary. This is the loophole mentioned in the main text.

The general statement concerns the spectral density of the bath, $J(\omega)\sim\rho_{\rm bath}(\omega)|g(\omega)|^2\propto\omega$. Ohmic friction requires a constant density of bath modes at zero energy together with a coupling that does not vanish there. Fermionic statistics is not part of the requirement. Two-dimensional ferromagnetic magnons, for example, have a constant density of states. They fail on the coupling, since a neutral magnon reaches charge and current only through vertices that carry additional powers of $\omega$ or $q$. Spin--orbit coupling admixes spin into the current operator and weakens this objection, so a magnon bath is the one alternative that deserves a test. An in-plane field provides it. It gaps every magnon branch by $g\mu_BB_\parallel$, which at $350$~mT is about $40~\mu$eV, more than twice $\Delta_0$ and more than twenty times the base temperature. A magnon bath would be frozen out, and the plateau would disappear with increasing in-plane field. The anomalous metal of Ref.~\cite{Okounkova2026} instead expands with the in-plane field at first and survives to about $4$~T. Magnons also cannot carry the dc current that makes $R_{\rm sat}<\RN$.

\section{Cooper-pair propagator in a detuned matrix}
\label{sec:chiC}

The two members of a pair live in different flavors. For an equal-spin intervalley pair
$(K,s;\,K',s)$ in the presence of Ising spin--orbit coupling $\lambda_I\tau_z s_z$, the two
flavors are shifted in opposite directions,
\begin{equation}
    \xi_{1,k}=\xi_k-\frac{\Em}{2},\qquad \xi_{2,k}=\xi_k+\frac{\Em}{2},\qquad |\Em |=2\lambda_I\wT ,
\end{equation}
with $\wT$ the weight of the band on the side of WSe$_2$ (Sec.~\ref{sec:chi}),
so that the two members of a pair at the same energy differ in momentum by $\Em/\vN$. The
sign of $\Em$ drops out of all results below. An exchange field $h$ plays the same role for opposite-spin pairs, with $\Em=2h$, and so does a momentum polarization of the two valleys. In the latter case the mismatch $\xi_{1,\kk}-\xi_{2,-\kk}$ depends on the direction of $\kk$. The phase acquired along a trajectory then depends on its direction as well as on its length, and $\Em$ stands for a typical value. Here $\kN$ and $\vN$ are those of the matrix,
and we use units with $\hbar=k_B=1$. We start with the bubble
\begin{equation}
    \chi_C(r)=T\sum_{\omega_{n}} G_1(r,i\omega_{n})\,G_2(r,-i\omega_{n}),
    \label{eq:bubble}
\end{equation}
which for $\Em=0$ reduces to $T\sum_{\omega_n}G_0(r,i\omega_n)G_0(r,-i\omega_n)$.

For a free electron gas in two dimensions the Green's function in momentum space is
\begin{equation}
    G_{a}(k,i\omega_{n})=\frac{1}{i\omega_{n}-\xi_{a,k}},\quad \xi_{k}=\frac{k^{2}-\kN^{2}}{2m},
    \quad \omega_{n}=\pi (2n+1)T,\quad a=1,2.
\end{equation}

Transforming to real space,
\begin{equation}
    G_{a}(r,i\omega_{n})=\int \frac{d^{2}k}{\left(2\pi\right)^{2}}\frac{e^{i\boldsymbol{k}\cdot\boldsymbol{r}}}{i\omega_{n}-\xi_{a,k}}
    =\int^{\infty}_{0}\frac{kdk}{2\pi}\frac{J_{0}\left(kr\right)}{i\omega_{n}+\epsilon_a-\xi_{k}},
    \qquad \epsilon_{1}=+\frac{\Em}{2},\quad \epsilon_{2}=-\frac{\Em}{2}.
\end{equation}
The detuning enters only through the combination $i\omega_n+\epsilon_a$. We then linearize near
the Fermi surface:
\begin{equation}
\begin{aligned}
    &k=\kN+q,\quad |q|\ll \kN, \quad q\in \left(-\kN,+\infty\right)\approx \left(-\infty,+\infty\right),\\
    & kdk\approx \kN dq,\quad \xi_{k}=\frac{\left(\kN+q\right)^{2}-\kN^{2}}{2m}\approx \vN q,
\end{aligned}
\end{equation}
so that
\begin{equation}
    G_{a}(r,i\omega_{n})\approx \frac{\kN}{2\pi}\int^{+\infty}_{-\infty}
    \frac{J_{0}\left(\left[\kN+q\right]r\right)}{i\omega_{n}+\epsilon_a-\vN q}\,dq.
\end{equation}

In the regime $\kN r\gg 1$ the Bessel function can be expanded as
\begin{equation}
    J_{0}\left(z\right)\approx \sqrt{\frac{2}{\pi z}}\cos\left(z-\frac{\pi}{4}\right)
    =\frac{1}{\sqrt{2\pi z}}\left[e^{i(z-\pi/4)}+e^{-i(z-\pi/4)}\right],\quad z=\left(\kN+q\right)r,
\end{equation}
and in the prefactor we set $z\approx \kN r$. This leaves two integrals,
\begin{equation}
    G_{a}(r,i\omega_{n})\approx \frac{\kN}{2\pi}\frac{1}{\sqrt{2\pi \kN r}}
    \left[e^{i(\kN r-\pi/4)}I_{+}+e^{-i(\kN r-\pi/4)}I_{-}\right],\qquad
    I_{\pm}=\int^{+\infty}_{-\infty}\frac{e^{\pm iqr}\,dq}{i\omega_{n}+\epsilon_a-\vN q}.
\end{equation}
The integrand has a single pole at
\begin{equation}
    q_{*}=\frac{i\omega_n+\epsilon_a}{\vN},\qquad \mathrm{Im}\,q_*=\frac{\omega_n}{\vN}.
\end{equation}
For $I_+$ we close the contour in the upper half-plane, where $e^{iqr}$ decays; the pole is
enclosed only for $\omega_n>0$. For $I_-$ we close in the lower half-plane, which encloses the
pole only for $\omega_n<0$. Writing the denominator as $-\vN (q-q_*)$,
\begin{equation}
    I_{+}=-\frac{2\pi i}{\vN}\,e^{iq_*r}\,\theta(\omega_n),\qquad
    I_{-}=+\frac{2\pi i}{\vN}\,e^{-iq_*r}\,\theta(-\omega_n).
\end{equation}
Since $\pm iq_*r=-|\omega_n|r/\vN\pm i\epsilon_a r/\vN$ on the respective branches, the two
cases combine into
\begin{equation}
    G_{a}(r,i\omega_{n})\approx -i\,\sgn(\omega_n)\,\frac{\kN/\vN}{\sqrt{2\pi \kN r}}\,
    \exp\!\left\{i\sgn(\omega_{n})\left[\kN r-\frac{\pi}{4}+\frac{\epsilon_a r}{\vN}\right]\right\}
    e^{-\frac{|\omega_{n}|r}{\vN}}.
    \label{eq:G0asym}
\end{equation}

In the particle--particle product the second factor is taken at $-\omega_n$, so
$\sgn(-\omega_n)=-\sgn(\omega_n)$. The prefactors give $(-i\sgn\omega_n)(+i\sgn\omega_n)=1$, the
fast phases $\kN r-\pi/4$ cancel, and the detuning phases add:
\begin{equation}
    G_1(r,i\omega_n)\,G_2(r,-i\omega_n)=\frac{1}{2\pi \kN r}\left(\frac{\kN}{\vN}\right)^{2}
    \exp\!\left[-\frac{2|\omega_n|r}{\vN}+i\sgn(\omega_n)\frac{\Em\, r}{\vN}\right]
    =\frac{\mathcal N}{\vN r}\,e^{-\left(2|\omega_n|-i\Em\sgn\omega_n\right)r/\vN},
    \label{eq:Cn}
\end{equation}
with $\mathcal N=\kN/2\pi \vN$. The detuning acts as an imaginary shift of the Matsubara
frequency, $\omega_n\to\omega_n-i\Em/2$, exactly as a Zeeman field does for a singlet pair.
Pairing $\pm\omega_n$ in the sum,
\begin{equation}
    T\sum_{\omega_n}e^{-2|\omega_n|r/\vN}e^{i\sgn(\omega_n)\Em r/\vN}
    =2\cos\frac{\Em r}{\vN}\;T\sum_{n\ge0}e^{-2\pi T(2n+1)r/\vN}
    =\cos\frac{\Em r}{\vN}\;\frac{T}{\sinh\left(2\pi Tr/\vN\right)}.
\end{equation}
This gives the real-space Cooper pair propagator at temperature $T$ used in Eq.~\eqref{eq:Jfar},
\begin{equation}
\begin{aligned}
\chi_C(r)&=\frac{T}{2\pi \kN r}\left(\frac{\kN}{\vN}\right)^{2}
\sum_{\omega_n}e^{-2|\omega_n|r/\vN}\,e^{i\sgn(\omega_n)r/\xim}
=\frac{\mathcal N}{\vN r}\,\cos\frac{r}{\xim}\,\frac{T}{\sinh\left(2\pi T r/\vN\right)}
\underset{T\to0}{\longrightarrow}\;\frac{\mathcal N}{2\pi r^{2}}\cos\frac{r}{\xim},\\[4pt]
\mathcal N&=\frac{\kN}{2\pi \vN},\qquad \xim=\frac{\vN}{\Em}.
\end{aligned}
\label{eq:chiC}
\end{equation}
For $r\gg L_T=\vN/2\pi T$ the thermal factor gives
$\chi_C\simeq(2\mathcal NT/\vN r)\cos(r/\xim)\,e^{-r/L_T}$. At $\Em=0$ we recover the
undetuned propagator. The detuning does not change the algebraic envelope; it makes the
propagator oscillate at the FFLO wavevector $\xim^{-1}=\Em/\vN$.

As a check, the uniform pair susceptibility is the integral of Eq.~\eqref{eq:chiC} over the
plane, cut off at $r_0\sim \vN/\omega_D$. With $x=2\pi Tr/\vN$,
\begin{equation}
    \int d^2r\,\chi_C(r)=\mathcal N\int_{x_0}^{\infty}\frac{dx}{\sinh x}\,
    \cos\!\left(\frac{\Em}{2\pi T}\,x\right)
    \simeq\mathcal N\ln\frac{\omega_D}{\max(T,\Em)} .
\end{equation}
For $\Em=0$ this is the Cooper logarithm. For $\Em\gg T$ the oscillation cuts it off at
$r\sim\xim$, i.e.\ at energy $\Em$, which is the bulk condition of the main text: the
matrix has no instability in this channel for $\Em\gg\Delta_0$.

For the ballistic calculation of Sec.~\ref{sec:Jdetuned} it is useful to read
Eq.~\eqref{eq:Cn} along a single straight trajectory. A pair amplitude carried a distance $s$
at frequency $\omega_n$ acquires the factor $e^{-(2|\omega_n|-i\Em\sgn\omega_n)s/\vN}$. The
prefactor $1/r$ is the two-dimensional spreading of the trajectories, which we account for
there by counting them.

\section{Josephson coupling through the detuned matrix}
\label{sec:Jdetuned}

In this section we derive the reduction of the Josephson coupling between two neighboring islands separated by a strip of matrix,
\begin{equation}
J_{\rm nn}(\Em) = J_{\rm nn}(0)\, f\!\left(\frac{\Em}{\ETh}\right),
\label{eq:Jdetuned}
\end{equation}
which is used in the main text. The islands carry rigid gaps
$\Delta_0e^{i\theta_{1,2}}$, and we write $\varphi=\theta_2-\theta_1$. We take the walls to
transmit without normal reflection, the matrix to be ballistic with Andreev retroreflection at
the walls, and $\Em$ to be nonzero only in the matrix.

In the Andreev picture, a pair is carried across the matrix by
an electron of flavor 1 that is retroreflected as a hole of flavor 2. In the matrix these two
flavors are detuned by $\Em$, so at equal energy their wavevectors differ by
$\Em/\vN$. Over a path of length
$s$ the pair therefore picks up the phase $\Em s/\vN$. The same mechanism produces the
$0$--$\pi$ oscillations of ballistic superconductor--ferromagnet--superconductor junctions, with
$\Em/2$ in the role of the exchange field \cite{BuzdinBulaevskiiPanyukov1982,Buzdin2005}.
On a single path this phase does not reduce the magnitude of the coupling. Paths of different
length carry different phases, however, and their sum is reduced by destructive interference.
The calculation has three steps. We find the free energy of one straight trajectory joining
the two walls, sum it over trajectories, and evaluate the sum for a flat strip and for round
droplets.

The relevant scales are the coherence length of the matrix $\xiN=\vN/\pi\Delta_0$, the
strip width $w$, which sets the Thouless energy $E_{\rm Th}=\vN/w$, and the detuning length
$\xim=\vN/\Em$. The regime of interest is $\xim\ll w\ll\xiN$, that is,
$\Em\gg E_{\rm Th}\gg\Delta_0$.

\subsection{Andreev loop on one trajectory}

We first find the Andreev levels on one straight trajectory of length $s$. With
$\xi_{1,2}=\xi\mp\Em/2$ as in Sec.~\ref{sec:chiC}, an electron of flavor 1 at energy
$\varepsilon$, with $|\varepsilon|<\Delta_0$, has $\xi_{1}=\varepsilon$, so
$\xi=\varepsilon+\Em/2$. Andreev reflection converts it into a hole of flavor 2 at the same
energy, which has $\xi_{2}=-\varepsilon$, so $\xi=-\varepsilon-\Em/2$. Linearizing near the
Fermi surface, their momenta along the trajectory are
\begin{equation}
    k_e=\kN+\frac{\varepsilon+\Em/2}{\vN},\qquad
    k_h=\kN-\frac{\varepsilon+\Em/2}{\vN},\qquad
    k_e-k_h=\frac{2\varepsilon+\Em}{\vN}.
\end{equation}
The term $2\varepsilon/\vN$ is the usual energy dependence that produces the Andreev levels
of a ballistic SNS junction. The term $\Em/\vN$ comes from the detuning. It does not
depend on energy and acts as a fixed momentum offset of the pair, as in an FFLO state.

At island $j$ the amplitudes for converting an electron into a hole ($r_{eh}$) and a hole into
an electron ($r_{he}$) are
\begin{equation}
    r_{eh}^{(j)}=e^{-i\gamma_{\rm A}(\varepsilon)}e^{-i\theta_j},\qquad
    r_{he}^{(j)}=e^{-i\gamma_{\rm A}(\varepsilon)}e^{+i\theta_j},\qquad
    \gamma_{\rm A}(\varepsilon)=\arccos\frac{\varepsilon}{\Delta_0}.
\end{equation}
The Andreev phase $\gamma_{\rm A}$ decreases from $\pi/2$ at the Fermi level to $0$ at the gap edge. The
condensate phase enters the two processes with opposite signs.

An electron crosses from island 1 to island 2, is
reflected as a hole, the hole retraces the path back to island 1, and is reflected as an
electron. Along the way the loop accumulates the propagation phase $(k_e-k_h)s$ and the phase
$-2\gamma_{\rm A}-\varphi$ from the two reflections. In the loop where the electron crosses from island 2
to island 1, the propagation phase is the same and the reflections give $-2\gamma_{\rm A}+\varphi$. A bound
state requires the total phase around a loop to be a multiple of $2\pi$, so the Andreev levels on
the trajectory are the zeros of
\begin{equation}
    D_{\pm}(\varepsilon)=1-\exp\!\left[\frac{i(2\varepsilon+\Em)s}{\vN}-2i\gamma_{\rm A}(\varepsilon)\mp i\varphi\right].
    \label{eq:Dpm}
\end{equation}
As a check, for $\Em=0$ and $s\to0$ the zeros are $\varepsilon=\mp\Delta_0\cos(\varphi/2)$ for
$0<\varphi<\pi$, the Andreev levels of a short transparent junction. The detuning enters only
through $\Em s/\vN$, with the same sign in both loops, while $\varphi$ enters with
opposite signs. This difference is what makes the detuning act differently from a phase bias.

\subsection{Free energy}

The phase-dependent free energy per transverse mode is, up to $\varphi$-independent terms,
\begin{equation}
    \mathcal F_s(\varphi)=-T\sum_{\omega_n}\sum_\pm\ln D_\pm(i\omega_n).
\end{equation}
If the Matsubara sum is written as a contour integral around the real axis, it picks up the
zeros of $D_\pm$ below the gap, which are the Andreev levels, and the branch cut of
$\gamma_{\rm A}(\varepsilon)$ at $|\varepsilon|>\Delta_0$, which is the continuum. To evaluate it we need
$\gamma_{\rm A}$ at imaginary energy. For
$\omega_n>0$ we choose the branch with $|e^{-i\gamma_{\rm A}}|<1$:
\begin{equation}
    e^{-i\gamma_{\rm A}(i\omega_n)}=-i\,a_n,\qquad a_n=\frac{\Delta_0}{\omega_n+\Omega_n},\qquad
    \Omega_n=\sqrt{\omega_n^2+\Delta_0^2}.
\end{equation}
The magnitude of the Andreev amplitude at imaginary energy is $a_n$. It tends to $1$ for
$\omega_n\to0$ and decays as $\Delta_0/2\omega_n$ for $\omega_n\gg\Delta_0$, so only
$\omega_n\lesssim\Delta_0$ contribute. Then $e^{-2i\gamma_{\rm A}}=-a_n^2$, and the propagation phase
becomes a decay, $e^{2i\varepsilon s/\vN}\to e^{-2\omega_ns/\vN}$. The negative
frequencies give the complex conjugate, up to $\varphi$-independent terms, so
\begin{equation}
    \mathcal F_s(\varphi)=-2T\sum_{\omega_n>0}\sum_{\pm}\mathrm{Re}\,
    \ln\!\Big[1+a_n^2\,e^{-(2\omega_n-i\Em)s/\vN}\,e^{\mp i\varphi}\Big].
    \label{eq:Fs}
\end{equation}
The trajectory factor $e^{-(2\omega_n-i\Em)s/\vN}$ is the one in Eq.~\eqref{eq:Cn}. The same
factor that makes the bulk pair propagator decay and oscillate now multiplies the Andreev loop.

We fix the normalization with the limit $\Em=0$, $s\to0$. The two terms in the sum over $\pm$
are then complex conjugates,
\begin{equation}
    \sum_\pm\mathrm{Re}\ln\!\left(1+a_n^2e^{\mp i\varphi}\right)
    =\ln\!\left(1+2a_n^2\cos\varphi+a_n^4\right).
\end{equation}
Using $1+a_n^2=2\Omega_n/(\omega_n+\Omega_n)$, which implies $4a_n^2/(1+a_n^2)^2=\Delta_0^2/\Omega_n^2$,
\begin{equation}
    1+2a_n^2\cos\varphi+a_n^4=(1+a_n^2)^2-4a_n^2\sin^2\frac{\varphi}{2}
    =(1+a_n^2)^2\,\frac{\omega_n^2+\Delta_0^2\cos^2\frac{\varphi}{2}}{\omega_n^2+\Delta_0^2}.
\end{equation}
The factor $(1+a_n^2)^2$ gives the $\varphi$-independent term $-4T\sum_{\omega_n>0}\ln(1+a_n^2)$.
The rest is
\begin{equation}
    \mathcal F_s(\varphi)\big|_{\Em=0,\,s\to0}=\mathcal F_{\rm KO}(\varphi)\equiv
    -2T\sum_{\omega_n>0}\ln\frac{\omega_n^2+\Delta_0^2\cos^2\frac{\varphi}{2}}{\omega_n^2+\Delta_0^2}
    \;\underset{T\to0}{\longrightarrow}\;\Delta_0-\Delta_0\left|\cos\frac{\varphi}{2}\right|.
    \label{eq:FKO}
\end{equation}
Both sums converge. The $T\to0$ limit follows from
$T\sum_{\omega_n>0}\to(2\pi)^{-1}\int_0^\infty d\omega$ and
$\int_0^\infty d\omega\,\ln[(\omega^2+b^2)/(\omega^2+\Delta_0^2)]=\pi(b-\Delta_0)$. This is the
Kulik--Omel'yanchuk result for one transparent mode, the ground-state energy of the levels
$\pm\Delta_0\cos(\varphi/2)$ measured from $\varphi=0$. Below we drop $\varphi$-independent terms
without further comment.

\subsection{Short trajectories}

For $s\ll\xiN$ the frequencies that matter, $\omega_n\lesssim\Delta_0$, have
$e^{-2\omega_ns/\vN}\simeq1$. The trajectory factor then reduces to the pure phase
$e^{i\chi_s}$, with
\begin{equation}
    \chi_s=\frac{\Em s}{\vN}=\frac{s}{\xim}.
\end{equation}
This phase is not small. Every trajectory has $s\ge w$, so $\chi_s\ge w/\xim\gg1$ in the
regime of interest.

The two terms in Eq.~\eqref{eq:Fs} are then no longer complex conjugates. In loop $\pm$ the
detuning appears in the combination $\chi_s\mp\varphi$ [see Eq.~\eqref{eq:Dpm}], so each loop is
the $\Em=0$ loop with $\varphi\to\varphi\mp\chi_s$. Its Andreev level is moved along the phase
axis by $\pm\chi_s$, in opposite directions for the two loops. At $\Em=0$ each loop
contributes half of $\mathcal F_{\rm KO}$, so
\begin{equation}
    \mathcal F_s(\varphi)=\frac12\Big[\mathcal F_{\rm KO}(\varphi-\chi_s)+\mathcal F_{\rm KO}(\varphi+\chi_s)\Big]
    \underset{T\to0}{\longrightarrow}
    \Delta_0-\frac{\Delta_0}{2}\left[\left|\cos\frac{\varphi-\chi_s}{2}\right|+\left|\cos\frac{\varphi+\chi_s}{2}\right|\right].
\end{equation}
Taken alone, either loop would make the trajectory a $\varphi_0$-junction with
$\varphi_0=\pm\chi_s$. The two loops are related by time reversal, which maps $\varphi\to-\varphi$.
Their shifts therefore cancel, and $\mathcal F_s(\varphi)$ stays even in $\varphi$. What survives
is a modulation of the amplitude.

We use
\begin{equation*}
    \ln|1+a^2e^{ix}|^2=2\sum_{m\ge1}\frac{(-1)^{m+1}}{m}\,a^{2m}\cos(mx),\qquad
    \cos m(\chi_s-\varphi)+\cos m(\chi_s+\varphi)=2\cos m\chi_s\cos m\varphi,
\end{equation*}
which give
\begin{equation}
    \mathcal F_s(\varphi)=-\sum_{m\ge1}J^{(m)}\cos(m\chi_s)\cos(m\varphi),\qquad
    J^{(m)}=\frac{4(-1)^{m+1}}{m}\,T\sum_{\omega_n>0}a_n^{2m}.
    \label{eq:harm}
\end{equation}
The $m$-th term in the expansion of the logarithm describes a pair that goes around the loop $m$
times. It picks up $m\varphi$ from the reflections and $m\chi_s$ from propagation, which is why
the $m$-th harmonic carries $\cos(m\chi_s)$. At $T=0$, $T\sum_{\omega_n>0}\to(2\pi)^{-1}\int_0^\infty d\omega$.
Substituting $\omega=\Delta_0\sinh t$ gives $a=e^{-t}$, so
$\int_0^\infty a^2\,d\omega=\Delta_0\int_0^\infty e^{-2t}\cosh t\,dt=2\Delta_0/3$ and
\begin{equation}
    J^{(1)}=\frac{4\Delta_0}{3\pi}\qquad(T=0).
\end{equation}

So on a single trajectory the detuning does not suppress the coupling. It multiplies the
$m$-th harmonic by $\cos(m\chi_s)$, which oscillates between $\pm1$ but does not decay. The
suppression in Eq.~\eqref{eq:Jdetuned} comes from adding trajectories of different length. In
this regime the temperature enters only through $J^{(m)}$, so the suppression factor does not
depend on $T$. For trajectories that are not short, $J^{(1)}$ is replaced by
$J^{(1)}(s)=4T\sum_{\omega_n>0}a_n^2e^{-2\omega_ns/\vN}$. For $s\gg\xiN$ only
$\omega_n\ll\Delta_0$ contribute, where $a_n\simeq1$, and $J^{(1)}(s)\to2T/\sinh(2\pi Ts/\vN)$.

\subsection{Summing over trajectories}

The coupling between the islands is the sum of the single-trajectory result over transverse
modes. For $\kN w\gg1$ each mode corresponds to a straight line, and modes are counted by
phase-space area. We label a line by its direction $\vartheta$ and its impact parameter $p$, the
signed distance from a fixed origin. Consider any reference line that the bundle of trajectories
crosses, with coordinate $q$ along it. A trajectory crossing it at angle $\vartheta$ to its normal
has momentum $k_q=\kN\sin\vartheta$ along it, so $dk_q=\kN\cos\vartheta\,d\vartheta$. The
trajectories through $dq$ at fixed $\vartheta$ span the transverse width $dp=\cos\vartheta\,dq$.
The phase-space count is therefore independent of the reference line,
\begin{equation}
    dN=\frac{dq\,dk_q}{2\pi}=\frac{\kN}{2\pi}\,dp\,d\vartheta .
\end{equation}
This is the Liouville (Crofton) measure on straight lines. For a strip of length $\ell_y$ we take
the reference line along a wall. Modes are then labeled by $k_y=\kN\sin\vartheta$, with
density $\ell_y\,dk_y/2\pi=(\kN\ell_y/2\pi)\cos\vartheta\,d\vartheta$. Integrating over
$\vartheta\in(-\pi/2,\pi/2)$ gives the usual $N_{\rm ch}=\kN\ell_y/\pi$.

Each line contributes the first harmonic of Eq.~\eqref{eq:harm} with its own $\chi_s$. The first
harmonic of the Josephson energy, $E_J=-J_{\rm nn}\cos\varphi$, is therefore
\begin{equation}
    J_{\rm nn}(\Em)=\frac{\kN}{2\pi}\int dp\,d\vartheta\;J^{(1)}\cos\frac{\Em\,s(p,\vartheta)}{\vN}
    =J_{\rm nn}(0)\,f,\qquad
    f=\frac{\int dp\,d\vartheta\,\cos\left[s(p,\vartheta)/\xim\right]}{\int dp\,d\vartheta}.
    \label{eq:Jsum}
\end{equation}
Here $s(p,\vartheta)$ is the length of the segment of the line between the two walls, and the
integrals run over lines joining the islands. The suppression factor $f$ is a purely geometric
average of $\cos(s/\xim)$ over these lines. The $m$-th harmonic is obtained with
$\Em\to m\Em$.

Equation~\eqref{eq:Jsum} shows what is needed for suppression. If all lines had the same length,
$f=\cos(s/\xim)$ would give a $0$- or $\pi$-junction of full strength. Suppression requires
the path lengths to vary by more than $\xim$. For $\xim\ll w$, $\cos(s/\xim)$
oscillates rapidly over the space of lines, and the contributions cancel except near lines on
which $s$ is stationary, here the shortest line joining the islands. The value of $f$ is then set
by the fraction of lines whose length lies within $\sim\xim$ of the shortest one. Each
direction in the $(p,\vartheta)$ plane along which $s$ is stationary contributes a factor
$\sim(\xim/w)^{1/2}$ to that fraction, up to a geometric factor. A flat strip has one such direction, the angle,
because $s$ does not depend on $p$. Round droplets have two. This gives the $y^{-1/2}$ and $y^{-1}$
laws found below.

\subsection{Flat strip}

For parallel walls a distance $w$ apart, $s=w/\cos\vartheta$ does not depend on $p$, and
$\int dp=\ell_y\cos\vartheta$. With $J_{\rm nn}(0)=N_{\rm ch}J^{(1)}$ and
\begin{equation}
    y=\frac{\Em w}{\vN}=\frac{\Em}{E_{\rm Th}}=\frac{w}{\xim},
\end{equation}
we get
\begin{equation}
    f(y)=\int_0^{\pi/2}d\vartheta\,\cos\vartheta\,\cos\frac{y}{\cos\vartheta}.
    \label{eq:fstrip}
\end{equation}
The weight $\cos\vartheta$ is the width of the strip seen at angle $\vartheta$, and it ensures
$f(0)=1$.

Two equivalent forms are useful. With $u=1/\cos\vartheta$, the ratio of the path length to $w$,
we have $\cos\vartheta\,d\vartheta=du/(u^2\sqrt{u^2-1})$ and
\begin{equation}
    f(y)=\int_1^\infty\frac{\cos(yu)\,du}{u^2\sqrt{u^2-1}} .
\end{equation}
Differentiating twice removes the factor $u^2$. Using
$\int_1^\infty\cos(yu)\,du/\sqrt{u^2-1}=-\tfrac{\pi}{2}Y_0(y)$ we get $f''(y)=\tfrac{\pi}{2}Y_0(y)$, and
with $f(0)=1$ and $f'(0)=0$,
\begin{equation}
    f(y)=1+\frac{\pi}{2}\int_0^y dt\,(y-t)\,Y_0(t).
\end{equation}

For $y\ll1$ nearly all lines are in phase. The first correction comes from grazing lines,
$\vartheta\to\pi/2$. Their length diverges, so they dephase first, and they produce a nonanalytic
term. Using $Y_0(t)\simeq(2/\pi)[\ln(t/2)+\gamma_E]$,
\begin{equation}
    f(y)\simeq1-\frac{y^2}{2}\left[\ln\frac{2}{y}+\frac32-\gamma_E\right].
\end{equation}
For $y\gg1$ the integrand oscillates rapidly except near normal incidence. There the path
length is stationary, $1/\cos\vartheta\simeq1+\vartheta^2/2$. Writing
$f=\tfrac12\int_{-\pi/2}^{\pi/2}d\vartheta\cos\vartheta\cos(y/\cos\vartheta)$ and using
$\int_{-\infty}^{\infty}e^{iy\vartheta^2/2}d\vartheta=\sqrt{2\pi/y}\,e^{i\pi/4}$, we find
\begin{equation}
    f(y)\simeq\frac12\,\mathrm{Re}\left[e^{iy}\sqrt{\frac{2\pi}{y}}\,e^{i\pi/4}\right]
    =\sqrt{\frac{\pi}{2y}}\,\cos\!\left(y+\frac{\pi}{4}\right).
    \label{eq:fasym}
\end{equation}
Only lines within $|\vartheta|\lesssim y^{-1/2}=(\xim/w)^{1/2}$ of the normal contribute.
They form the analog of the first Fresnel zone in optics, the set of paths whose length is within
$\sim\xim$ of the shortest one. Numerically, the zeros of $f$ lie at
$y\simeq1.23,\,4.15,\,7.21,\dots$ and approach $\pi/4+n\pi$, and the most negative value is
$f\simeq-0.67$ at $y\simeq2.55$. The suppression is algebraic rather than exponential,
$|f|\lesssim(\pi/2y)^{1/2}$, and the sign of the coupling alternates each time $w$ changes by
$\pi\xim$.

\subsection{Round droplets}

For round islands the path length is stationary in two directions, and the suppression is
stronger. Consider two disks of radius $R$ whose closest points are a distance $w$ apart, so the
distance between their centers is $D=2R+w$. The shortest line joining them is the line of
centers, with $s=w$. Near it we need the curvature of $s$ in both $p$ and $\vartheta$. We put the
origin at the midpoint between the disks. For $\vartheta=0$ the line at height $p$ crosses the gap
over
\begin{equation}
    s(p,0)=w+2R-2\sqrt{R^2-p^2}\simeq w+\frac{p^2}{R}.
\end{equation}
For $p=0$ the line through the midpoint at angle $\vartheta$ meets the disk centered at
$d=R+w/2$ at the distance
\begin{equation}
    t=d\cos\vartheta-\sqrt{R^2-d^2\sin^2\vartheta}\simeq\frac{w}{2}+\frac{d\,w}{4R}\,\vartheta^2
\end{equation}
from the origin, so
\begin{equation}
    s(0,\vartheta)=2t\simeq w+\frac{w}{2}\left(1+\frac{w}{2R}\right)\vartheta^2 .
\end{equation}
The reflection that exchanges the two disks maps the line $(p,\vartheta)$ to $(p,-\vartheta)$.
So $s$ is even in $\vartheta$ at fixed $p$, and there is no cross term. The Hessian of $s$ at
the minimum is
\begin{equation}
    H=\mathrm{diag}\!\left(\frac{2}{R},\;w\left(1+\frac{w}{2R}\right)\right),\qquad
    \det H=\frac{2w}{R}\left(1+\frac{w}{2R}\right).
\end{equation}
In two-dimensional stationary phase with two positive eigenvalues, each Gaussian integral
contributes $e^{i\pi/4}$, so
\begin{equation}
    \int dp\,d\vartheta\,e^{i(s-w)/\xim}\simeq\frac{2\pi\xim\,e^{i\pi/2}}{\sqrt{\det H}},
\end{equation}
and
\begin{equation}
    f_{\rm drop}(y)\simeq\frac{1}{M_0}\,\mathrm{Re}\left[e^{iy}\,\frac{2\pi i\,\xim}{\sqrt{\det H}}\right]
    =-C\,\frac{\sin y}{y},\qquad
    C=\frac{2\pi w}{M_0\sqrt{\det H}}.
    \label{eq:fdrop}
\end{equation}
Here $M_0=\int dp\,d\vartheta$ is the measure of lines joining the two disks, with each
unoriented line counted once. It follows from the crossed-belt formula of integral geometry. The
measure of lines that meet two disjoint convex sets equals the length of a closed belt wrapped
around both and crossing between them, minus the perimeter of their convex hull. For two disks,
\begin{equation}
    M_0=4R\arcsin\frac{2R}{D}-2\left(D-\sqrt{D^2-4R^2}\right).
    \label{eq:M0}
\end{equation}
This gives $M_0\simeq1.39\,w$ and $C\approx2.6$ for $R=w$, and $M_0\simeq5.57\,w$ and $C\approx1.3$
for $R=3w$. Direct integration of Eq.~\eqref{eq:Jsum} approaches Eq.~\eqref{eq:fdrop} as $y$
grows. For $R=w$, at $y=20$ and $y=50$ the two differ by less than $10\%$ of the envelope $C/y$.

Compared with the strip, only lines within $|p|\lesssim(\xim R)^{1/2}$ and
$|\vartheta|\lesssim(\xim/w)^{1/2}$ of the line of centers contribute. The suppression is
therefore faster, $y^{-1}$ instead of $y^{-1/2}$. The sign still alternates, with zeros at
$y\simeq n\pi$. The short-trajectory limit now requires $2R+w\ll\xiN$, because the longest lines
joining the disks, the outer common tangents, have $s=2R+w$.

\subsection{Assumptions}

The gap is rigid (not self-consistent) and the walls are transparent. For low-transparency
walls, trajectories that bounce inside the strip add paths of length $(2k+1)s$. The dephasing
then competes with the escape rate from the strip rather than with $E_{\rm Th}$, and that case
is not covered here. A residual attraction in the matrix would dress $\chi_C$ by the Cooper
ladder. For $\Em\gg\Delta_0$ this is a finite renormalization, and we drop it.

The linearized spectrum requires $\kN\xim\gg1$. For the numbers of Sec.~\ref{sec:numbers} this product is only between about $1$ and $4$, so that the Fermi momenta of the two flavors differ by a sizable fraction of $\kN$. Only channels that exist for both flavors carry the coupling and the Andreev conversion. The estimates of $N_{\rm ch}$ and $\alpha$, which use the average $\kN$, are therefore too large, by up to about a factor of two for $\kN\gtrsim0.3$~nm$^{-1}$.

\subsection{Sign of the coupling, frustration, and the uniform coupling}
\label{sec:signs}

The mismatch shifts the phase accumulated along each trajectory, so $J_{\rm nn}$ oscillates in sign as the strip width changes on the scale $\pi\xim$. A distribution of interdomain separations can therefore produce bonds with different signs. The network is unfrustrated when the product of the bond signs around every closed loop is positive. A local transformation
\begin{equation}
\theta_i\rightarrow\theta_i+\pi n_i, \qquad n_i\in\mathbb Z,
\end{equation}
then makes all Josephson couplings positive, and the phase-ordering problem depends only on $|J_{ij}|$.

A simple sufficient condition for an unfrustrated network is that all bonds lie between the same two consecutive zeros of $f$, so that they have the same sign. Neighboring zeros are separated by approximately $\pi\xim$, so the allowed spread of strip widths satisfies
\begin{equation}
\left| \frac{w_1-w_2}{\xiz} \right| \leq \frac{\pi\xim}{\xiz} = \pi^2 \frac{\vN}{\vS} \frac{\Delta_0}{\Em}.
\label{eq:spread}
\end{equation}
In words, the microemulsion has to be regular on the scale of the dephasing length. Two strips whose widths differ by more than the distance between two zeros of $f$ carry couplings of opposite sign. This is a sufficient and not a necessary condition, since a network that contains negative bonds can still be gauge-equivalent to an unfrustrated one. For the parameters of Sec.~\ref{sec:numbers} the right-hand side is between about $0.5$ and $1$, so that the allowed variation of the strip width, $15$ to $30$~nm, is comparable to the width itself.

For an unfrustrated network the gauge-transformed Josephson interaction is maximal at $\qq=0$,
\begin{equation}
\widetilde J(0) \simeq \frac{z}{2}\,\big|f(\bar y)\big|J_{\rm nn}(0), \qquad \bar y=\frac{\Em}{\ETh},
\label{eq:Jzero_sm}
\end{equation}
where $z$ is the mean number of nearest neighbors and $\bar y$ is evaluated at the typical interdomain separation. The factor $1/2$ is the one of the mean-field transition temperature $zJ/2$ of the classical XY model with energy $-J\cos(\theta_i-\theta_j)$ per bond. The Josephson field on a droplet is $h_i=\sum_jJ_{ij}\langle e^{i\theta_j}\rangle$, it enters the energy as $-\Re\,(h_i^*e^{i\theta_i})$, and the response to it is $\langle e^{i\theta_i}\rangle=h_i\chi_\theta/2$ (Sec.~\ref{sec:Tstar}). Frustration can only reduce the largest eigenvalue of the coupling matrix,
\begin{equation}
\lambda_{\max}(J) \leq \lambda_{\max}(|J|).
\end{equation}
Indeed, for a real symmetric matrix $J_{ij}$ and any unit vector $v$, $\sum_{ij}J_{ij}v_iv_j \leq \sum_{ij}|J_{ij}|\,|v_i|\,|v_j| \leq \lambda_{\max}(|J|)$, and maximizing the left-hand side over $v$ gives the inequality. For a connected network, equality requires a transformation $\theta_i\rightarrow\theta_i+\pi n_i$ that makes every coupling non-negative. The mean-field condition $1=\lambda_{\max}(J)\chi_\theta$ is met at a higher temperature for a larger $\lambda_{\max}$, so the ordering temperature obtained from $|J_{ij}|$ bounds that of a frustrated network from above. Fluctuations lower the transition temperature further in both cases. A sufficiently broad distribution of domain separations generates frustrated bonds, which lower the phase-ordering scale and may provide a route to a true zero-temperature anomalous metal. We leave that regime for future work.

For round droplets and $\bar y\gg1$, Eqs.~\eqref{eq:Jnn}, \eqref{eq:fdrop}, and \eqref{eq:Jzero_sm} give the expression used in the main text,
\begin{equation}
\widetilde J(0) \simeq \mathcal A\, \Delta_0\frac{\ETh}{\Em}, \qquad \mathcal A = \frac{z}{2}\,c_{\mathcal T}N_{\rm ch}C |\sin\bar y|.
\label{eq:Jzero_est}
\end{equation}
The factor $\ETh/\Em$ reflects the dephasing of pair trajectories in the matrix. For transparent walls $c_{\mathcal T}=4/3\pi$, and the number of channels is the number of straight lines that join the two droplets, $N_{\rm ch}=g_f\kN M_0/2\pi$ with $M_0$ given in Eq.~\eqref{eq:M0}. With $z\approx4$ and a typical value $|\sin\bar y|\approx2/\pi$ one finds $\mathcal A\approx2.5$--$7.5$ for the parameters of Sec.~\ref{sec:numbers}. The dependence on $x$ enters through $z$, which grows as the droplets become denser, and through $N_{\rm ch}$ and $C$, which depend on the ratio of the droplet radius to the strip width. A value of $\mathcal A$ of order one requires walls that are only partly transparent, $c_{\mathcal T}\ll1$, or a sparse network.

\section{Ordering temperature of the rotor network}
\label{sec:Tstar}

In a homogeneous BCS superconductor, pairs form and acquire global phase rigidity at the same $\Tc$, since the phase stiffness $\rho_s\sim E_F$ of a uniform condensate is large compared with $\Delta_0$. Once the amplitude exists the phase is already ordered. For a textured superconductor the two scales separate.

\subsection{Two criteria}

The first is the mean-field temperature for the onset of pair formation,
\begin{equation}
1=V_\beta\,\chi_\beta\left(\Tco\right),
\label{eq:thouless1}
\end{equation}
with $\chi_\beta$ the pairing susceptibility in channel $\beta$ (Sec.~\ref{sec:chi}). Phase coherence sets in when the analogous condition holds for the network. Writing $b_i=e^{i\theta_i}$ and decoupling the Josephson term of Eq.~\eqref{eq:rotors} with a complex field $\psi_i(\tau)$, whose saddle point $\psi_i=\sum_jJ_{ij}\langle b_j\rangle$ is the local Josephson field, the sites become independent and the rotors can be integrated out. The effective local action is invariant under $\theta\to\theta+\text{const}$. This removes $\langle b\rangle$ and $\langle bb\rangle$ and leaves
\begin{equation}
S_{\rm eff}[\psi]=\sum_{\qq,\Omega}
\Big[\widetilde J(\qq)^{-1}-\chi_\theta(i\Omega)\Big]\big|\psi(\qq,\Omega)\big|^{2}+O(\psi^4),
\label{eq:action_coherence}
\end{equation}
with $\chi_\theta(i\Omega)=\int_0^{1/T}d\tau\,e^{i\Omega\tau}C(\tau)$ and $C(\tau)=\langle e^{i\theta(\tau)}e^{-i\theta(0)}\rangle$ the phase correlator of a \emph{single} rotor. The mass vanishes first at $\Omega=0$ and at the $\qq$ where $\widetilde J$ is largest, which for unfrustrated couplings is $\qq=0$,
\begin{equation}
1=\widetilde J(0)\,\chi_\theta(0).
\label{eq:thouless2}
\end{equation}
The Cooper logarithm diverges as $T\to0$ for any attraction, so Eq.~\eqref{eq:thouless1} always has a root, and pairing is unavoidable. Whether $\chi_\theta(0)$ diverges depends on the damping, so Eq.~\eqref{eq:thouless2} need not have one, and coherence is optional. An anomalous-metal regime is how a system behaves when the first criterion is satisfied and the second is not, in the temperature range being measured. The physical content of Eq.~\eqref{eq:thouless2} is that $\chi_\theta(0)$ measures how long an isolated droplet remembers its phase. The network orders when the Josephson field of the neighbors, acting over this memory time, is enough to align it.

\subsection{Rotor correlator and the role of damping}

The local action is quadratic in the phase, so $C(\tau)=\exp[-\tfrac12\langle(\theta(\tau)-\theta(0))^2\rangle]$. Reading the propagator off Eq.~\eqref{eq:rotors} in the low-energy ohmic regime gives
\begin{equation}
C(\tau)\simeq\left(\frac{\pi T\tau_c}{\sin\pi T\tau}\right)^{2/\alpha},
\quad \tau_c^{-1}\sim\alpha E_C.
\label{eq:correlator}
\end{equation}
An undamped rotor would lose its phase memory exponentially, $C\sim e^{-E_C\tau/2}$, and could not order at any coupling. Ohmic damping replaces the exponential by a power law whose exponent is set by the coupling to the bath. The bath measures the charge on each domain continuously, and since charge and phase are conjugate, a sharply measured charge leaves the phase soft. Dissipation here protects coherence and does not destroy it.

Two values of the damping organize the result. At $\alpha=1$ the operator $\cos\theta$ becomes relevant and a \emph{single} damped junction localizes its phase. This is the Schmid--Bulgadaev transition \cite{Schmid1983,bulgadaev1984,Chakravarty1982}, at shunt resistance $R=\Rq=h/4e^2$, and dissipation of this kind has been invoked for anomalous metals in films \cite{Mason99,KapitulnikMasonKivelson2001}. For the phase difference of two droplets the two shunts act in series, and the same criterion reads $\alpha=2$. At $\alpha=2$ the integral $\int d\tau\,C(\tau)$ ceases to converge and $\chi_\theta(0)$ begins to diverge as $T\to0$, which is the condition that enters Eq.~\eqref{eq:thouless2}.

\subsection{Ordering temperature}

For $\alpha>2$ the junctions are deep on the phase-coherent side of the Schmid transition, $R_{\rm junc}=\Rq/\alpha_i\ll\Rq$, and Eq.~\eqref{eq:thouless2} has a root. With Eq.~\eqref{eq:correlator},
\begin{equation}
\chi_\theta(0)=\int_0^{1/T}\!d\tau\left(\frac{\pi T\tau_c}{\sin\pi T\tau}\right)^{2/\alpha}
=\tau_c^{2/\alpha}(\pi T)^{\frac{2}{\alpha}-1}\,\sqrt\pi\,
\frac{\Gamma\!\left(\frac{\alpha-2}{2\alpha}\right)}{\Gamma\!\left(\frac{\alpha-1}{\alpha}\right)},
\end{equation}
and with $\tau_c=1/\alpha E_C$ the network orders at
\begin{equation}
\Ts=\widetilde{J}\left(0\right)\left(A_{\alpha}^{\frac{\alpha}{2}}\frac{\widetilde{J}\left(0\right)}{E_{C}}\right)^{\frac{2}{\alpha-2}},\quad
A_\alpha=\frac{\Gamma\!\left(\frac{\alpha-2}{2\alpha}\right)}
{\alpha^{2/\alpha}\,\pi^{\frac{\alpha-4}{2\alpha}}\,\Gamma\!\left(\frac{\alpha-1}{\alpha}\right)} .
\label{eq:phase_order_temp}
\end{equation}
The coefficient $A_\alpha\to1$ for $\alpha\to\infty$, where the classical result $\Ts\to\widetilde J(0)$ is recovered. With the BCS relation $\Delta_{0}=1.76\,\Tco$, Eq.~\eqref{eq:phase_order_temp} gives the form used in the main text,
\begin{equation}
\frac{\Ts}{\Tco}\approx1.76\left(A_{\alpha}\,\frac{\widetilde J(0)}{\Delta_0}\right)^{\frac{\alpha}{\alpha-2}}
\left(\frac{\Delta_{0}}{E_{C}}\right)^{\frac{2}{\alpha-2}}.
\label{eq:ratio}
\end{equation}
Since the Josephson coupling vanishes with the gap, the expression applies only as long as it gives $\Ts<\Tco$. At the mean-field level the result describes a \emph{regime}, $\Ts<T<\Tco$, and not a zero-temperature phase. A genuine $T=0$ anomalous metal would require $\alpha<2$, phase slips (Sec.~\ref{sec:QSMT}), or frustration in $J_{ij}$.

Equation~\eqref{eq:ratio} contains two small parameters. The coupling is reduced by dephasing, $\widetilde J(0)/\Delta_0=\mathcal A\,\ETh/\Em$, and the charging energy enters through $\Delta_0/E_C$ with an exponent that vanishes at strong damping. For $\alpha\to\infty$ only the first survives, and the bound is $\Ts/\Tco\lesssim1.76\,\mathcal A\,\ETh/\Em$. This bound is small only if $\mathcal A\,\ETh/\Em\ll1$. For the transparent droplets of Sec.~\ref{sec:numbers}, where $\mathcal A\,\ETh/\Em$ is of order one, the separation of $\Ts$ from $\Tco$ comes from the finite value of $\alpha$ together with $\Delta_0/E_C\ll1$. Table~\ref{tab:Tstar} illustrates how steeply $\Ts$ depends on $\alpha$.

\begin{table}[h]
\caption{Ordering temperature of an unfrustrated network $\Ts/\Tco$ from Eq.~\eqref{eq:ratio}, capped at one, for $\Delta_0/E_C=4\times10^{-4}$ (first number, $E_C\approx40$~meV) and $\Delta_0/E_C=2\times10^{-2}$ (second number, $E_C=E_Q\approx0.9$~meV).}
\label{tab:Tstar}
\begin{ruledtabular}
\begin{tabular}{lcccc}
$\widetilde J(0)/\Delta_0$ & $\alpha=4$ & $\alpha=6$ & $\alpha=8$ & $\alpha=12$ \\
\hline
$0.3$ & $1\times10^{-4}$ / $0.0069$ & $0.0065$ / $0.046$ & $0.025$ / $0.092$ & $0.077$ / $0.17$ \\
$1$ & $0.0015$ / $0.077$ & $0.039$ / $0.28$ & $0.12$ / $0.46$ & $0.33$ / $0.72$ \\
$3$ & $0.014$ / $0.69$ & $0.21$ / $1$ & $0.54$ / $1$ & $1$ / $1$ \\
\end{tabular}
\end{ruledtabular}
\end{table}

In films the saturating resistance has been related to dissipation near the Schmid point \cite{Mason99,KapitulnikMasonKivelson2001}, where the phase is marginally delocalized. Here the system is nowhere near it. The phases would order if given the chance, and what prevents them is not the strength of quantum fluctuations but the smallness of the coupling that has to overcome them. The anomalous metal is a matter of scales and not of criticality, which is also why $R_{\rm sat}$ varies with gate voltage instead of taking a universal value.

The values in Table~\ref{tab:Tstar} are order-of-magnitude estimates, since they rest on frequencies above the gap. The reduction of $\Ts$ below $\widetilde J(0)$ accumulates in Eq.~\eqref{eq:correlator} between the times $\tau_c=1/\alpha E_C$ and $1/\Ts$, and for $\alpha\ge6$ more than $60\%$ of its logarithm comes from frequencies between $\Delta_0$ and $\alpha E_C$. In this range the conductance of a wall is not the Andreev conductance, and the phase of the pair field does not follow the potential of the droplet rigidly. The correction can have either sign. If the range did not contribute, as expected if a grain embedded in a metal has no charging energy \cite{KKS2019}, $\Ts$ would be of the order of $\widetilde J(0)$, that is, of $\Tco$. If a transparent wall has there the conductance of a normal contact, which is half of the Andreev value, $\Ts$ is lower than in Table~\ref{tab:Tstar} by a factor between about $3$, for $\alpha=12$ and $E_C=0.9$~meV, and $60$, for $\alpha=6$ and $E_C=40$~meV.

\subsection{Relation to the quantum superconductor--metal transition}
\label{sec:QSMT}

Equation~\eqref{eq:rotors} keeps the damping to quadratic order in the phase. The damping of a grain that exchanges charge with a metal in units of $2e$ is periodic \cite{AES1982,FeigelmanLarkin1998,KKS2019},
\begin{equation}
S_{\rm damp}=\frac{\alpha}{4\pi^2}\int\!\!\int d\tau\,d\tau'\,\frac{1-\cos\left[\theta(\tau)-\theta(\tau')\right]}{(\tau-\tau')^2},
\label{eq:periodic}
\end{equation}
which reduces to the second term of Eq.~\eqref{eq:rotors} for small phase differences. The two forms give the same correlator at short times. At long times they differ, since the periodic form allows the phase to slip by $2\pi$. To one loop the slips reduce the damping as $d\alpha/d\ln\tau=-2$, so that the power law of Eq.~\eqref{eq:correlator} holds only up to the time
\begin{equation}
\tau^*\sim\tau_c\,e^{\alpha/2},
\label{eq:taustar}
\end{equation}
beyond which $C(\tau)\propto(\tau^*/\tau)^2$ \cite{FeigelmanLarkin1998,FeigelmanLarkinSkvortsov2001Proximity}. The susceptibility of a single grain is then finite at zero temperature, $\chi_\theta(0)\sim\tau^*$, and Eq.~\eqref{eq:thouless2} has a root at $T=0$ only for $\widetilde J(0)\,\tau^*\gtrsim1$. The coupling at which this happens marks the quantum superconductor--metal transition of Refs.~\cite{FeigelmanLarkin1998,FeigelmanLarkinSkvortsov2001Proximity,SOK2008,KKS2019}. Below the critical coupling the ground state is a metal, and the transition temperature vanishes at the critical coupling.

Equation~\eqref{eq:phase_order_temp} is the opposite limit. It follows from the power law alone and therefore holds for $\Ts\gg1/\tau^*$, that is, for $\widetilde J(0)\,\tau^*\gg1$, far on the superconducting side of the quantum transition. As the coupling is reduced, $\Ts$ follows Eq.~\eqref{eq:phase_order_temp} until it reaches $1/\tau^*$ and then drops to zero at $\widetilde J(0)\sim1/\tau^*$. For $\alpha\to\infty$ it gives $\Ts=\widetilde J(0)$, the classical estimate of Ref.~\cite{KKS2019}, in which the network orders once the temperature falls to the Josephson coupling. The range of the coupling differs as well. In Refs.~\cite{FeigelmanLarkin1998,FeigelmanLarkinSkvortsov2001Proximity,SOK2008,KKS2019} the metal has no mismatch, the coupling decays as $J(r)\propto r^{-2}$ in two dimensions up to the thermal length, and away from the quantum critical point the array orders when the thermal length reaches the distance $b$ between grains, at a temperature of order $D_{\rm N}/b^2$ in a diffusive metal. Here the mismatch restricts the coupling to neighbors (Sec.~\ref{sec:action}), which are much closer than the thermal length, and $\Ts$ is set by the competition of $\widetilde J(0)$ with the charging energy.

The walls decide which limit applies. Equation~\eqref{eq:taustar} holds for tunneling contacts, for which slips would be frequent in our network. For $\alpha\approx6$--$12$ the rate $1/\tau^*\sim\alpha E_Ce^{-\alpha/2}$ is $0.03$--$0.27$~meV with the quantum part $E_Q\approx0.9$~meV of the charging energy alone, and larger with the geometric part, while $\widetilde J(0)\approx(0.4$--$2.4)\Delta_0$ is only $6$--$36~\mu$eV (Sec.~\ref{sec:numbers}). Except possibly at the largest damping and the smallest charging energy the network would then not order at any temperature. The finite $\Ts$ of Table~\ref{tab:Tstar} therefore rests on walls that suppress the slips. The amplitude of a slip is controlled by the reflection of the channels that connect grain and metal. For a normal grain the oscillations of the energy with the gate charge vanish when a channel is open \cite{Matveev1995,Nazarov1999}, and we expect the same of a wall with channels of perfect Andreev reflection. For transparent droplets slips then do not limit Eq.~\eqref{eq:phase_order_temp} at the temperatures of interest. For reflecting walls $1/\tau^*$ can exceed $\widetilde J(0)$, since $E_C\gg\Delta_0$, and the anomalous metal is then a zero-temperature state of the kind discussed in Ref.~\cite{KKS2019}. The admittance of the wall, listed among the open steps in Sec.~\ref{sec:tests}, decides between the two cases.

\section{Transport in the phase-incoherent window}
\label{sec:transport}

\subsection{Effective-medium resistance}

For $\Ts\ll T \ll \Tco$ the pairing amplitude has developed inside every superconducting domain, but the phases of different domains are not globally locked. The domains do not provide a dissipationless current path across the sample. They act as highly conducting inclusions in the normal matrix. Under an applied bias their phases slide relative to those of their neighbors, which produces a finite resistance of order $R_{\rm junc}\sim\Rq/\alpha_i$ with $\Rq=h/4e^2$, so that the effective conductivity of a paired region is $\sS\simeq\alpha_i/2\pi\Rq$ (Sec.~\ref{sec:contrast}).

Transport in this window is that of a two-component composite. The paired domains occupy an area fraction $x$, and the matrix has conductivity $\sN=1/\RN$. Once the pairing amplitude is saturated, neither conductivity varies strongly with temperature, and the plateau is controlled by the geometry. In the two-dimensional Bruggeman approximation \cite{Bruggeman1935,Landauer1952,Kirkpatrick1973} the effective conductivity $\sigma_e$ satisfies
\begin{equation}
x\, \frac{\sS-\sigma_e}{\sS+\sigma_e} + (1-x)\, \frac{\sN-\sigma_e}{\sN+\sigma_e} = 0.
\label{eq:brugg_sm}
\end{equation}
The approximation replaces the actual geometry by a statistically isotropic mixture. Each region is treated as if it were embedded in a uniform medium of conductivity $\sigma_e$, and $\sigma_e$ is fixed by requiring that the perturbations produced by the two kinds of regions cancel on average. With $\lambda=\sS/\sN$,
\begin{equation}
\frac{\sigma_e}{\sN} = \frac{1}{2} \left[ (2x-1)(\lambda-1) + \sqrt{(2x-1)^2(\lambda-1)^2+4\lambda} \right],
\label{eq:brugg_solution}
\end{equation}
which for $\lambda\gg1$ and below the connectivity threshold reduces to
\begin{equation}
\frac{R_{\rm sat}}{\RN} \approx 1-2x, \qquad x<\frac{1}{2}.
\label{eq:onemtwox}
\end{equation}
The threshold $x_c=1/2$ is that of a symmetric two-dimensional composite. It is not an exact percolation threshold of the microscopic texture, and it shifts with the shape of the domains, their spatial correlations, anisotropy, and finite size. For finite $\lambda$, Eq.~\eqref{eq:brugg_solution} gives $R_e(x=1/2)/\RN=1/\sqrt\lambda$ and not a vanishing resistance. A connected path of highly conducting but phase-incoherent domains is also not a superconductor. As the paired fraction increases, however, the connectivity that lowers the classical resistance also increases the number and strength of the Josephson links, so that $\widetilde J(0)$ and $\Ts$ rise [Eqs.~\eqref{eq:Jzero_sm} and \eqref{eq:ratio}]. The crossover to the zero-resistance pocket involves both effects, classical current redistribution above $\Ts$ and global phase locking once $\Ts$ enters the experimental window.

The effective-medium description accounts for three features. The plateau is nearly independent of temperature: for $T\ll\Tco$ the pairing amplitude is saturated and the conductivity of the gapless matrix varies weakly, so the resistance has neither an activated form nor a superconducting power law. The plateau is continuously tunable as long as the domains follow the gates, since the position inside the coexistence strip, $(D-D^*)/\Delta D$, changes the paired area fraction continuously (Sec.~\ref{sec:electro}). And the plateau is not universal, $R_{\rm sat}=R_{\rm sat}(x,\lambda,\text{geometry})$, which distinguishes the mechanism from a quantum-critical separatrix, where the resistance would be tied to a critical value.

\subsection{Conductivity ratio and the size of the conducting units}
\label{sec:contrast}

The plateau lies well below $\RN$ only if $\lambda\gg1$. A round region of radius $a$ without internal resistance, whose boundary has the total conductance $\alpha/\Rq$, acts in an effective medium as an inclusion of conductivity $\sS=\alpha/2\pi\Rq$, the boundary conductance per unit length times the radius. With $\sN=1/\RN$ for a sheet resistance $\RN$,
\begin{equation}
\lambda\simeq\frac{\alpha}{2\pi}\,\frac{\RN}{\Rq}\;\simeq\;\frac{4}{\pi}\,\frac{a}{\ell}.
\label{eq:lambda_sm}
\end{equation}
The second form holds for transparent walls, $\alpha=g_f\kN a$ for $g_f$ flavors, in a matrix with mean free path $\ell$ and Drude conductivity $\sN=g_f\kN\ell\,e^2/2h$. In films with $\RN\sim\Rq$ the condition $\alpha\gg1$ is sufficient. In a good metal it is not, and one needs $\alpha\gg2\pi\Rq/\RN$, that is, $a\gg\ell$. The same conclusion follows from a ballistic argument. In a matrix whose mean free path exceeds the size of a droplet, a transparent droplet is entered and left by Andreev conversion with conductance $2G_{\rm Sh}$ at each of its two faces, where $G_{\rm Sh}$ is the Sharvin conductance of the same aperture \cite{BTK1982}. The two faces in series give $G_{\rm Sh}$, which is the conductance of the piece of matrix that the droplet replaces. An isolated incoherent droplet in a ballistic matrix therefore does not lower the resistance at all. A plateau well below $\RN$ requires conducting units that are larger than the mean free path of the matrix, that is, clusters of droplets whose phases are locked by their strongest links, or a mean free path that is reduced to the scale of the texture.

The second possibility deserves a comment. Away from the coexistence region the mean free path greatly exceeds the domain size. Inside the microemulsion the texture itself is a source of scattering, since carriers of the matrix repeatedly encounter boundaries between phases with different spin, valley, or layer polarization. The transport mean free path can then be reduced toward the scale of the texture, $\ell_{\rm eff}\sim L$, which makes a coarse-grained diffusive description plausible even when the surrounding homogeneous phases are ballistic. The resistive ridges observed near flavor boundaries in the octalayer, heptalayer, and 13-layer devices \cite{Okounkova2026,Kumar2025triplet,Guo2025R13} are consistent with such enhanced scattering. The height of the ridge measures $\ell_{\rm eff}$ directly. In R8G the normal state at the anomalous-metal pocket remains an excellent metal, with a sheet conductance approaching $1000\,e^2/h$ \cite{Okounkova2026}, which corresponds to a mean free path of several microns ($5.9~\mu$m from the onset of quantum oscillations \cite{Okounkova2026}) and not of $30$~nm. For this device the first possibility, phase-locked clusters, is therefore the relevant one (Sec.~\ref{sec:numbers}).

\subsection{Critical field of a small domain}

For a homogeneous two-dimensional superconductor the orbital upper critical field is $B_{c2}\simeq\Phi_0/2\pi\xiz^2$. A domain smaller than the coherence length cannot accommodate the vortex structure of the bulk, and the field suppresses superconductivity through the phase gradient it imposes across the domain. For a disk of radius $R<\xiz$ with uniform order parameter $\psi$ in a perpendicular field $B$, in the gauge $\bm A=\tfrac12B\,r\,\hat\varphi$, the Ginzburg--Landau kinetic energy averaged over the disk is
\begin{equation}
\frac{\hbar^2}{2m^*}\Big\langle\Big|\frac{2eB}{\hbar}\frac{r}{2}\Big|^2\Big\rangle|\psi|^2=\frac{e^2B^2\langle r^2\rangle}{2m^*}|\psi|^2=\frac{e^2B^2R^2}{4m^*}|\psi|^2,
\end{equation}
which destroys the condensate when it equals the condensation term $\tfrac{\hbar^2}{2m^*\xiz^2}|\psi|^2$,
\begin{equation}
B_c^{\rm drop}=\frac{\sqrt2\,\hbar}{eR\,\xiz}=\frac{\sqrt2\,\Phi_0}{\pi R\,\xiz}\sim\frac{\Phi_0}{2\pi\xiz L},\qquad\Phi_0=\frac{\pi\hbar}{e}.
\label{eq:Bcdrop}
\end{equation}
The relevant orbital area is $\xiz L$ and not $\xiz^2$, and $B_c^{\rm drop}/B_{c2}\sim\xiz/L$. Confinement enhances the local pair-breaking field only for $L<\xiz$. For droplets with $L\gtrsim\xiz$, which is the regime required by the granular description, the field at which pairing is lost is the bulk value, $B_{\rm pair}\simeq\Phi_0/2\pi\xiz^2$, as used in the main text.

The lower field scale is a property of the network. A perpendicular field introduces relative phases between the Josephson couplings and frustrates coherent transport around the loops of the texture. Global superconductivity is lost when the flux through a characteristic loop becomes comparable to a flux quantum,
\begin{equation}
B_{\rm net} \sim \frac{\Phi_0}{A_{\rm loop}}, \qquad \Phi_0=\frac{h}{2e},
\label{eq:Bcnetwork}
\end{equation}
with $A_{\rm loop}$ the area enclosed by connected superconducting domains. Near the connectivity threshold the largest loops are set by the correlation length of the network, $\xi_{\rm p}\sim L|x-x_c|^{-\nu}$ with $\nu=4/3$ in two-dimensional percolation \cite{StaufferAharony1994}, so that $B_{\rm net}\sim\Phi_0/\xi_{\rm p}^2\propto|x-x_c|^{8/3}$. This is the form drawn in Fig.~3(c) of the main text.

\subsection{Critical currents}

\emph{Local depairing current.} A current through a superconducting domain gives the condensate a superfluid velocity $v_s$. The quasiparticle energies are Doppler shifted by $\pm p_Fv_s$, and pairing survives while $p_Fv_s<\Delta_0$ \cite{Bardeen1962}. The maximal supercurrent per unit width of a two-dimensional sheet is therefore
\begin{equation}
j_{\rm dep}=e\,n\,v_s^{\max}=e\,\frac{k_F^2}{2\pi}\,\frac{\Delta_0}{\hbar k_F}=\frac{e\,k_F\Delta_0}{2\pi\hbar},
\end{equation}
up to factors that depend on the flavor degeneracy and the band structure, and a domain of width $L$ carries
\begin{equation}
I_{\rm pair} \sim \frac{e k_F\Delta_0L}{2\pi\hbar}.
\label{eq:Ic_drop}
\end{equation}
This is a local pair-breaking scale. It is controlled by $\Delta_0$ and by the electronic structure inside a paired domain, and it tracks $\Tco$ and not the connectivity of the network.

\emph{Network critical current.} The zero-resistance state is lost at a lower current, when the Josephson network can no longer maintain a stationary phase configuration. A single link carries $I_{ij}=(2e/\hbar)J_{ij}\sin(\theta_i-\theta_j)$, so the critical current of the network is set by the total Josephson coupling across its weakest current-carrying cut,
\begin{equation}
I_{\rm net} \sim \frac{2e}{\hbar} \sum_{\langle ij\rangle\in{\rm cut}} |J_{ij}|.
\label{eq:Ic_network}
\end{equation}
Unlike $I_{\rm pair}$, this scale depends on the number, strength, and arrangement of the links. At $I_{\rm net}$ the relative phases of different domains begin to slide and the sample develops a voltage, while the pairing amplitude inside each domain remains intact. At $I_{\rm pair}$ the applied current suppresses the local condensate itself.

On the superconducting side, where the network is well connected, the two scales may be difficult to resolve and can appear as a single nonlinear transition. As the gates reduce the paired area fraction toward the anomalous-metal pocket, $I_{\rm net}$ decreases rapidly, since the current must pass through fewer and weaker links, and it vanishes at the threshold with a percolation-type power law. The scale $I_{\rm pair}$ changes much less, provided that $\Delta_0$ and the properties of the individual domains remain approximately unchanged. The crossover therefore shows two current-induced features, an inner one at $I_{\rm net}$ and an outer one near $I_{\rm pair}$. Upon entering the anomalous-metal pocket the inner feature disappears, since the network is no longer phase ordered at zero current, while the outer feature survives as evidence for local pairing within the resistive state. Multiple nonlinear current scales can also arise from vortex depinning, heating, multiband superconductivity, or nonuniform current flow. The stronger signature is the different gate dependence of the two scales.

\section{Electrostatics of coexistence and the microemulsion}
\label{sec:electro}

\subsection{Phase separation with a density jump is forbidden}

Let the flavor transition be first order with a density jump $\delta n$ at fixed chemical potential, and let $f(n)$ be the free energy per area. With gates at distance $d$ the system at imposed mean density $\bar n$ has the energy $f(n)+\tfrac{e^2}{2C}(n-\bar n)^2$ with $C=\epsilon\epsilon_0/d$, and the gain of separating into the two phases by a Maxwell construction is at most $\Delta f_{\rm bulk}\simeq\tfrac18|f''|\delta n^2\sim\delta n^2/8\mathcal N$. For a domain of size $L$ the electrostatic cost of its excess charge is $\tfrac12V(2\pi/L)\delta n^2$, with the dual-gate-screened interaction $V(q)=\tfrac{e^2}{2\epsilon\epsilon_0q}\tanh(qd)$ \cite{Kolar2023}, that is, $V\simeq e^2L/4\pi\epsilon\epsilon_0$ for $L\ll d$ and $e^2d/2\epsilon\epsilon_0$ for $L\gg d$. For $\delta n=10^{12}$~cm$^{-2}$, $\mathcal N=5$~eV$^{-1}$nm$^{-2}$, $\epsilon=4$, and $d=30$~nm, with $e^2/\epsilon_0=18.1$~eV\,nm, the gain is about $2\times10^{-6}$~eV\,nm$^{-2}$. The cost is about $1.8\times10^{-5}\,L[{\rm nm}]$~eV\,nm$^{-2}$ for $L<d$ and about $3\times10^{-3}$~eV\,nm$^{-2}$ for $L>d$. The cost exceeds the gain by a factor of ten already at $L=1$~nm and by $10^3$ at $L\ge d$. Equivalently, the gate capacitance adds a positive curvature $e^2/C=e^2d/\epsilon\epsilon_0\approx140$~eV\,nm$^2$ to the free energy, which is much larger than $1/\mathcal N=0.2$~eV\,nm$^2$. This is also why negative compressibility is measured directly in gated devices and is not hidden by a Maxwell construction. Coexisting domains must have the same density to within $\delta n_{\rm dom}\sim\Delta\mu\,C/e^2\sim10^{9}$~cm$^{-2}$ for $\Delta\mu\sim1$~meV.

\subsection{Dipolar coexistence of layer-polarized phases}

Equal density does not require the two phases to have the same internal charge distribution. In rhombohedral graphene the low-energy states reside on the two outer surfaces. Two phases can have the same total carrier density but different vertical layer polarizations. If their surface-charge distributions differ by $\delta n_L$, their dipole densities differ by
\begin{equation}
\delta p_z = e\,\delta n_L \tz, \qquad \tz=(N-1)d_0 ,
\label{eq:dipole_contrast}
\end{equation}
with $d_0=0.335$~nm and $\tz\approx2.3$~nm for R8G. The relevant quantity is the difference $\delta p_z$ between the phases and not their absolute polarization. A uniform component of the polarization shifts the displacement field. The spatially varying component produces the electrostatic interaction between domains. A finite applied displacement field therefore does not prevent the microemulsion. It selects the relative energy and area fraction of the two phases.

The difference in layer polarization can be related to measurable quantities. Let $f_{1,2}(n,E_z)$ be the free-energy densities of the two uniform phases at the density fixed by the gates and at the field $E_z=D/\epsilon_\perp\epsilon_0$ in the stack, with $\partial f_i/\partial n=\mu_i$ and $\partial f_i/\partial E_z=-p_z^{(i)}$. Differentiating the condition of degeneracy $f_1=f_2$ along the boundary $n^*(E_z)$ gives a Clausius--Clapeyron relation,
\begin{equation}
\delta p_z=\Delta\mu\,\frac{dn^*}{dE_z},
\label{eq:CC}
\end{equation}
with $\delta p_z=p_z^{(1)}-p_z^{(2)}$ and $\Delta\mu=\mu_1-\mu_2$ the jump of the chemical potential across the boundary at fixed density. A first-order boundary whose position depends on the displacement field therefore separates phases of different layer polarization, while a boundary that does not move with $D$ has $\delta p_z=0$. The slope of the boundary in the $(n,D)$ plane and a compressibility measurement of $\Delta\mu$ determine the difference, and with it $E_{\rm dip}$, without a microscopic calculation.

The first-order transition creates the tendency toward phase separation, and the wall tension $\sigma$ favors coarsening, since larger domains contain less interface per unit area. The difference in polarization opposes this. A wall separates regions with different vertical dipole densities, and the long-range interaction of this texture lowers the energy of a state with many walls. For a characteristic domain spacing $L$ the dipolar contribution to the energy of a wall per unit length is
\begin{equation}
E_{\rm dip}^{\rm wall}(L) \simeq -E_{\rm dip}\ln\frac{L}{\tz}, \qquad E_{\rm dip} = \frac{e^2\delta n_L^2\tz^2} {4\pi\epsilon\epsilon_0}=\frac{\delta p_z^2}{4\pi\epsilon\epsilon_0},
\label{eq:coulomb}
\end{equation}
up to a geometry-dependent factor of order one. This is the argument of Spivak and Kivelson \cite{SpivakKivelson2004,Jamei2005}, with the layer dipoles in the role of the image dipoles of a gated electron gas. The thickness $\tz$ provides the short-distance cutoff. At shorter distances the opposite charges on the two surfaces are resolved separately, and at larger distances they act as a dipole. The spacing between neighboring walls provides the long-distance cutoff, and the gates cut off the logarithm at $d$. The competition is between a positive bare tension and a negative, scale-dependent dipolar contribution,
\begin{equation}
\sigma_{\rm eff}(L) = \sigma-E_{\rm dip}\ln\frac{L}{\tz}.
\label{eq:sigma_eff}
\end{equation}
The wall length per unit area scales as $1/L$. Minimizing the energy density $\sigma_{\rm eff}(L)/L$ gives
\begin{equation}
\frac{d}{dL}\frac{\sigma-E_{\rm dip}\ln(L/\tz)}{L}=0\quad\Longrightarrow\quad
L^* \simeq \tz\exp\!\left( 1+\frac{\sigma}{E_{\rm dip}} \right),
\label{eq:Lstar_sm}
\end{equation}
again up to a geometry-dependent numerical factor. The solution exists only within a window of length scales. The continuum dipole description requires $L^*\gtrsim\tz$, and the logarithmic interaction must remain unscreened over the domain size,
\begin{equation}
\tz\lesssim L^*\lesssim d,
\qquad\text{or}\qquad
\frac{\sigma}{E_{\rm dip}}\lesssim\ln\frac{d}{\tz}-1 .
\label{eq:L_window}
\end{equation}
For $d=30$~nm the right-hand side is $1.6$. For a larger tension the gates cut off the interaction before a minimum is reached. The system then tends toward macroscopic phase separation, limited in practice by sample geometry, strain, or pinning, and a single flavor domain wall that crosses the channel acts as one weak link of the channel width.

\emph{Numbers.} With $\delta n_L=10^{12}$~cm$^{-2}$, $\tz=2.3$~nm and $\epsilon=4$, $E_{\rm dip}\approx0.2$~meV/nm. The dipolar energy grows as $\tz^2$, that is, as the square of the number of layers at fixed $\delta n_L$, so thick stacks are much more prone to the microemulsion than bilayers or trilayers. This statement holds at fixed $\delta n_L$. At a fixed difference of the inter-surface potentials, Eq.~\eqref{eq:dU}, $E_{\rm dip}$ does not depend on the thickness. For the wall tension we only have a Landau estimate. For a free energy $f=-|a|m^2+bm^4+c(\nabla m)^2$ the wall profile is $m=m_0\tanh(x/\xi_s)$, and the tension is $\sigma\approx3.8\,\Delta f_c\,\xi_s$ in terms of the condensation energy density $\Delta f_c=a^2/4b$ and the wall width $\xi_s=\sqrt{c/|a|}$. For a flavor transition $\Delta f_c\sim\delta n_{\rm f}^2/2\mathcal N\sim10^{-5}$~eV\,nm$^{-2}$, with $\delta n_{\rm f}\sim10^{12}$~cm$^{-2}$ the density transferred between the flavors, and $\xi_s\sim5$~nm, which gives $\sigma\sim0.2$~meV/nm and $\sigma/E_{\rm dip}$ of order one, hence $L^*\sim\tz e^{1+\sigma/E_{\rm dip}}\sim10$--$30$~nm. The exponential sensitivity to $\sigma$ and to $\delta n_L$, neither of which has been computed microscopically or measured for six to eight layers, is the main quantitative uncertainty of the mechanism.

The value $\delta n_L=10^{12}$~cm$^{-2}$ is of the order of the carrier density and should be read as an upper limit. Surface densities that differ by $\delta n_L$ between the two phases imply inter-surface potentials that differ by
\begin{equation}
\Delta U=\frac{e^2\tz\,\delta n_L}{\epsilon_\perp\epsilon_0},
\label{eq:dU}
\end{equation}
which is $1.4$~meV per $10^{10}$~cm$^{-2}$ for $\tz=2.3$~nm and $\epsilon_\perp=3$, and $140$~meV for $\delta n_L=10^{12}$~cm$^{-2}$. The density of states, $5\times10^{11}$~cm$^{-2}$\,meV$^{-1}$ per flavor, is large compared with the capacitance of the stack, $\epsilon_\perp\epsilon_0/e^2\tz\approx7\times10^{9}$~cm$^{-2}$\,meV$^{-1}$, so the latter limits the charge that moves between the surfaces when the two phases differ in their layer energies by $\Delta U$. If $\Delta U$ is of the order of the exchange energies, a few meV, then $\delta n_L$ is of order $10^{10}$~cm$^{-2}$. In terms of $\Delta U$ the dipolar energy is $E_{\rm dip}=\epsilon_\perp^2\epsilon_0\Delta U^2/4\pi\epsilon e^2$, about $0.04~\mu$eV/nm for $\Delta U=2$~meV and $4~\mu$eV/nm for $20$~meV.

The wall tension is equally uncertain. The estimate above, $\sigma\sim0.2$~meV/nm, is that of a wall between two symmetry-related states, whose barrier is the full condensation energy. At a first-order point between the unpolarized and the polarized phase the barrier is a fraction of it. For the Landau energy $f=\tfrac a2m^2-\tfrac b4m^4+\tfrac c6m^6$ with degenerate minima at $m=0$ and $m_0$ the barrier is $bm_0^4/54$. With $bm_0^4/4$ of the order of the kinetic cost of full polarization, $n^2/8\mathcal N\approx4~\mu$eV\,nm$^{-2}$, and a wall width of $5$--$10$~nm one finds $\sigma\sim2$--$10~\mu$eV/nm. The window of Eq.~\eqref{eq:L_window}, $\sigma\lesssim1.6\,E_{\rm dip}$, then requires $E_{\rm dip}\gtrsim1$--$6~\mu$eV/nm, that is, $\delta n_L\gtrsim(0.8$--$1.8)\times10^{11}$~cm$^{-2}$ and $\Delta U\gtrsim11$--$25$~meV. With $\sigma\sim0.2$~meV/nm it requires $\delta n_L\approx10^{12}$~cm$^{-2}$. The intrinsic microemulsion therefore needs two phases whose vertical structures differ strongly, by more than the exchange energies suggest for the half metal and the unpolarized metal. The width of the strip, Eq.~\eqref{eq:DeltaD}, is proportional to $\delta n_L$ at fixed $L^*$ and is $0.1$--$0.5$~mV/nm for $\delta n_L=10^{11}$~cm$^{-2}$.

Disorder is a second route to the mixture. When the window is missed the walls coarsen, and the size of the domains is set by disorder. Disorder that shifts the local balance between the two phases acts on the first-order transition as a random field, and in two dimensions it rounds the transition \cite{ImryWortis1979,AizenmanWehr1989}. Defects that are far less dense than the carriers, such as charged defects in the hBN, shift the local position in the strip over distances of the order of their spacing, and the paired phase collects where the shift favors it. A domain of size $L$ forms where the disorder lowers the bulk energy by more than the wall costs, $|\delta f|L^2\gtrsim\sigma L$, with $\delta f\simeq\Delta\mu\,\delta n_{\rm dis}$ for a fluctuation $\delta n_{\rm dis}$ of the local density and a difference $\Delta\mu$ between the chemical potentials of the two phases. For $\Delta\mu\sim1$~meV, $\delta n_{\rm dis}\sim10^{9}$~cm$^{-2}$, of the order of the residual density fluctuations of graphene on hBN \cite{Xue2011}, and $\sigma\sim2$--$10~\mu$eV/nm, domains larger than $\sigma/\Delta\mu\,\delta n_{\rm dis}\approx0.2$--$1~\mu$m follow the disorder landscape. The mixture then exists where the distance from the degeneracy line is within the amplitude of the disorder. Its domains have equal density to the accuracy set by the gates, the gates tune their area fraction, and the paired phase forms connected regions of micron size where the landscape favors it. Such domains satisfy $L\gg\xiz$, their damping is of order $10^3$, and the network of Secs.~\ref{sec:Tstar} and \ref{sec:transport} applies to them in its classical limit.

\emph{Valley versus layer domains.} The mechanism requires a vertical dipole difference and therefore distinguishes between types of coexistence. Domains of opposite valley polarization carry no net vertical dipole. For them $E_{\rm dip}=0$, $L^*\to\infty$, and the domains coarsen to macroscopic size. Micron-scale valley domains are what local magnetometry finds in the quarter-metal regime \cite{Sheekey2026}. Coexistence of phases with different layer polarization, by contrast, fragments to the scale $\tz\lesssim L\lesssim d$.

\subsection{Morphology and width of the coexistence strip}

The morphology depends on the relative area fractions. Near the center of the coexistence region, where the two phases occupy comparable areas, stripes are favored. Away from the center the minority phase forms droplets in the majority phase \cite{SeulAndelman1995,NgVanderbilt1995}. The droplet regime is the direct realization of the rotor model. Which flavor phase is paired is not fixed by the mechanism. It requires only that the two phases differ in layer polarization and that pairing be substantially stronger in one of them.

The microemulsion occupies a finite region around the first-order boundary and not only the line on which the uniform phases are degenerate. Let $f_1(n,D)$ and $f_2(n,D)$ be the free-energy densities of the two uniform phases, with $f_1(n,D^*)=f_2(n,D^*)$ on the first-order line $D^*(n)$. Away from this line, an area fraction $x$ of the phase with the higher energy costs $\delta f_{\rm bulk}\simeq x|f_1-f_2|$, and the domain structure gains a dipolar energy $|\delta f_{\rm wall}|\sim xE_{\rm dip}/L^*$, up to a morphology-dependent factor. The mixed state survives while
\begin{equation}
|f_1-f_2| \lesssim c_x\frac{E_{\rm dip}}{L^*},
\label{eq:coexistence_condition}
\end{equation}
with $c_x$ of order one. The field $E_z=D/\epsilon_\perp\epsilon_0$ inside the stack is conjugate to the vertical polarization, $\partial f_i/\partial E_z=-p_z^{(i)}$, so that $|f_1-f_2|\simeq\delta p_z|E_z-E_z^*|$ close to the line. In terms of the experimental variable $D/\epsilon_0$ the strip has the width
\begin{equation}
\frac{\Delta D}{\epsilon_0} \sim c_D\,\epsilon_\perp\frac{E_{\rm dip}} {L^*\,\delta p_z},
\label{eq:DeltaD}
\end{equation}
where $\epsilon_\perp$ is the out-of-plane dielectric constant of the stack and $c_D$ an order-one factor that includes the convention for full or half width. For $E_{\rm dip}=0.2$~meV/nm, $\delta p_z=0.023\,e$/nm and $\epsilon_\perp=3$ this gives about $1$~mV/nm for $L^*=30$~nm and $5$~mV/nm for $L^*=5$~nm. Within this strip the displacement field continuously changes the relative area fractions of the two phases, and with them the connectivity of the paired domains, without a substantial change of the local pairing amplitude.

\section{Band model and pairing}
\label{sec:model}

This section gives the minimal band model used in the main text: the reduction of the $2N$-band continuum Hamiltonian of rhombohedral graphene to its two surface orbitals, the spin splitting and the Ising spin--orbit coupling added to it, the condition for a Mexican-hat band bottom, and the pairing susceptibility. The applied displacement field does not translate into an unscreened potential difference between the outer layers. In a thick stack the electronic charge screens the external field strongly, and the layer potentials $u_l$ have to be determined self-consistently \cite{Koshino2010,Kolar2023,Kumar2026dual,Krotzsch2026}. We do not perform such a calculation here. The on-site energies $u_l$ are treated as parameters, and the numbers used in Sec.~\ref{sec:numbers} are representative values.

\subsection{Continuum Hamiltonian}
In the basis $\Phi=(\phi_1,\dots,\phi_N)^T$, $\phi_l=(\psi_{A_l},\psi_{B_l})^T$, the $N$-layer rhombohedral continuum Hamiltonian for valley $\xi$ is
\begin{equation}
\mathcal H_N^{(\xi)}=\begin{pmatrix}D_1&V&\Gamma_2\\ V^\dagger&D_2&V&\Gamma_2\\ \Gamma_2^\dagger&V^\dagger&D_3&\ddots\\ &\Gamma_2^\dagger&\ddots&\ddots&V&\Gamma_2\\ &&&V^\dagger&D_{N-1}&V\\ &&&\Gamma_2^\dagger&V^\dagger&D_N\end{pmatrix},\quad
D_l=\begin{pmatrix}u_l&v\pi^\dagger\\ v\pi&u_l\end{pmatrix},\quad
V=\begin{pmatrix}-v_4\pi^\dagger&v_3\pi\\ \gamma_1&-v_4\pi^\dagger\end{pmatrix},\quad
\Gamma_2=\begin{pmatrix}0&\gamma_2/2\\0&0\end{pmatrix}.
\label{eq:HN}
\end{equation}
$\gamma_0$ is the intralayer $A_l$--$B_l$ hopping, $\gamma_1$ the vertical dimer hopping $B_l$--$A_{l+1}$, $\gamma_3$ the skew hopping $A_l$--$B_{l+1}$ (trigonal warping), $\gamma_4$ the skew hoppings $A_l$--$A_{l+1}$ and $B_l$--$B_{l+1}$ (particle--hole asymmetry), $\gamma_2$ the vertical second-neighbor-layer hopping $A_l$--$B_{l+2}$, and $u_l$ the layer on-site energies.

\subsection{Partitioning into low- and high-energy sectors}
Partition the $2N$ orbitals into the two sites without a $\gamma_1$ partner, $\mathcal L=\{A_1,B_N\}$, and the $N-1$ dimers $\mathcal H_{\rm dim}=\bigoplus_{l=1}^{N-1}\{B_l,A_{l+1}\}$. Reordering the basis so that $\mathcal L$ comes first,
\begin{equation}
\mathcal H_N^{(\xi)}=\begin{pmatrix}H_{LL}&T\\ T^\dagger&H_{HH}\end{pmatrix},\qquad
H_{LL}\in\mathrm{Mat}(2\times2),\quad T\in\mathrm{Mat}(2\times(2N-2)),\quad H_{HH}\in\mathrm{Mat}((2N-2)\times(2N-2)).
\end{equation}
The nonvanishing elements of $T$ are
\begin{equation}
\begin{aligned}
\bra{A_1}T\ket{B_1}&=v\pi^\dagger,& \bra{A_1}T\ket{A_2}&=-v_4\pi^\dagger,& \bra{A_1}T\ket{B_2}&=v_3\pi,\\
\bra{B_N}T\ket{A_N}&=v\pi,& \bra{B_N}T\ket{B_{N-1}}&=-v_4\pi,& \bra{B_N}T\ket{A_{N-1}}&=v_3\pi^\dagger,
\end{aligned}
\end{equation}
plus, for $N\ge4$, $\bra{A_1}T\ket{B_3}=\gamma_2/2$ and $\bra{B_N}T\ket{A_{N-2}}=\gamma_2/2$. For $N=3$ the unique $\gamma_2$ bond $A_1$--$B_3$ lies entirely within $\mathcal L$ and appears in $H_{LL}$ instead. As an explicit example, for $N=3$ in the reordered basis $\{A_1,B_3\,|\,B_1,A_2,B_2,A_3\}$,
\begin{equation}
H_{LL}=\begin{pmatrix}u_1&\gamma_2/2\\ \gamma_2/2&u_3\end{pmatrix},\quad
T=\begin{pmatrix}v\pi^\dagger&-v_4\pi^\dagger&v_3\pi&0\\ 0&v_3\pi^\dagger&-v_4\pi&v\pi\end{pmatrix},\quad
H_{HH}=\begin{pmatrix}u_1&\gamma_1&v\pi^\dagger&-v_4\pi^\dagger\\ \gamma_1&u_2&-v_4\pi^\dagger&v_3\pi\\ v\pi&-v_4\pi&u_2&\gamma_1\\ -v_4\pi&v_3\pi^\dagger&\gamma_1&u_3\end{pmatrix},
\end{equation}
and for $N=4$ in the basis $\{A_1,B_4\,|\,B_1,A_2,B_2,A_3,B_3,A_4\}$
\begin{equation}
\begin{gathered}
H_{LL}=\begin{pmatrix}u_1&0\\0&u_4\end{pmatrix},\quad
T=\begin{pmatrix}v\pi^\dagger&-v_4\pi^\dagger&v_3\pi&0&\gamma_2/2&0\\ 0&\gamma_2/2&0&v_3\pi^\dagger&-v_4\pi&v\pi\end{pmatrix},\\[4pt]
H_{HH}=\begin{pmatrix}u_1&\gamma_1&-v_4\pi^\dagger&0&0&0\\ \gamma_1&u_2&v\pi^\dagger&-v_4\pi^\dagger&v_3\pi&0\\ -v_4\pi&v\pi&u_2&\gamma_1&-v_4\pi^\dagger&0\\ 0&-v_4\pi&\gamma_1&u_3&v\pi^\dagger&-v_4\pi^\dagger\\ 0&v_3\pi^\dagger&-v_4\pi&v\pi&u_3&\gamma_1\\ 0&0&0&-v_4\pi&\gamma_1&u_4\end{pmatrix}.
\end{gathered}
\end{equation}
$N=4$ is the first case in which $H_{LL}$ is diagonal, and $N=5$ the first in which $\gamma_2/2$ appears inside the dimer sector.

\subsection{Effective low-energy Hamiltonian}
The Schr\"odinger equation in block form,
\begin{equation}
H_{LL}\psi_L+T\psi_H=\varepsilon\psi_L,\qquad T^\dagger\psi_L+H_{HH}\psi_H=\varepsilon\psi_H,
\end{equation}
gives $\psi_H=(\varepsilon-H_{HH})^{-1}T^\dagger\psi_L$ and hence $[H_{LL}+T(\varepsilon-H_{HH})^{-1}T^\dagger]\psi_L=\varepsilon\psi_L$. Since $\|H_{HH}^{-1}\|\sim\gamma_1^{-1}$ and $|\varepsilon|\ll\gamma_1$,
\begin{equation}
(\varepsilon-H_{HH})^{-1}=-H_{HH}^{-1}(1-\varepsilon H_{HH}^{-1})^{-1}\simeq-H_{HH}^{-1}-\varepsilon H_{HH}^{-2},
\end{equation}
so that
\begin{equation}
\big[H_{LL}-TH_{HH}^{-1}T^\dagger\big]\psi_L\simeq\varepsilon\big[1+TH_{HH}^{-2}T^\dagger\big]\psi_L\quad\Longleftrightarrow\quad h\psi_L=\varepsilon S\psi_L,\qquad h=H_{LL}-TH_{HH}^{-1}T^\dagger,\quad S=1+TH_{HH}^{-2}T^\dagger .
\end{equation}
$S$ is the physical overlap, $\Psi^\dagger\Psi=\psi_L^\dagger S\psi_L+O(\varepsilon/\gamma_1)$. Writing $\psi_L=S^{-1/2}\tilde\psi_L$ turns the generalized eigenproblem into an ordinary one with the orthonormalized effective Hamiltonian
\begin{equation}
H_{\rm eff}=S^{-1/2}hS^{-1/2}=\big[1+TH_{HH}^{-2}T^\dagger\big]^{-1/2}\big[H_{LL}-TH_{HH}^{-1}T^\dagger\big]\big[1+TH_{HH}^{-2}T^\dagger\big]^{-1/2}.
\end{equation}
The small parameter is $s=\|TH_{HH}^{-2}T^\dagger\|\sim v^2k^2/\gamma_1^2$. Expanding $S^{-1/2}\simeq1-\tfrac12TH_{HH}^{-2}T^\dagger$,
\begin{equation}
H_{\rm eff}=H_{LL}-TH_{HH}^{-1}T^\dagger-\tfrac12\big\{TH_{HH}^{-2}T^\dagger,\,H_{LL}-TH_{HH}^{-1}T^\dagger\big\}+O(s^2)
\simeq H_{LL}-TH_{HH}^{-1}T^\dagger-\tfrac12\big\{TH_{HH}^{-2}T^\dagger,H_{LL}\big\},
\label{eq:Heffgen}
\end{equation}
where in the last step the term $\{TH^{-2}T^\dagger,TH^{-1}T^\dagger\}=O(k^4)$ has been dropped. At the experimental $k_F\approx0.2$~nm$^{-1}$ the expansion parameter is $s\approx(vk_F/\gamma_1)^2\approx0.12$.

\subsection{Dimer-sector expansion and hopping paths}
Write $H_{HH}=H_0+W$ with $H_0=\gamma_1\bigoplus_{l=1}^{N-1}\sigma_x^{(l)}$, so that $H_0^{-1}=\gamma_1^{-1}\bigoplus_l\sigma_x^{(l)}$ and $H_0^{-2}=\gamma_1^{-2}\mathbb 1$. $W$ contains the intralayer hops $v\pi^{(\dagger)}$ within the dimer sector, the skew hops $-v_4\pi^{(\dagger)}$ and $v_3\pi^{(\dagger)}$, the vertical $\gamma_2/2$ bonds between dimer sites ($N\ge5$), and the diagonal energies $u_l$. Then
\begin{equation}
-TH_{HH}^{-1}T^\dagger=\sum_{m\ge0}(-1)^{m+1}\,TH_0^{-1}\big(WH_0^{-1}\big)^mT^\dagger ,
\label{eq:pathexp}
\end{equation}
and each term is a sum over hopping paths from $\mathcal L$ into the dimer sector and back, with one factor $\gamma_1^{-1}$ for each dimer traversed (through $H_0^{-1}$, which maps $B_l\leftrightarrow A_{l+1}$) and one matrix element of $W$ or $T$ for each hop.

\paragraph{Off-diagonal element $\bra{A_1}H_{\rm eff}\ket{B_N}$.}
\emph{Leading chain.} The unique $\gamma_0/\gamma_1$ path $A_1\to B_1\to A_2\to B_2\to\dots\to A_N\to B_N$ has $N$ vertices $v\pi^\dagger$ (one from $T$, $N-2$ from $W$, one from $T^\dagger$) and traverses $N-1$ dimers, i.e. $m=N-2$ in Eq.~\eqref{eq:pathexp}:
\begin{equation}
X_0(\pp)=(-1)^{N-1}\,\gamma_1\Big(\frac{v}{\gamma_1}\Big)^N(\pi^\dagger)^N .
\end{equation}
The overall sign is removed by the basis redefinition $\ket{B_N}\to(-1)^{N-1}\ket{B_N}$, which is used for all other elements below.
\emph{Trigonal warping.} Replacing one intralayer hop by one skew hop $\gamma_3$ ($A_l\to B_{l+1}$ directly, skipping the dimer $B_l$--$A_{l+1}$) gives a path with $N-2$ factors $v\pi^\dagger$, one factor $v_3\pi$, and $N-2$ dimers; there are $N-1$ choices of which bond is skew, and after the sign redefinition
\begin{equation}
X_3(\pp)=-(N-1)\,v_3\Big(\frac{v}{\gamma_1}\Big)^{N-2}\pi(\pi^\dagger)^{N-2}.
\end{equation}
\emph{Vertical $\gamma_2$.} Replacing the segment $A_l\to B_l\to A_{l+1}\to B_{l+1}\to A_{l+2}\to B_{l+2}$ by the direct bond $A_l\to B_{l+2}$ removes three factors $v\pi^\dagger$ and two dimers; there are $N-2$ such bonds, so
\begin{equation}
X_2(\pp)=(N-2)\,\frac{\gamma_2}{2}\Big(\frac{v}{\gamma_1}\Big)^{N-3}(\pi^\dagger)^{N-3}.
\end{equation}
Altogether
\begin{equation}
X(\pp)=\frac{v^N(\pi^\dagger)^N}{\gamma_1^{N-1}}-(N-1)\frac{v_3v^{N-2}}{\gamma_1^{N-2}}\pi(\pi^\dagger)^{N-2}+(N-2)\frac{\gamma_2}{2}\frac{v^{N-3}}{\gamma_1^{N-3}}(\pi^\dagger)^{N-3}.
\label{eq:X}
\end{equation}
Equation~\eqref{eq:X} is of first order in $v_3$ and $\gamma_2$, and the complete sum over paths is given in Ref.~\cite{KoshinoMcCann2009}. For $N=8$ and $k\lesssim0.2$~nm$^{-1}$ the omitted terms are comparable to those kept, but $|X|$ is then only of order $1$~meV or less and does not affect the band bottom discussed below.
Check against the bilayer ($N=2$): $X=v^2(\pi^\dagger)^2/\gamma_1-v_3\pi$, which is the McCann--Koshino off-diagonal element $-\frac{1}{2m}(\pi^\dagger)^2+v_3\pi$ up to the overall sign absorbed in $\ket{B_2}$, with $1/2m=v^2/\gamma_1$ \cite{McCannKoshino2013}. For $N=3$ the $\gamma_2/2$ term is the direct $H_{LL}$ element, in agreement with Ref.~\cite{KoshinoMcCann2009}.

\paragraph{Diagonal elements.}
Through $O(p^2)$ and first order in $\gamma_4,u_l$, three contributions to $\bra{A_1}H_{\rm eff}\ket{A_1}$:
(i) the return path $A_1\to B_1\to A_2\to B_1\to A_1$ with one diagonal insertion $u_2$ on $A_2$ (term $m=1$ of Eq.~\eqref{eq:pathexp} with $W=u_2$): $+u_2v^2p^2/\gamma_1^2$;
(ii) the two mixed $\gamma_0/\gamma_4$ return paths $A_1\to B_1\to A_2\to A_1$ and $A_1\to A_2\to B_1\to A_1$ ($m=0$, one $T$ element $v\pi^\dagger$, one $-v_4\pi$, one dimer): each $+vv_4p^2/\gamma_1$, total $+2vv_4p^2/\gamma_1$;
(iii) the wave-function renormalization $-\tfrac12\{s,H_{LL}\}$ with $\bra{A_1}TH_0^{-2}T^\dagger\ket{A_1}=v^2p^2/\gamma_1^2$: $-u_1v^2p^2/\gamma_1^2$.
Hence
\begin{equation}
\bra{A_1}H_{\rm eff}\ket{A_1}=u_1+\frac{2vv_4}{\gamma_1}p^2+(u_2-u_1)\frac{v^2}{\gamma_1^2}p^2,\qquad
\bra{B_N}H_{\rm eff}\ket{B_N}=u_N+\frac{2vv_4}{\gamma_1}p^2+(u_{N-1}-u_N)\frac{v^2}{\gamma_1^2}p^2 .
\end{equation}
Check: for $N=2$ with $u_{1,2}=\mp U/2$ the diagonal is $\mp\tfrac U2(1-2v^2p^2/\gamma_1^2)+2vv_4p^2/\gamma_1$, the bilayer result \cite{McCannKoshino2013}.

\subsection{Effective surface Hamiltonian}
\begin{equation}
H^{(\xi)}_{\rm eff}(\pp)=\frac{2vv_4}{\gamma_1}p^2\,\sigma^0+\begin{pmatrix}u_1+(u_2-u_1)\frac{v^2p^2}{\gamma_1^2}&X_\xi(\pp)\\ X_\xi^\dagger(\pp)&u_N+(u_{N-1}-u_N)\frac{v^2p^2}{\gamma_1^2}\end{pmatrix},\qquad
X_-(\pp)=X_+^*(-\pp),
\label{eq:Hsurf}
\end{equation}
the last relation following from $\pi_-=-\pi_+^*$, $\pi_-^\dagger=-(\pi_+^\dagger)^*$ evaluated at $-\pp$.

\subsection{Spin polarization and Ising-type SOC; block structure}
Add $H_{\rm spin}=h\,\tau^0\!\otimes s^z\!\otimes\sigma^0$ (interaction-induced spin polarization treated at the single-particle level: $h=0$ unpolarized metal, $h\gtrsim E_F$ half metal) and $H_{\rm Ising}=\lambda_I\,\tau^z\!\otimes s^z\!\otimes P_B$ with $P_B=(\sigma^0-\sigma^z)/2$ the projector on the TMD-adjacent surface orbital $B_N$. Intrinsic Kane--Mele SOC, $-\tfrac{\lambda_0}{2}\tau^zs^z\sigma^z_{\rm sub}$ on every layer, projects onto the surface orbitals as $\mp\tfrac{\lambda_0}{2}\tau^zs^z$ on $A_1$ and $B_N$, and is included by $\lambda_IP_B\to\lambda_IP_B+\tfrac{\lambda_0}{2}(P_B-P_A)$; below we write $\lambda$ for whichever applies. The full Hamiltonian
\begin{equation}
H_{\rm full}(\pp)=\sum_{\xi=\pm}P_\xi\otimes s^0\otimes\big(H^{(\xi)}_{\rm eff}(\pp)-\mu\big)+h\,\tau^0\!\otimes s^z\!\otimes\sigma^0+\lambda\,\tau^z\!\otimes s^z\!\otimes P_B,\qquad P_\xi=\tfrac12(\tau^0+\xi\tau^z),
\end{equation}
commutes with $\tau^z\otimes s^0\otimes\sigma^0$ and $\tau^0\otimes s^z\otimes\sigma^0$, so it is the direct sum of four $2\times2$ blocks,
\begin{equation}
H^{(\xi,s)}(\pp)=\begin{pmatrix}\varepsilon_A(p)-\mu+sh&X_\xi(\pp)\\ X_\xi^\dagger(\pp)&\varepsilon_B(p)-\mu+sh+\xi s\lambda\end{pmatrix}
=\bar\varepsilon^{(\xi,s)}(p)\,\sigma^0+\bm d^{(\xi,s)}(\pp)\cdot\bm\sigma ,
\label{eq:block}
\end{equation}
\begin{equation}
\varepsilon_A=u_1+(u_2-u_1)\tfrac{v^2p^2}{\gamma_1^2}+\tfrac{2vv_4}{\gamma_1}p^2,\quad
\varepsilon_B=u_N+(u_{N-1}-u_N)\tfrac{v^2p^2}{\gamma_1^2}+\tfrac{2vv_4}{\gamma_1}p^2,\quad
\bar\varepsilon^{(\xi,s)}=\tfrac{\varepsilon_A+\varepsilon_B}{2}-\mu+sh+\tfrac{\xi s\lambda}{2},
\end{equation}
\begin{equation}
d_x-id_y=X_\xi(\pp),\qquad d_z^{(\xi,s)}=\tfrac12\big(\varepsilon_A-\varepsilon_B-\xi s\lambda\big).
\end{equation}
Eigenvalues, projectors, Berry curvature and quantum metric of each block:
\begin{equation}
\varepsilon^{(\xi,s)}_{n}=\bar\varepsilon^{(\xi,s)}+n|\bm d^{(\xi,s)}|,\qquad
P^{(\xi,s)}_n=\tfrac12\big(\sigma^0+n\,\hat{\bm d}^{(\xi,s)}\cdot\bm\sigma\big),\qquad n=\pm,
\end{equation}
\begin{equation}
\Omega^{(\xi,s)}_{n}(\pp)=-n\,\frac{\bm d\cdot(\partial_{p_x}\bm d\times\partial_{p_y}\bm d)}{2|\bm d|^3},\qquad
g_{ij}(\pp)=\tfrac14\,\partial_i\hat{\bm d}\cdot\partial_j\hat{\bm d}\quad(\text{same for both bands}).
\label{eq:geom}
\end{equation}
Under the linear screened profile $u_l=-\tfrac U2\tfrac{N+1-2l}{N-1}$,
\begin{equation}
\varepsilon_{A,B}=\mp\tfrac U2\Big(1-\tfrac{2}{N-1}\tfrac{v^2p^2}{\gamma_1^2}\Big)+\tfrac{2vv_4}{\gamma_1}p^2,\qquad
d_z^{(\xi,s)}=-\tfrac U2\Big(1-\tfrac{2}{N-1}\tfrac{v^2p^2}{\gamma_1^2}\Big)-\tfrac{\xi s\lambda}{2}.
\end{equation}
With self-consistent layer potentials the bands can invert for $N=8$ \cite{Kumar2026dual,Krotzsch2026}, and ``$A$'' and ``$B$'' must then be identified with the far and TMD surfaces from the computed layer weights, not from the sign of $D$.

\subsection{Green's function in projector form}
\begin{equation}
\begin{gathered}
G_0(\pp,i\omega_n)=\sum_{\xi,s}P_\xi\otimes P_s\otimes G^{(\xi,s)}_0(\pp,i\omega_n),\qquad P_s=\tfrac12(s^0+ss^z),\\
G^{(\xi,s)}_0=\frac{(i\omega_n-\bar\varepsilon)\sigma^0+\bm d\cdot\bm\sigma}{(i\omega_n-\bar\varepsilon)^2-|\bm d|^2}
=\sum_{n=\pm}\frac{P^{(\xi,s)}_n(\pp)}{i\omega_n-\varepsilon^{(\xi,s)}_n(\pp)} .
\end{gathered}
\label{eq:Gproj}
\end{equation}
Expanding $P_\xi\otimes P_s=\tfrac14\sum_{a,b\in\{0,z\}}\xi^{\delta_{a,z}}s^{\delta_{b,z}}\tau^a\otimes s^b$ one can also write $G_0=\sum_{a,b}\tau^a\otimes s^b\otimes[g^{ab}_0\sigma^0+g^{ab}_j\sigma^j]$ with $g^{ab}_\mu=\tfrac14\sum_{\xi s}\xi^{\delta_{a,z}}s^{\delta_{b,z}}g^{(\xi,s)}_\mu$; the band-projector form \eqref{eq:Gproj} is the one used below.

\subsection{Band bottom, effective mass, mexican hat}
\label{sec:bandbottom}
\begin{figure}[h]
\centering
\includegraphics[width=0.45\textwidth]{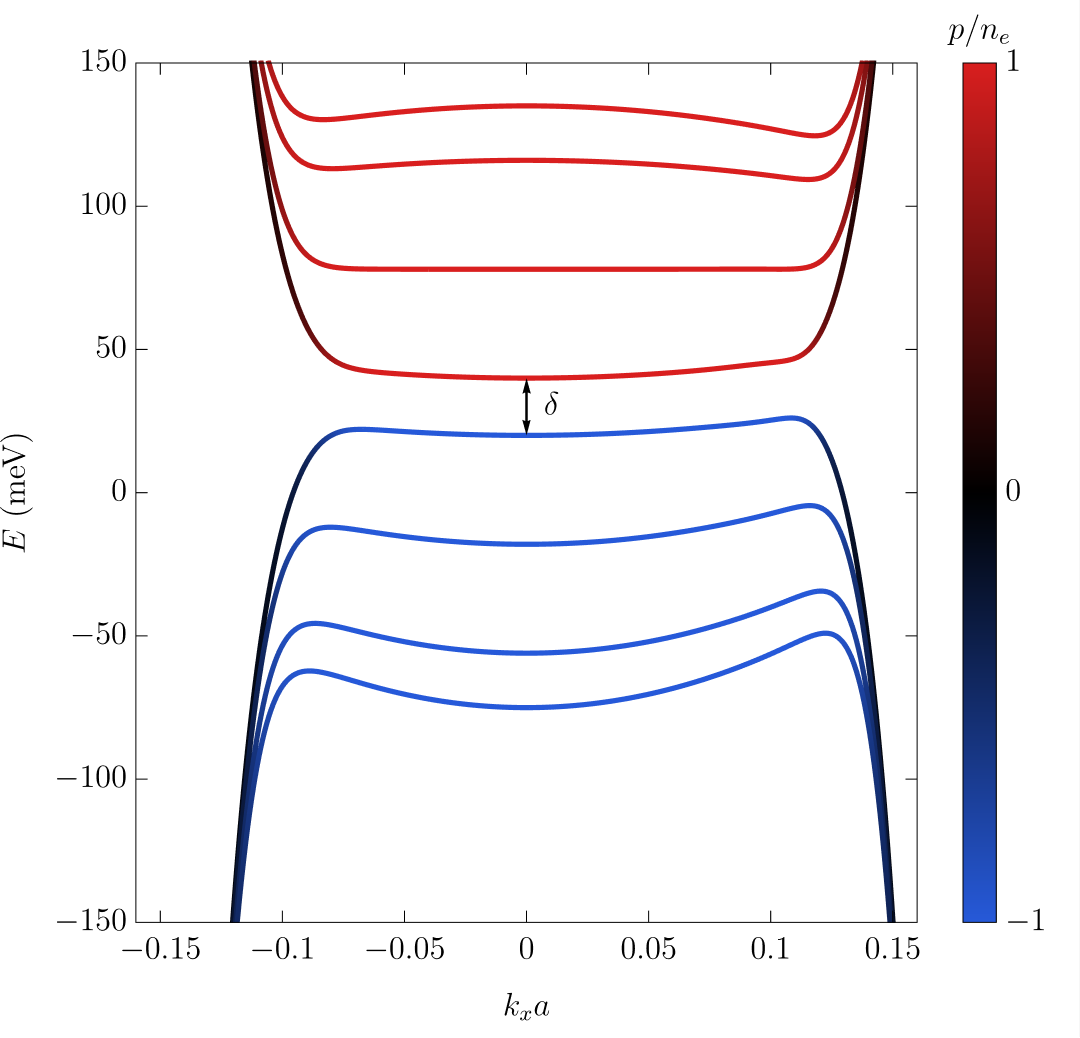}
\caption{Low-energy bands of $N=8$ rhombohedral graphene for valley $\xi=+1$ and spin $s=+1$ along $k_y=0$, with $a$ the lattice constant. The interlayer potential $U$ increases from the innermost pair of bands ($U=0$) outwards. The color gives the surface polarization $p/n_e$, red (blue) for a state on layer $N$ (layer 1). An exchange field $h=20$~meV and a term of the form of the proximity-induced spin--orbit coupling, exaggerated to $20$~meV and marked $\delta$, are included.}
\label{fig:bands}
\end{figure}

For $N\ge4$ and momenta where $|X|\ll|d_z|$ (always true near the band bottom since $|X|\propto p^N$), the band energies are $\varepsilon_\pm\simeq\bar\varepsilon\pm|d_z|\pm|X|^2/2|d_z|$, and the $p^2$ terms come from the diagonal entries only:
\begin{equation}
\varepsilon(p)\simeq\varepsilon(0)+\frac{p^2}{2m^*},\qquad \frac{1}{2m^*}=\frac{2vv_4}{\gamma_1}\pm\frac{(u_2-u_1)v^2}{\gamma_1^2}\quad(\text{upper sign for the }A_1\text{ band}).
\end{equation}
With the values above, $2vv_4/\gamma_1=0.032$~eV\,nm$^2$ and $v^2/\gamma_1^2=2.98$~nm$^2$, so $1/2m^*=0.032+2.98\,(u_2-u_1)$~eV\,nm$^2$ ($u$ in eV), i.e. $m^*\approx1.2m_e$ at zero bias ($\hbar^2/2m_e=0.0381$~eV\,nm$^2$), and the band bottom inverts into a mexican hat when $(u_2-u_1)$ has the sign that makes $1/2m^*<0$ and $|u_2-u_1|>2v_4\gamma_1/v=11$~meV. On the hat rim $v_F\to0$ and the trigonal term $\propto v_3$ splits the rim into three pockets. Since $\xiz=v_F/\pi\Delta$, pockets at the same $\Tc$ on a parabolic bottom and on a hat rim have coherence lengths differing by the ratio of their Fermi velocities, which can be an order of magnitude. For the linear profile $u_2-u_1=U/(N-1)$, so the band bottom is flat at $U^*=2(N-1)\gamma_1\gamma_4/\gamma_0\simeq76$~meV for $N=8$ and has a Mexican-hat shape for larger $U$, as in Fig.~\ref{fig:bands}. This is the only band-structure input used in the criterion $\xiz\lesssim L$ of the main text.

\subsection{The two Fermi surfaces of the dual-surface regime}

\begin{figure}[h]
\centering
\includegraphics[width=0.42\textwidth]{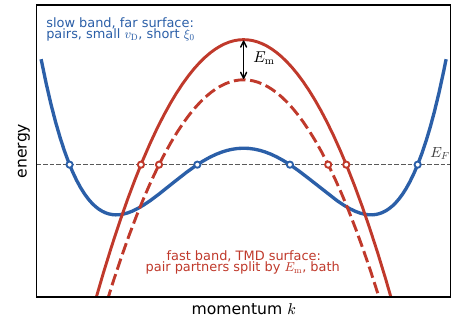}
\caption{Schematic of the two Fermi surfaces that enter the estimates: a slow band on the surface far from WSe$_2$, in which pairing takes place, and a fast band on the WSe$_2$ side whose equal-spin partners in opposite valleys (solid and dashed lines) are split by $\Em$.}
\label{fig:pocket}
\end{figure}

At the displacement fields of interest the band structure contains two types of low-energy states (Fig.~\ref{fig:pocket}). The first is a slow surface band localized on the graphene surface far from WSe$_2$. Its weight on the WSe$_2$-adjacent surface is negligible, so it experiences negligible proximity-induced spin--orbit coupling, $\lambda_{\rm eff}(k_F)=\lambda_I\wT(k_F)$. Its large density of states and small Fermi velocity make it the natural candidate for the band in which pairing develops, and the experiment assigns the superconducting carriers to this surface \cite{Okounkova2026,Kumar2026dual}. The second is a faster band with a substantial weight on the WSe$_2$ side, which experiences a much larger effective Ising coupling. Depending on displacement field, dielectric screening, and interaction-induced polarization, this band can cross the Fermi level together with the far-surface band, and it then provides the gapless carriers of the bath. This identification does not require the second band to be absent from the zero-resistance pocket. The distinction between the two pockets is controlled by the connectivity of the paired domains and not by the presence of the second surface. The estimates of the coupling in Sec.~\ref{sec:signs} assume that every Fermi surface that links two droplets carries the mismatch. Whether the far-surface band of the matrix phase remains at the Fermi level, and whether its equal-spin partners are degenerate there, has to be established from the flavor structure of the two phases.

The dispersion enters the estimates through the density of states and the Fermi velocity. For an approximately isotropic two-dimensional Fermi surface $v_F=k_F/2\pi\mathcal N_f$, with $\mathcal N_f$ the density of states per flavor, so a large density of states gives a small velocity even at finite carrier density, and the coherence length of the paired band is $\xiz\simeq\vS/\pi\Delta_0$. Two pockets can therefore have similar pairing-onset temperatures, and hence similar gaps $\Delta_0\simeq1.76\,\Tco$, while they differ in Fermi velocity, coherence length, and orbital response.

\subsection{Pairing susceptibility and the pairing temperature}
\label{sec:chi}

The pairing calculation is standard once a simple pairing model is assumed. We remain agnostic about the mechanism and assume an attraction $V_\beta$ in a channel $\beta$, which is sufficient for the phenomenology discussed in the main text.

To identify the onset of electron pairing we consider a pair field
$\Delta_\beta=\sum_{\kk}\psi^T_{\kk}M_\beta(\kk)\psi_{-\kk}$. In a pairing channel $\beta$
the Gaussian action is
$\Delta^{*}_{\beta}[V_\beta^{-1}-\chi_\beta(\qq,i\Omega)]\Delta_{\beta}$, with
\begin{equation}
\chi_\beta(\qq,i\Omega_l)=T\sum_{\kk,\omega_n}\Tr\Big[M_\beta(\kk)\,
G(-\kk\!+\!\tfrac\qq2,i\Omega_l\!-\!i\omega_n)\,M^\dagger_\beta(\kk)\,
G^{T}(\kk\!+\!\tfrac\qq2,i\omega_n)\Big].
\label{eq:chi}
\end{equation}
Here $\Omega_l=2\pi lT$ are bosonic frequencies, since the pair is a boson, while the internal
sum runs over the fermionic frequencies $\omega_n=\pi(2n+1)T$ of the constituents. The
transpose on the second propagator is not cosmetic: it produces the time-reversed coherence
factors of the Cooper channel, and omitting it gives a spurious suppression already at
$\qq=0$. The vertex
$M_\beta(\kk)=\Gamma^{\rm valley}_\beta\otimes\Gamma^{\rm spin}_\beta\otimes
\Gamma^{\rm surface}_\beta f_\beta(\kk)$ encodes the valley, spin and surface structure of
the channel, with $f_\beta$ fixed by the requirement that the whole product be antisymmetric
under exchange.

Expanding to lowest order in momentum and frequency gives the time-dependent
Ginzburg--Landau form
$S^\beta_{\rm eff}=\sum_{\qq,\Omega_l}[(r_\beta+\gamma_\beta|\Omega_l|+K_\beta q^2)
|\Delta_\beta|^2+u|\Delta_\beta|^4]$, whose coefficients carry the low-energy content of
the channel: $r_\beta$ fixes $\Tco$, $\gamma_\beta$ the damping of the pair field,
$K_\beta$ the stiffness and hence $\xiz$, and $u$ the condensed amplitude.

\emph{Which channel pairs.} Intervalley pairing requires the partner bands to be degenerate
on the Fermi surface, and which partner is available depends on the parent phase. In the
unpolarized metal the partner of $(\xi,s)$ can be $(-\xi,-s)$. In the half metal the only partner is $(-\xi,s)$, and the bands are
detuned by
\begin{equation}
\Em=-2\,\xi s\,\lambda\,w(k_F),
\label{eq:Emdef}
\end{equation}
with $w$ the weight of the active band on the surface where $\lambda$ acts. The two channels
are pair-broken by complementary fields: the opposite-spin channel obeys the same equations
with $\Em\to2h$, and there $\lambda$ cancels identically. Both observed pockets are enhanced by an in-plane field,
which points to same-spin pairs \cite{Okounkova2026}.

\emph{Transition temperature and damping.} Performing the Matsubara sum at $\qq=0$ gives
\begin{equation}
r_\beta=V_\beta^{-1}-\mathcal N_\beta\Big[\ln\tfrac{2\Lambda e^{\gamma_E}}{\pi T}
-\mathrm{Re}\,\psi\big(\tfrac12+\tfrac{i\Em}{4\pi T}\big)+\psi(\tfrac12)\Big],
\qquad
\gamma_\beta=\frac{\pi\mathcal N_\beta}{8T}\,\frac{1}{\cosh^2(\Em/4T)} .
\label{eq:rgamma}
\end{equation}
The zero of $r_\beta$ at $\Em=0$ returns the BCS result
$\Tco=(2\Lambda e^{\gamma_E}/\pi)e^{-1/\mathcal N_\beta V_\beta}$. The quartic coefficient
$u=7\zeta(3)\mathcal N_\beta/16\pi^2T^2$ fixes $|\Delta|^2=-r_\beta/2u$. Physically,
$\gamma_\beta$ is the decay of a pair fluctuation into the particle--hole continuum of the
very electrons that pair; it is therefore the one coefficient that disappears below $\Tco$,
once that continuum is gapped at $2\Delta_0$. This is why the bath in the main text cannot be
the electrons that pair, and must be a separate, ungapped Fermi surface.

\emph{Detuning cannot make a weakly damped superconductor.} Setting $r_\beta=0$ gives the
pair-breaking curve $\ln(\Tco/\Tc)=\mathrm{Re}\,\psi(\tfrac12+i\Em/4\pi\Tc)-\psi(\tfrac12)$,
and the damping at the transition follows from the same curve as
$\gamma_\beta(\Em)/\gamma_\beta(0)|_{T=\Tc}=(\Tco/\Tc)\cosh^{-2}(\Em/4\Tc)$. The two
factors work against each other: pair breaking suppresses $\gamma_\beta$ through
$\cosh^{-2}$, while the lowered transition temperature raises it through the $1/T$ prefactor.
They very nearly cancel, so the damping never falls below about three quarters of its
undetuned value anywhere on the transition line, and reaching even that costs half of $\Tc$.
The exponential suppression $e^{-\Em/2T}$ sets in only for $T\ll\Tc$, where the amplitude
has condensed and $\gamma_\beta$ is no longer the relevant quantity. There is therefore no
temperature at which a channel both pairs and is substantially less damped.

\section{Parameters for R8G and estimates}
\label{sec:numbers}

Table~\ref{tab:numbers} lists the parameters that enter the comparison with the experiment of Ref.~\cite{Okounkova2026}, separated into quantities taken from the experiment, quantities taken from the band model, and derived quantities.

\begin{table}[h]
\caption{Parameters entering the application to R8G. A dagger marks estimates, which rest on the minimal band model, on an assumed parameter, or on a value read from a figure.}
\label{tab:numbers}
\begin{ruledtabular}
\begin{tabular}{llll}
Quantity & Value & Origin & Role \\
\hline
$\Tco$ & $\approx100$~mK & resistive onset \cite{Okounkova2026} & local pairing scale \\
$\Delta_0$ & $\approx15~\mu$eV & $1.76\,k_B\Tco$ & local gap \\
$B_{\rm pair}$ & $\approx0.3$~T & outer field scale \cite{Okounkova2026} & loss of local pairing \\
$B_{\rm net}$ & $\approx4$~mT & inner field scale \cite{Okounkova2026} & loss of global coherence \\
$R_{\rm sat}/\RN$ & $0.1$--$0.4$ & \cite{Okounkova2026} & plateau \\
$\Rq/\RN$ & up to $250$ & sheet conductance up to $1000\,e^2/h$ \cite{Okounkova2026} & conductivity ratio \\
$\ell$ & $5.9~\mu$m & onset of quantum oscillations \cite{Okounkova2026} & size of the conducting units \\
$T_{\rm base}$ & $11$--$14$~mK nominal, electrons below $20$~mK & \cite{Okounkova2026} & measurement window \\
$I_{\rm net}$, $I_{\rm pair}$ & $\approx14$~nA, $\approx20$~nA$^\dagger$ & read from Fig.~3(c) of Ref.~\cite{Okounkova2026} & network and pairing currents \\
\hline
$\xiz$ & $\geq33$~nm & $\sqrt{\Phi_0/2\pi B_{\rm pair}}$, at the largest field & resolution of the texture \\
$\vS$ & $1.5$~meV\,nm & $\pi\Delta_0\xiz$ & paired band \\
$\vN$ & $9.5$~meV\,nm$^\dagger$ & band model, $\kN/2\pi\mathcal N_f$ & sets $\ETh$, $\xiN$, $\xim$ \\
$\kN$ & $0.2$--$0.4$~nm$^{-1}$$^\dagger$ & band model & channel number \\
$\mathcal N$ & $\approx5~{\rm eV^{-1}nm^{-2}}$ per flavor$^\dagger$ & band model & quantum capacitance \\
$\wT$ & $\approx0$ (paired band), $\approx0.5$ (matrix)$^\dagger$ & band model & effective spin--orbit coupling \\
$\lambda_I$ & $1$--$2$~meV$^\dagger$ & assumed, proximity to WSe$_2$ \cite{Zhang2023Ising,Holleis2025,Patterson2025} & Ising coupling \\
\hline
$\xiN$ & $200$~nm & $\vN/\pi\Delta_0$ & coherence length of the matrix \\
$L\sim w$ & $\approx30$~nm$^\dagger$ & $\xiz\lesssim L\lesssim d$ & droplet size and spacing \\
$\ETh$ & $0.3$~meV & $\vN/w$ & bare coherence scale of a strip \\
$\Em$ & $1$--$2$~meV$^\dagger$ & $2\lambda_I\wT$ & protects the bath \\
$\xim$ & $5$--$10$~nm & $\vN/\Em$ & pair dephasing length \\
$E_Q$ & $0.9$~meV & $4/\mathcal NL^2$ & quantum charging energy \\
$E_g$ & $\approx40$~meV$^\dagger$ & $4e^2/C_{\rm cp}$, $\epsilon=4$ & geometric charging energy \\
$\alpha$ & $6$--$12$ & transparent droplet, $2R=30$~nm & damping \\
$\mathcal A$ & $2.5$--$7.5$ & Eq.~\eqref{eq:Jzero_est}, transparent walls & coupling prefactor \\
$\widetilde J(0)/\Delta_0$ & $0.3$--$3$ & Eq.~\eqref{eq:Jzero_est} & uniform coupling \\
$\Ts$ & $\sim1$ to $100$~mK & Eq.~\eqref{eq:ratio}, Table~\ref{tab:Tstar} & ordering temperature \\
$x$ & $0.3$--$0.45$ & $R_{\rm sat}/\RN\simeq1-2x$, for $\lambda\gg1$ & paired area fraction \\
$\sqrt{\Phi_0/B_{\rm net}}$ & $0.7~\mu$m & $B_{\rm net}=4$~mT & loop size of the network \\
$\delta n_L$ & $\sim10^{12}$~cm$^{-2}$$^\dagger$ & assumed, upper limit (Sec.~\ref{sec:electro}) & dipole difference \\
$E_{\rm dip}$ & $0.2$~meV/nm$^\dagger$ & Eq.~\eqref{eq:coulomb}, $\epsilon=4$, at this $\delta n_L$ & dipolar energy \\
$\sigma$ & $0.002$--$0.2$~meV/nm$^\dagger$ & Landau estimates (Sec.~\ref{sec:electro}) & wall tension \\
$L^*$ & $10$--$30$~nm$^\dagger$ & Eq.~\eqref{eq:Lstar_sm} & microemulsion scale \\
$\Delta D/\epsilon_0$ & $1$--$5$~mV/nm$^\dagger$ & Eq.~\eqref{eq:DeltaD}, at this $\delta n_L$ & width of the strip \\
\end{tabular}
\end{ruledtabular}
\end{table}

\subsection{Hierarchy of scales}

The pairing onset fixes the local gap, $\Delta_0=1.76\,k_B\Tco\approx15~\mu$eV, which is the smallest microscopic energy in the problem. With $\vN\approx9.5$~meV\,nm and a separation $w\sim30$~nm between neighboring droplets,
\begin{equation}
\ETh = \frac{\hbar \vN}{w} \approx 0.3~{\rm meV} \approx 20\,\Delta_0 .
\end{equation}
Here $w$, and not the droplet size, is the distance relevant for propagation through the matrix, and we take the two to be of the same order. The matrix states experience a much larger pair mismatch. For equal-spin intervalley pairs the mismatch is $\Em=2\lambda_I\wT$ (Sec.~\ref{sec:chi}). With $\lambda_I\approx1$--$2$~meV and $\wT\approx0.5$ this gives $\Em\approx1$--$2$~meV and $\ETh/\Em\approx0.15$--$0.3$. The hierarchy
\begin{equation}
\Delta_0 \ll \ETh \ll \Em ,\qquad \xim\ll w\ll\xiN ,
\end{equation}
is therefore satisfied with factors of about $20$ and $3$--$7$. The first inequality places the strips in the short-junction regime, and the second prevents a coherent proximity gap from extending across them. The granular description also requires $\xiz\lesssim L$. The local pair-breaking field of $0.3$~T corresponds to the orbital length $\sqrt{\Phi_0/2\pi B}\approx33$~nm, which we use as the coherence length of the paired band, keeping in mind the size requirements of Sec.~\ref{sec:dropletsize}. The length of $33$~nm is the smallest one in the pocket. Toward the far edge the field falls to a few millitesla \cite{Okounkova2026} and the length grows to several hundred nanometers, so that only domains of at least this size (Sec.~\ref{sec:electro}) are separate grains there. Finally $E_C\gg\Delta_0$, by a factor of $60$ if only the quantum capacitance is kept and of more than $10^3$ with the geometric contribution.

The same parameters give the condition for bonds of a single sign. With $\vN/\vS\approx6.4$, Eq.~\eqref{eq:spread} becomes $|w_1-w_2|/\xiz\lesssim0.5$--$1$. The allowed variation of the strip width is not parametrically small, and an approximately unfrustrated network is compatible with a reasonably broad distribution of bond lengths.

\subsection{Ordering temperature}

A round droplet of diameter $30$~nm with transparent walls exchanges charge with the spin-polarized carriers of the matrix through $2\kN R\approx6$--$12$ channels per flavor around its perimeter. An open channel has the Andreev conductance $2e^2/h$ and adds one half to $\alpha$. For the two flavors that take part in Andreev conversion this gives $\alpha\approx6$--$12$. The number of straight lines that join two droplets separated by $w=30$~nm is $N_{\rm ch}=g_f\kN M_0/2\pi\approx1$--$2$ for $g_f=2$, with $C\approx4.3$ for $R=w/2$, and $N_{\rm ch}\approx3$--$5$ with $C\approx2.6$ for $R=w$. With $c_{\mathcal T}=4/3\pi$, $z=4$ and $|\sin\bar y|\approx2/\pi$, Eq.~\eqref{eq:Jzero_est} gives $\mathcal A\approx2.5$--$7.5$ and $\widetilde J(0)\approx(0.4$--$2.4)\Delta_0$, limited from above by $zJ_{\rm nn}(0)/2$. Partly transparent walls and unfavorable values of $\sin\bar y$ reduce this, and we use $\widetilde J(0)\approx(0.3$--$3)\Delta_0$ as the range. This is not a weak coupling. In the limit $\alpha\to\infty$ the network would order at or just below $\Tco$.

With the finite damping of a single droplet the result is different. For $E_C\approx40$~meV and $\widetilde J(0)$ between $0.3\,\Delta_0$ and $3\,\Delta_0$, Table~\ref{tab:Tstar} gives $\Ts/\Tco$ between $10^{-4}$ and $0.01$ for $\alpha=4$, between $0.007$ and $0.2$ for $\alpha=6$, and between $0.08$ and one for $\alpha=12$. For $\Tco=100$~mK the ordering temperature thus lies anywhere between a fraction of a millikelvin and a sizable fraction of $\Tco$, and it depends mostly on $\alpha$. Two statements follow. First, the plateau of the anomalous-metal pocket, which is flat down to an electron temperature below $20$~mK, requires $\Ts/\Tco\lesssim0.15$, that is, $\alpha\lesssim8$ for $\widetilde J(0)\approx\Delta_0$. This is the lower end of the range for transparent walls. Larger couplings require walls that are not fully transparent, or frustration. Second, $\Ts$ is not parametrically small. Unless the walls are nearly opaque it lies within one to two decades below $\Tco$, which is within reach of experiment. For $\alpha\approx6$--$12$ and $\widetilde J(0)\approx(0.4$--$2.4)\Delta_0$ it is between about $1$ and $100$~mK. The plateau restricts it to the part below $20$~mK, so that cooling toward $1$~mK would decide whether the network orders. The only strict upper bound is the classical one, $\Ts\le\widetilde J(0)$, which is $70$--$420$~mK and thus of the order of $\Tco$. The caveat of Sec.~\ref{sec:Tstar} on frequencies above the gap applies to all these numbers. In the middle of the merged region of Ref.~\cite{Okounkova2026} the resistance settles on a plateau and then drops to zero at a lower temperature, which we identify with $\Tco$ and $\Ts$ inside the same measurement window.

Cooling below the estimated scale, or following the lower transition as a function of gate voltage, provides a direct test of the interpretation. If the resistance eventually vanishes, the anomalous metal is a finite-temperature regime between local pairing and global superconductivity. If the resistance remains finite as $T\rightarrow0$, an additional mechanism must prevent phase ordering. Frustrated Josephson couplings are one possibility, and quantum slips of the phase at walls that are not fully transparent are another (Sec.~\ref{sec:QSMT}).

\subsection{Plateau and the size of the conducting units}

In the limit of a large conductivity ratio, $R_{\rm sat}/\RN\approx1-2x$, and the representative value $R_{\rm sat}/\RN\approx0.3$ gives $x\approx0.35$. This is an effective area fraction, since the conversion depends on the morphology and on the ratio. The ratio is the issue. With a sheet conductance approaching $1000\,e^2/h$ one has $\Rq/\RN\approx250$, so that $\lambda\simeq\alpha\RN/2\pi\Rq\gtrsim1$ requires $\alpha\gtrsim1600$ (Sec.~\ref{sec:contrast}). A single droplet has $\alpha\approx10$. The units that short-circuit the matrix must therefore have a boundary of more than a thousand channels, which for $\kN\approx0.2$--$0.4$~nm$^{-1}$ means a radius of $2$--$4~\mu$m. The mean free path of $5.9~\mu$m \cite{Okounkova2026} gives the same scale through $\lambda\simeq(4/\pi)a/\ell$. Units of this size are comparable to the device. The effective-medium formula is then only a guide, and the plateau measures roughly the normal fraction of the current path together with the boundary resistances of the paired regions.

The measured height is not captured by this estimate. Below the connectivity threshold Eq.~\eqref{eq:brugg_solution} gives $R_{\rm sat}/\RN\geq1/\sqrt\lambda$, so that the measured $0.1$--$0.4$ requires $\lambda\approx6$--$100$ and a radius between about $30$ and $500~\mu$m, while the channel is about $2~\mu$m wide \cite{Okounkova2026}. The estimate treats the phases of different units as uncorrelated. Superconducting fluctuations close to the ordering transition, which can raise the conductivity of a granular metal far above its Drude value \cite{KKS2019,SOK2008}, are not included.

We identify the units with clusters of droplets that are locked by their strongest links, or with domains of the paired phase set by long-range disorder (Sec.~\ref{sec:electro}). Near the connectivity threshold such clusters are expected, since the correlation length of the network exceeds the droplet size by $|x-x_c|^{-4/3}$, a factor of about $20$ for $|x-x_c|\approx0.1$ and of $100$ for $|x-x_c|\approx0.03$. The same micron scale appears in the network field, where $\Phi_0/B_{\rm net}$ with $B_{\rm net}\approx4$~mT corresponds to loops about $0.7~\mu$m across. A quantitative theory of the plateau height has to include these fluctuations and the statistics of the clusters and is left for future work.

For units of this size the damping is of order $10^3$, and Eq.~\eqref{eq:ratio} reduces to its classical limit, $\Ts\simeq\widetilde J(0)$. The coupling between two units across a normal region of width $w$ carries the thermal factor of Eq.~\eqref{eq:Jfar}, which is $e^{-w/L_T}$ with $L_T=\vN/2\pi T$ for $w\gg L_T$. The units therefore cannot lock far above $T_w=\hbar\vN/2\pi k_Bw$, which is $18$~mK for $w=1~\mu$m and $\vN=9.5$~meV\,nm. If the coupling $J_0$ at zero temperature exceeds $T_w$, the condition $J_0e^{-\Ts/T_w}=\Ts$ gives $\Ts\simeq T_w\ln(J_0/\Ts)$, and otherwise $\Ts\simeq J_0$. A plateau that stays flat down to the base temperature is then the expected behavior for units a micron apart.

\subsection{Fields and currents}

In the anomalous-metal pocket, features of pairing survive to a perpendicular field $B_{\rm pair}\sim0.3$~T, which corresponds to a length of $33$~nm, comparable to the domain scale used above. This supports the identification of the high-field feature with the destruction of pairing inside individual domains. The zero-resistance state shows in addition a much smaller field scale of a few millitesla. We do not interpret this field as the upper critical field of a second condensate with an intrinsic coherence length of approximately $300$~nm. It marks the loss of global coherence across the network. The two scales, $B_{\rm net}\sim$ few mT and $B_{\rm pair}\sim0.3$~T, probe different physics. The lower one measures the rigidity and the loop area of the connected network, and the higher one measures the survival of the local pairing amplitude. Similar pairing-onset temperatures in the two pockets are therefore compatible with sharply different fields for the loss of zero resistance.

The current response shows the same separation. In the crossover between the zero-resistance and anomalous-metal pockets two nonlinear current scales are observed \cite{Okounkova2026}. We identify the inner feature with the loss of phase coherence across the Josephson network and the outer feature with the suppression of local pairing inside the domains. Upon entering the anomalous-metal pocket the inner feature disappears, since the network is no longer phase ordered at the measurement temperature, and the outer feature remains, with a finite resistance below it. The magnitudes give only a bound. For $k_F\approx0.3$~nm$^{-1}$ and $\Delta_0=15~\mu$eV the depairing current density is $j_{\rm dep}\approx0.17~\mu$A per micron of width. The outer critical current of about $20$~nA, read from Fig.~3(c) of Ref.~\cite{Okounkova2026}, then corresponds to a paired cross-section about $0.1~\mu$m wide. Heating by the dc current can lower the measured value, so that the width is a lower bound, and we draw no conclusion from it.

\section{Experimental tests and falsifiers}
\label{sec:tests}

The most direct open question is whether the proposed microemulsion exists. The domain size $L$, the strip width $w$, the morphology, and their evolution with density and displacement field have not been measured. They enter through electrostatic estimates and through indirect comparison with the resistance, magnetic-field, and current scales. This section collects the tests that would turn the scenario into a directly testable microscopic description.

\emph{Spatial probes.} Scanning SQUID, nanoscale susceptometry, and microwave impedance microscopy \cite{Vasyukov2013,BarberMaShen2022} can search for a spatially nonuniform superconducting response inside the coexistence region. The expectation is not necessarily a pattern of sharply resolved circular domains, since present spatial resolution may exceed the domain size by an order of magnitude. The near-term observable may be an enhanced spatial variance, a gate-dependent contrast, or correlated fluctuations in the local diamagnetic and dissipative response. A diamagnetic onset coincident with the resistive pairing temperature has been imaged in a rhombohedral superconductor \cite{Zhang2026diamag}. The same measurement across a boundary between superconductor and anomalous metal would be especially informative. The domain picture predicts that local diamagnetism survives after zero resistance is lost. Both pockets may contain texture, but their connectivity and spatial correlations should differ. Imaging of flavor transitions in trilayers found spatially uniform transitions \cite{Arp2024}. In the present picture this is not a contradiction, since the dipolar energy scales as the square of the stack thickness and is an order of magnitude smaller in a trilayer than in an octalayer at the same $\delta n_L$.

\emph{Order of the transition and local compressibility.} Thermodynamic evidence for first-order flavor transitions exists for bilayers and trilayers and for a 13-layer stack \cite{Zhou2021_2,Holleis2025,Patterson2025,Guo2025R13}. For six to eight layers the evidence at the boundary next to the superconductor is so far limited to transport. A compressibility or capacitance measurement at the boundary between half metal and unpolarized metal of the octalayer would test the first assumption of the mechanism. The microemulsion should appear in a finite strip around the first-order line, within which the relative area fractions of the two phases evolve continuously while their local electronic properties remain distinct. A measurement of the layer polarization on the two sides of the boundary would give $\delta n_L$, the quantity that controls the dipolar energy.

\emph{Gate geometry.} Devices with different gate distances provide a controlled test of the electrostatic mechanism. The dipolar interaction is effective only below the scale at which the gates screen it, so the gate distance bounds the microemulsion scale from above. Reducing the hBN thickness should modify the permitted domain size, the width of the coexistence region, and the connectivity of the network. The trend need not be monotonic, since the intrinsic optimum of Eq.~\eqref{eq:Lstar_sm} is also controlled by the wall tension and the polarization difference. If $L^*\ll d$, changing the gate distance has little effect. The strongest dependence is expected when the intrinsic scale approaches the electrostatic cutoff, $L^*\sim d$. A series of devices that vary only the dielectric thickness is a more discriminating test than a comparison among devices with different disorder, strain, and stacking histories.

\emph{Layer number.} At a fixed polarization difference the dipolar energy grows as $\tz^2$, so the window of Eq.~\eqref{eq:L_window} is easier to satisfy in thick stacks. At a fixed difference of the inter-surface potentials it does not depend on the thickness (Sec.~\ref{sec:electro}), so electrostatics alone does not single out thick stacks. The trend at a fixed polarization difference is consistent with the observation that incomplete transitions are occasional in bilayers and trilayers and become the rule for six or more layers, but no controlled layer series of the residual resistance exists so far.

\emph{In-plane magnetic field.} An in-plane field changes the relative free energies and area fractions of phases with different spin polarization. It can move the system through the coexistence region without the orbital pair breaking of a perpendicular field. If the field favors the phase that supports pairing, the paired fraction and the connectivity increase, and an anomalous-metal pocket evolves continuously into a zero-resistance state. If the opposite phase is paired, the trend reverses. The direction of the response therefore indicates which flavor phase hosts the pairing. The field-induced superconducting river along the heptalayer flavor boundary \cite{Kumar2025triplet} is consistent with the first possibility. A fixed structural texture, such as a stacking fault, would not account for a systematic evolution with field, although strain or disorder can pin and reshape electronic domains.

\emph{Cooling below the ordering scale.} The cleanest distinction between a broad anomalous-metal regime and a true zero-temperature anomalous metal is further cooling, or equivalently the gate dependence of the lower transition in the region where two steps are resolved (Sec.~\ref{sec:numbers}). If the resistance eventually vanishes, the unfrustrated rotor picture is sufficient. If it remains finite as $T\rightarrow0$, an additional mechanism must prevent ordering. Frustration is one possibility, and phase slips are another (Sec.~\ref{sec:QSMT}). The pair mismatch makes the Josephson couplings oscillate in sign with the domain separation, so a sufficiently irregular microemulsion produces incompatible bonds around closed loops. Sign-changing or $\varphi_0$ junctions may also arise when the spin, valley, and layer structure of the order parameter is included. Establishing this requires a microscopic calculation of the full Josephson coupling matrix.

\emph{Probe dependence.} If the conducting units are micron-scale clusters (Sec.~\ref{sec:numbers}), the plateau resistance should depend on the pair of voltage probes once their spacing approaches the cluster size, and it can exceed the normal-state value for some pairs when the current distribution is nonuniform. The boundaries of the pockets in the $(n,D)$ plane, which are set by the band structure, should not depend on the probes. The second device of Ref.~\cite{Okounkova2026} shows this pattern.

\emph{Open theoretical steps.} The wall tension $\sigma$ and the difference $\delta n_L$ in layer polarization have not been computed, and $L^*$ is exponentially sensitive to both (Sec.~\ref{sec:electro}). The magnitude of the local damping is the most important unresolved microscopic step. Our analysis distinguishes local charge exchange between a domain and the matrix from coherent pair transmission between two domains. The mismatch $\Em$ suppresses the latter, while the gapless matrix is assumed to retain a large dissipative conductance at each interface. A calculation of the admittance of a droplet boundary should test whether the same parameters can give $\alpha_i$ well above two together with $J_{\rm nn}\lesssim\Delta_0$. It has to include every Fermi surface that connects two droplets, and the frequencies between $\Delta_0$ and $\alpha E_C$ on which $\Ts$ depends (Sec.~\ref{sec:Tstar}). It also decides whether the damping is effectively Gaussian, as in Eq.~\eqref{eq:rotors}, or periodic with a finite slip time (Sec.~\ref{sec:QSMT}). We have also treated the pairing amplitude of each domain as rigid and represented its spin, valley, and layer structure by effective parameters. This structure controls the sign and magnitude of the Josephson coupling across a wall. It can introduce orientation-dependent couplings, additional phase shifts, or selection rules, and a calculation for the candidate triplet order parameters is needed to decide whether the network is naturally unfrustrated. Finally, the theory identifies two current scales but does not give the full nonlinear current--voltage response. The non-monotonic differential resistance and the current-induced state of zero differential resistance reported in Ref.~\cite{Okounkova2026} require a dynamical treatment of the network, including heating, vortex motion, phase slips, and a possible rearrangement of the texture by the current. The same holds for fluctuation corrections, activated phase slips, and rare weak links inside the plateau, which may matter close to $\Ts$.

Three features of the experiment are not accounted for. We have not shown that the strip can be as wide as the observed pockets, which depends on $\delta n_L$ and on the disorder. The plateau of the isolated pocket is also flat across the pocket \cite{Okounkova2026}, whereas Eq.~\eqref{eq:brugg_solution} makes it vary continuously with $x$, which points to paired regions that the gates do not reshape, such as domains pinned by disorder. The height of the plateau would require conducting units much larger than the device (Sec.~\ref{sec:numbers}).

\emph{Where the mechanism should fail.} A first-order boundary is not sufficient by itself. The competing phases must have a polarization difference capable of stabilizing finite domains, one component must support pairing, and the other must remain gapless enough to provide an ohmic bath. If every low-energy flavor and surface that participates in transport becomes paired, the intrinsic bath is lost, and the system is either a conventional superconductor or a normal metal. In the quarter-metal regime the competing domains differ in valley polarization, carry no vertical dipole, and are expected to coarsen. The finite resistance reported there is indeed tied to valley domains of several microns and to their walls \cite{Han2025chiral,Sheekey2026,Dutta2026}, which is the macroscopic limit of the same coexistence physics and not a microemulsion.

\emph{Falsifiers.} The proposal would be challenged by an anomalous-metal pocket that remains spatially uniform under sufficiently sensitive local probes, by resistance saturation far from any first-order electronic boundary in a clean device without a moir\'e pattern, by evidence that all low-energy electronic degrees of freedom of the matrix are gapped, or by a domain scale that is incompatible with the coherence length and the hierarchy of critical fields. A series of devices in which nothing changes when $d$ crosses the inferred domain scale would also weigh against the electrostatic origin of the texture.

\bibliography{references}